\documentclass[fleqn,usenatbib]{mnras}
\usepackage[T1]{fontenc}
\usepackage{newtxtext,newtxmath}
\usepackage{graphicx}
\usepackage{amsmath}
\usepackage{booktabs}
\usepackage{tabularx}
\usepackage{longtable}
\usepackage{enumitem}
\usepackage{xcolor}
\usepackage{xparse}
\usepackage{url}
\usepackage{lastpage}
\usepackage{fvextra}
\usepackage{etoolbox}

\newcommand{\nodata}{\ensuremath{\cdots}}

\hypersetup{colorlinks=true,linkcolor=blue,citecolor=blue,filecolor=blue,urlcolor=blue}

\newcommand{\kms}{$\rm\ km\ s^{-1}$}
\newcommand{\msun}{\ensuremath{M_\odot}}

\newcommand{\htwo}{\(H_2\) }
\newcommand{\co}{CO (2--1) }

\newcommand{\fetwo}{[\ion{Fe}{ii}]}

\newcommand{\netwo}{[\ion{Ne}{ii}]}
\newcommand{\nethree}{[\ion{Ne}{iii}]}
\newcommand{\sthree}{[\ion{S}{iii}]}

\defcitealias{oonk_distribution_2010}{O10}
\defcitealias{tremblay_galaxy-scale_2018}{T18}
\defcitealias{donahue_pahs_2011}{D11}
\defcitealias{omoruyi_deep_2026}{O26}

\title[Stirring the Heart of the Fountain]{Stirring the Heart of the Fountain: JWST's View of Black Hole-Driven Jets, Shocks, and Star Formation in Abell 2597}
\author[Omoruyi et al.]{%
\normalfont\large \href{https://orcid.org/0000-0002-3649-5362}{Osase Omoruyi},$^{1,2}$\thanks{E-mail: osase.omoruyi@gmail.com}
\href{https://orcid.org/0000-0002-5445-5401}{Grant R. Tremblay},$^{3}$
\href{https://orcid.org/0000-0003-4701-8497}{Michael Reefe},$^{4}$
\href{https://orcid.org/0000-0003-2658-7893}{Francoise Combes},$^{7}$
\href{https://orcid.org/0000-0002-2808-0853}{Megan Donahue},$^{9}$
\href{https://orcid.org/0009-0008-2116-5847}{Jade A. Gray},$^{12}$\\
\normalfont\large \href{https://orcid.org/0000-0002-4735-8224}{Stefi A. Baum},$^{17}$
\href{https://orcid.org/0000-0002-0485-6573}{Elizabeth L. Blanton},$^{5}$
\href{https://orcid.org/0000-0002-7619-5399}{Esra Bulbul},$^{22}$
\href{https://orcid.org/0000-0001-6812-7938}{Tracy E. Clarke},$^{6}$
\href{https://orcid.org/0000-0002-7898-7664}{Thomas Connor},$^{3}$\\
\normalfont\large \href{https://orcid.org/0000-0003-4932-9379}{Timothy A. Davis},$^{8}$
\href{https://orcid.org/0000-0002-3398-6916}{Alastair C. Edge},$^{23}$
\href{https://orcid.org/0000-0002-9135-997X}{Louise O. V. Edwards},$^{10}$
\href{https://orcid.org/0000-0002-9378-4072}{Andrew C. Fabian},$^{24}$
\href{https://orcid.org/0000-0003-2206-4243}
{Christine Forman},$^{3}$\\
\normalfont\large \href{https://orcid.org/0000-0002-9478-1682}{William R. Forman},$^{3}$
\normalfont\large \href{https://orcid.org/0000-0003-2754-9258}{Massimo Gaspari},$^{11}$
\href{https://orcid.org/0009-0000-1447-5419}{Salmoli Ghosh},$^{25}$
\href{https://orcid.org/0000-0002-2421-1350}{Pierre Guillard},$^{13}$
\href{https://orcid.org/0000-0001-7271-7340}{Julie Hlavacek-Larrondo},$^{14,15}$\\
\normalfont\large \href{https://orcid.org/0000-0002-0765-0511}{Ralph P. Kraft},$^{3}$
\href{https://orcid.org/0000-0001-5262-6150}{Yuan Li},$^{16}$
\href{https://orcid.org/0000-0001-5226-8349}{Michael A. McDonald},$^{4}$
\href{https://orcid.org/0000-0002-2622-2627}{Brian R. McNamara},$^{26}$
\href{https://orcid.org/0000-0001-6421-054X}{Christopher P O'Dea},$^{17,18}$
\href{https://orcid.org/0000-0002-3471-981X}{Patrick Ogle},$^{19}$\\
\normalfont\large \href{https://orcid.org/0000-0003-0344-2704}{J. B. Raymond Oonk},$^{27}$
\href{https://orcid.org/0000-0001-9879-7780}{Fabio Pacucci},$^{3}$
\href{https://orcid.org/0000-0002-3984-4337}{Scott W. Randall},$^{3}$
\href{https://orcid.org/0000-0001-5208-649X}{H. R. Russell},$^{12}$
\href{https://orcid.org/0000-0001-9633-5750}{Philippe Salomé},$^{7}$\\
\normalfont\large \href{https://orcid.org/0000-0002-9714-3862}{Aurora Simionescu},$^{28}$
\href{https://orcid.org/0000-0002-3886-1258}{Yuanyuan Su},$^{20}$
\href{https://orcid.org/0000-0001-5880-0703}{Ming Sun},$^{21}$
\href{https://orcid.org/0000-0001-8176-7665}{Prathamesh Tamhane},$^{21}$
\href{https://orcid.org/0000-0003-1809-2364}{Belinda Wilkes},$^{3}$
\href{https://orcid.org/0000-0002-2289-5541}{Keduse Worku}$^{29}$\\
\normalfont\normalsize\textit{Affiliations are listed at the end of the paper.}
}
\date{}
\pubyear{\the\year{}}

\AtBeginDocument{\csletcs{r@fig:h2_flux_maps}{r@fig:extraction_apertures}}

\begin{document}
\raggedbottom
\label{firstpage}
\pagerange{\pageref{firstpage}--\pageref{LastPage}}
\maketitle

\begin{abstract}
Mechanical feedback from supermassive black holes offsets much of the radiative cooling in cool-core galaxy clusters, but how this feedback couples to the gas that has already condensed remains poorly understood. We investigate this coupling using JWST MIRI/MRS and NIRSpec spectroscopy of warm molecular hydrogen (\htwo\unskip) across the central $\sim 10$ kpc of the Abell 2597 brightest cluster galaxy, reaching spatial resolutions of $\sim 250$ pc. The warm molecular gas forms narrow filaments and knots around the radio lobes and shares the bulk motions of the ionized gas, although the latter exhibits broader emission lines. The estimated $\sim 8 \times 10^7$ \msun\ reservoir of warm \htwo\ would radiate its thermal energy in $\sim 10^2$ years at its observed luminosity, requiring continued heating or replenishment. The vibrational \htwo\ levels are systematically underpopulated relative to the rotational ladder, favoring collisional excitation, and gas in selected regions bordering the radio lobes is $\sim 25-40$ K warmer than in nearby comparison regions. Magnetized shock models broadly reproduce the observed \htwo\ excitation, with a 60 \kms\ shock model requiring $\sim3$\% of the total mechanical power inferred from the X-ray cavities ($\sim2\times10^{44}$ erg s$^{-1}$) to reproduce the luminosity of selected rotational \htwo\ lines. However, because we observe broadly similar \htwo\ excitation near and far from the radio lobes, heating likely extends beyond sites of direct jet--cloud interaction, potentially through turbulent dissipation, X-ray irradiation, or cosmic rays. Our results support a picture in which black hole feedback regulates not only the supply of cold gas but also its physical state, heating and stirring the fuel available for star formation without necessarily expelling it.
\end{abstract}


\begin{figure*}
    \includegraphics[width=\textwidth]{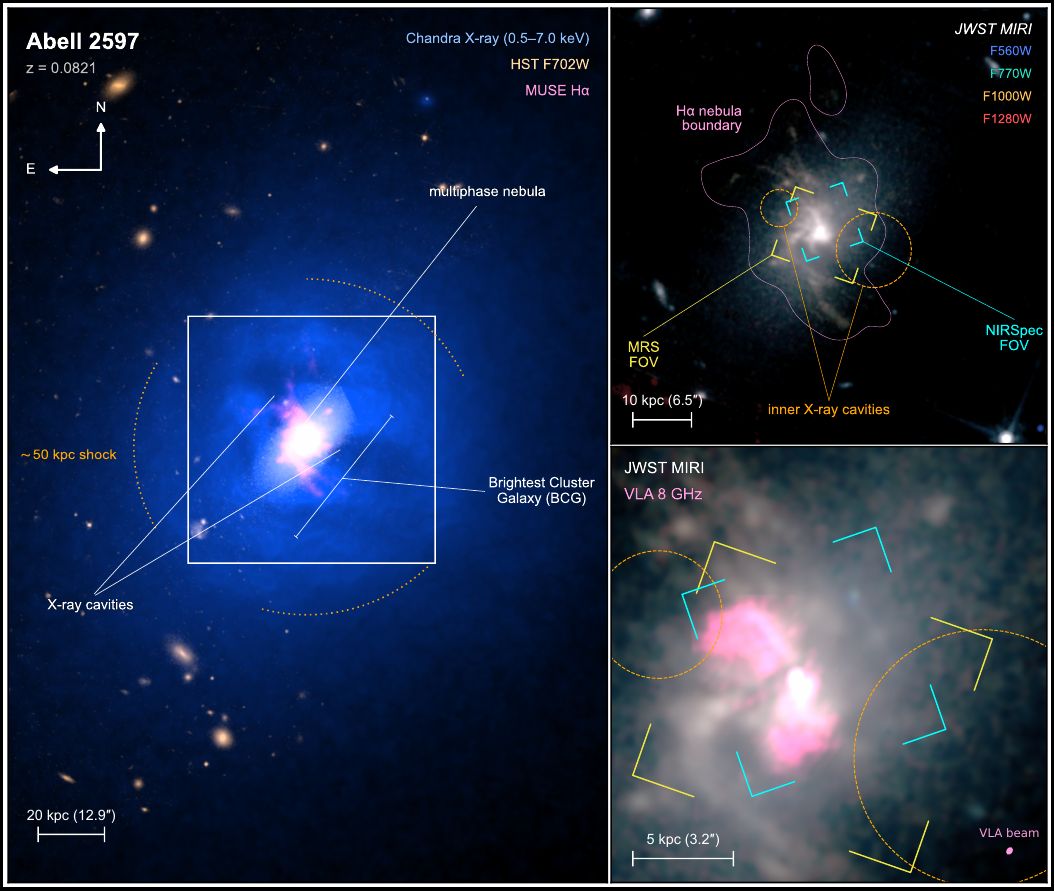}
   \caption{Multiwavelength view of Abell 2597. \textit{Left:} \textit{Chandra} 0.5--7.0 keV X-rays trace the hot intracluster medium (blue), \textit{HST} F702W traces the stellar light from cluster galaxies (white), and MUSE H$\alpha$ traces the ionized filaments (pink). Dark pockets in the X-ray atmosphere are cavities carved out by expanding radio lobes powered by the BCG's supermassive black hole, two of which are labeled. Dotted orange arcs mark a weak shock front at a radius of $\sim50$ kpc, driven into the hot atmosphere by an earlier episode of AGN activity. \textit{Top right:} A four-band JWST/MIRI image (F560W, F770W, F1000W, and F1280W) captures the mid-infrared emission from gas and dust within the central $74\times74$ kpc of the cluster. The pink contour outlines the H$\alpha$ nebula shown on the left, dashed orange circles mark the inner X-ray cavities, and yellow and cyan rectangles mark the MRS and NIRSpec IFU fields of view, respectively. \textit{Bottom right:} A closer view of the central $22\times22$ kpc, overlaid with VLA 8.44 GHz radio emission (pink) tracing the most recent episode of jet activity from the SMBH. The pink ellipse marks the VLA beam.}
    \label{fig:overview}
    \label{fig:miri_lines}
\end{figure*}

\begin{figure*}
    \includegraphics[width=\textwidth]{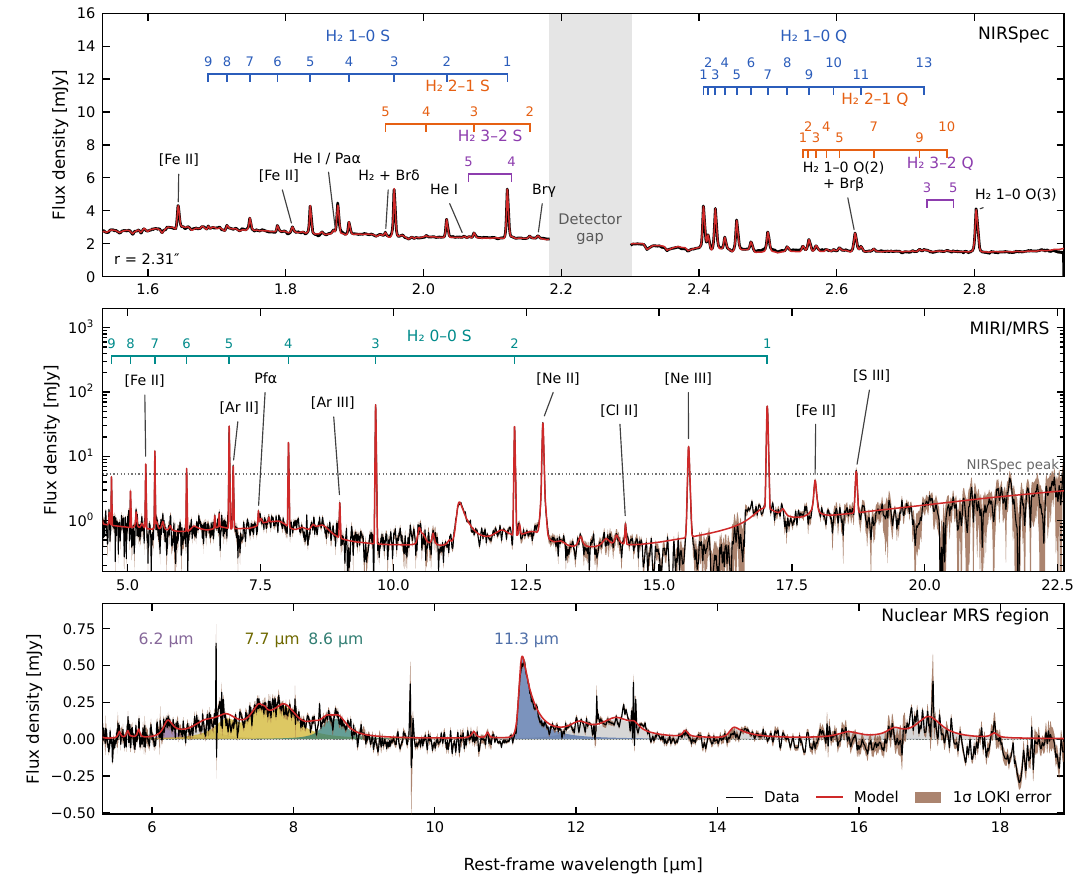}
    \caption{Rest-frame JWST spectra of the A2597 BCG. \textit{Top and middle:} NIRSpec G235H/F170LP and MIRI/MRS spectra extracted from the $2\farcs31$-radius total aperture (Figure \ref{fig:extraction_apertures}). Labels identify lines detected at S/N $>3$: pure rotational \htwo\ in teal, ro-vibrational 1--0, 2--1, and 3--2 \htwo\ in blue, orange, and purple, respectively, and all other lines in black. The gray region marks the NIRSpec detector gap, and the dotted horizontal line marks the peak NIRSpec flux density for comparison with MRS. \textit{Bottom:} MRS spectrum of the $0\farcs80$-radius nuclear aperture after subtracting the stellar and thermal dust continua and emission lines, revealing the polycyclic aromatic hydrocarbon (PAH) bands. Colored and gray profiles mark prominent and less certain PAH components, respectively. In all panels, black curves show the data, red curves the LOKI models, and brown bands the $1\sigma$ uncertainties. Both MRS spectra, models, and uncertainties are Gaussian-smoothed for display ($\sigma=5$ spectral channels).}
    \label{fig:jwst_spectra}
\end{figure*}

\begin{table*}
\centering
\caption{\textsc{Summary of Abell 2597 Observations}}
\label{tab:observations}
\begingroup
% \scriptsize
\setlength{\tabcolsep}{3pt}
\renewcommand{\arraystretch}{1.05}
\begin{tabularx}{\textwidth}{@{}p{0.12\textwidth}p{0.22\textwidth}c p{0.24\textwidth}X@{}}
\hline

    Waveband/Line &
    Facility / Instrument &
    Exp. Time &
    Prog./Obs.ID (Date) &
    Reference\\[0pt]
    (1) &
    (2) &
    (3) &
    (4) &
    (5) 
 \\
\hline
X-ray (0.2 - 10 keV)& \textit{Chandra}  ACIS-S/VFAINT & 52.20 ks & 6934 (2006 May 1) & \citet{tremblay_multiphase_2012, tremblay_residual_2012} \\
\nodata   &  \nodata  &  60.11 ks & 7329 (2006 May 4) & \citet{tremblay_multiphase_2012, tremblay_residual_2012} \\
\nodata    &  \nodata  &  69.39 ks & 19596 (2017 Oct 8) & \citetalias{omoruyi_deep_2026} \\
\nodata   &  \nodata   &  44.52 ks & 19597 (2017 Oct 16) & \nodata \\
\nodata &  \nodata  &  14.34 ks & 19598 (2017 Aug 15) & \nodata \\
\nodata  &   \nodata   &  24.73 ks & 20626 (2017 Aug 15) & \nodata \\
\nodata  & \nodata  &  20.85 ks & 20627 (2017 Aug 17) & \nodata \\
\nodata &  \nodata  &  10.92 ks & 20628 (2017 Aug 19) & \nodata \\
\nodata  &  \nodata  &  56.36 ks & 20629 (2017 Oct 3) & \nodata \\
\nodata   &  \nodata   &  53.4 ks & 20805 (2017 Oct 5) & \nodata \\
\nodata    & \nodata  &  37.62 ks & 20806 (2017 Oct 7) & \nodata \\
\nodata   &  \nodata  &  79.85 ks & 20811 (2017 Oct 21) & \nodata \\
\nodata  &  \nodata  &  62.29 ks & 20817 (2017 Oct 19) & \nodata \\
\hline
FUV Continuum & HST ACS/SBC F150LP & 8141 s & 11131 (2008 Jul 21) & \citet{tremblay_far-ultraviolet_2015} \\
\hline
Optical & HST WFPC2 F450W & 2100 s & 6228 (1995 May 07) & \citet{koekemoer_extended_1999} \\
\nodata  & HST WFPC2 F702W & 2100 s & 6228 (1995 May 07) & \citet{holtzman_star_1996} \\
\nodata & VLT/UT4 MUSE & 2700 s & 094.A-0859(A) (2014 Oct 11) & \citet{tremblay_galaxy-scale_2018} \\
\hline
Infrared & VLT SINFONI \textit{K}-band & 8.5 h & (2005 Jul-Aug) & \citet{oonk_distribution_2010} \\
\nodata & VLT SINFONI + AO & 3600 s & 093.B-0638(C) (2014 Jul 19) & \citetalias{omoruyi_deep_2026} \\
\nodata & JWST NIRSpec/IFU G235H & 11,680 s & 4094 (2024 Oct 31) & this paper \\
\nodata & JWST MIRI/MRS & 1668 s & 4094 (2023 Nov 12--13) & this paper \\
\nodata & \nodata & 1668 s & 4094 (2024 Oct 31) & this paper \\
\nodata & JWST MIRI F560W, F770W, F1000W &  555 s & 4094 (2023 Nov 12--13) & this paper \\
\nodata & JWST MIRI F560W, F770W, F1280W & \nodata & 4094 (2024 Oct 31) & this paper \\
\nodata & Spitzer MIPS (24, 70, 160 \micron) & 140, 150, 60 s & 13371904 (2005 Jun 18) & \citet{donahue_pahs_2011} \\
\hline
mm (\co) & ALMA Band 6/213 GHz & 3 hr & 2012.1.00988.S (2013 Nov 17–19) & \citet{tremblay_galaxy-scale_2018} \\
\hline
Radio &  VLA  A array (8.44 GHz) & 15 min & AR279 (1992 Nov 30) & \citet{tremblay_residual_2012} \\
\nodata & VLA  A array (4.99 GHz) & 95 min & BT024 (1996 Dec 7) & \citet{taylor_h_1999} \\
\nodata & VLA A array (1.3 GHz) & 323 min & BT024 (1996 Dec 7) & \citet{taylor_h_1999} \\
\nodata & VLA A array (330 MHz)& 180 min & AC647 (2003 Aug 18) & \citet{clarke_low-frequency_2005} \\
\nodata & VLA B array (330 MHz) & 138 min & AC647 (2003 Jun 10) & \citet{clarke_low-frequency_2005} \\
\hline
\end{tabularx}
\endgroup
\par\vspace{2pt}\noindent\parbox{\textwidth}{\footnotesize\textit{Notes.} New and archival observations are ordered by wavelength. (1) Waveband or line; (2) facility and instrument; (3) on-source exposure time; (4) program/observation ID and observation date; (5) references.}
\end{table*}

\section{Introduction}
\label{sec:intro}
Brightest cluster galaxies (BCGs) at the centers of cool-core galaxy clusters harbor dense X-ray atmospheres whose short radiative cooling times would, in the absence of heating, drive massive cooling flows onto the central galaxy \citep{fabian_cooling_1994}. Mechanical feedback from the central active galactic nucleus (AGN) through radio jets and the cavities they inflate is generally believed to offset this cooling \citep{mcnamara_heating_2007,fabian_observational_2012,donahue_baryon_2022}, but the balance is not exact: residual cooling and condensation continue to produce massive, kpc-scale reservoirs of multiphase gas, from $\sim10^4$ K ionized filaments to $\sim10$ K cold molecular clouds \citep{heckman_dynamical_1989,crawford_extended_2005,olivares_ubiquitous_2019}. How mechanical feedback couples to this condensed gas remains poorly understood, despite its importance as the fuel for both star formation and black hole accretion.

In many BCGs, and more generally radio galaxies, emission from warm molecular hydrogen (\htwo\unskip; $T \sim 10^2$--$10^3$ K) is unusually luminous relative to their rates of star formation \citep{donahue_pahs_2011,ogle_jet-powered_2010}. In cool-core BCGs, the emission is also too luminous to arise simply from gas cooling through these temperatures \citep{jaffe_molecular_1997,donahue_hubble_2000}, implying an additional source of energy within the condensed gas. Given the prevalence of powerful radio jets in these systems, AGN feedback is a leading candidate for this heating, making warm \htwo\ emission a potential probe of how mechanical feedback couples to the cold molecular reservoir. Understanding this coupling may have implications beyond cluster cores: recent constraints from fast radio burst dispersion measures, weak lensing, and cosmological simulations suggest that AGN feedback redistributes baryons out to and beyond halo virial radii, contributing to the apparent baryon depletion of galaxies and groups \citep{schaye_flamingo_2023, siegel_joint_2025, connor_gas-rich_2025}. Although massive clusters retain a larger fraction of their baryons than their lower-mass counterparts, their cores still provide an excellent laboratory in which the radio jets, cavities, and surrounding gas, spanning temperatures from $\sim10^7$ to $\sim10$ K, can all be spatially resolved and examined in detail.

In this paper, we focus on Abell 2597 (hereafter A2597; $z = 0.0821$), a nearby cool-core cluster with a rich history of multiwavelength observations (Figure \ref{fig:overview}). Residual cooling from its X-ray atmosphere has produced a $\sim10^9$ \msun\ filamentary nebula spanning the inner $\sim30$ kpc that wraps around the radio lobes and X-ray cavities in projection \citep{mcnamara_blue_1993, voit_deep_1997, koekemoer_extended_1999, mcnamara_alignment_1999, odea_hubble_2004, tremblay_far-ultraviolet_2015, mittal_constraining_2015}. Multi-frequency radio observations reveal a history of mechanical feedback on multiple scales: aged 330 MHz plasma overlaps the outer western and eastern cavities and extends nearly to the $\sim50$ kpc shock front, while younger 8.4 GHz lobes trace the inner cavities within the nebula (\citealp{clarke_low-frequency_2005}; \citealp{omoruyi_deep_2026}, hereafter O26). The multiphase gas kinematics also reveal evidence of both accretion and feedback: ALMA \co\ absorption features redshifted by $+240$ to $+335$ \kms\ against the AGN continuum trace cold clouds falling toward the nucleus and potentially fueling the black hole \citep{tremblay_cold_2016}, while VLT/MUSE observations reveal dynamical stirring and possible entrainment of the ionized gas by the radio jets (\citealp{tremblay_galaxy-scale_2018}; hereafter T18). Although these observations establish a dynamical connection between the radio source and the multiphase nebula, the amount of energy transferred to the molecular gas and the mechanisms by which it is dissipated remain largely unconstrained.

Here, we present JWST MIRI/MRS and NIRSpec integral-field spectroscopy of the central $\sim10$ kpc of A2597, building on previous infrared studies of its warm molecular gas. Spitzer spectroscopy revealed molecular components at about 240 and 810 K (\citealp{donahue_pahs_2011}; hereafter D11) but lacked the spatial resolution to map their distribution within the nebula. VLT/SINFONI observations resolved the ro-vibrational \htwo\ emission on $\sim 1.5$ kpc scales but probed only the much hotter ($\sim2300$ K) molecular component (\citealp{oonk_distribution_2010}; hereafter O10). JWST now resolves both the rotational and ro-vibrational \htwo\ ladders on scales of $\sim0.25$--$1.5$ kpc, allowing us to map the excitation, mass, temperature distribution, and kinematics of the warm molecular gas. By combining these measurements with spatially resolved kinematics of the warm ionized gas and polycyclic aromatic hydrocarbon (PAH) diagnostics tracing interstellar dust, we investigate the contributions of young stars, jet-driven shocks, X-ray irradiation, and/or cosmic rays to the molecular emission, and how heating the condensed gas fits into the broader cycle of cooling, accretion and AGN feedback in A2597 and, more broadly, cool-core BCGs.  

This paper is organized as follows. Section 2 describes the observations, data reduction, and spectral fitting. Section 3 presents the distribution, kinematics, and excitation of the gas, together with the properties of the PAH emission. Section 4 examines the molecular heating mechanisms, their energetics, and their role in sustaining the multiphase reservoir. Section 5 summarizes our conclusions. We adopt $H_0 = 70$ km s$^{-1}$ Mpc$^{-1}$, $\Omega_{\rm M} = 0.27$, and $\Omega_\Lambda = 0.73$. At the redshift of A2597, $1^{\prime\prime}$ corresponds to 1.549 kpc, and the angular diameter and luminosity distances are 319.4 and 374.0 Mpc, respectively. Unless otherwise noted, images are centered on the BCG nucleus at R.A. $23^{\rm h}25^{\rm m}19.7^{\rm s}$ and decl. $-12^\circ07^\prime27^{\prime\prime}$ (J2000), with north up and east to the left.

\section{Observations and Data Reduction} \label{sec:jwstobs}

\subsection{JWST}
\label{subsec:jwstobs}

JWST observed Abell 2597 as part of Cycle 2 GO Program ID 4094 (PI: G. Tremblay) with the Mid-Infrared Instrument (MIRI) and Near Infrared Spectrograph (NIRSpec) over two visits on November 12--13, 2023, and October 31, 2024. Figure \ref{fig:jwst_spectra} shows the resulting reduced spectra, with Figure \ref{fig:extraction_apertures} defining the extraction apertures used for spectra displayed. Below, we describe the observation strategy and data reduction for each instrument. The analysis code and associated data products will be made publicly available upon publication.

\subsubsection{MIRI}
\label{subsubsec:miri}

MIRI's Medium Resolution Spectrometer (MRS) first observed A2597 on November 12--13, 2023 for 1668 seconds, using all three grating settings (SHORT, MEDIUM, and LONG), a four-point dither, and an equal-length blank-sky pointing. The 2023 background exposures contained a strong detector artifact, most prominent in Channel 3/4 LONG and fading over successive integrations. Consultation with the MIRI instrument team identified it as an instrumental artifact rather than due to an astrophysical source (Appendix \ref{app:miri_artifact}). We therefore repeated the observations on October 31, 2024 with the same setup, shifting the on-source pointing $0\farcs84$ southeast (PA $=147^\circ$). The data presented here combine both visits for all retained sub-bands except 3C, roughly doubling the on-source integration where the footprints overlap. For 3C, where the 2023 artifact was strongest (Figure \ref{fig:miri_artifact}), we use only the 2024 science and background exposures.

We reprocessed the MRS data with JWST pipeline v1.20.1 \citep{bushouse_jwst_2026} and reference files from CRDS context ``jwst\_1464.pmap''. Stage 1 applied the standard detector corrections, cosmic-ray detection, and ramp\footnote{A `ramp' refers to the accumulation of charge in a detector pixel over time, before readout.} fitting to produce calibrated slope images. To refine the bad-pixel mask, we first median-combined the dedicated background exposures for each detector, then subtracted each channel's median background level. Since the mid-infrared background is spatially uniform on detector scales, residual outliers identify warm, cold, or unstable pixels missed by the static mask. We flagged pixels with residual count rates outside $-0.20$ to $+0.25$ DN s$^{-1}$ on the short detector, $-0.25$ to $+0.20$ DN s$^{-1}$ in Channel 3, and $-0.40$ to $+0.25$ DN s$^{-1}$ in Channel 4. These pixels were flagged \textsc{DO\_NOT\_USE} in every science and background exposure.

Stage 2 applied the stray-light, fringe-flat, residual-fringe, and photometric calibrations. We enabled the detector-level residual-fringe correction because high-frequency fringing otherwise introduced roughly periodic structure into bright line profiles \citep{argyriou_nature_2020, argyriou_jwst_2023}. We caution that residual structure still remains in the spectra, and it primarily affects the fitting done for the weak, broad polycyclic aromatic hydrocarbon (PAH) features. 

In Stage 3, we subtracted a master background built from the dedicated sky exposures and applied the pipeline’s outlier detection. We then used \texttt{mingrad} to interpolate remaining bad pixels and reduce spurious negative dips before combining the dithered exposures into calibrated cubes and extracting 1D spectra. In the final combined MRS cube, the data-quality mask flagged 0.65\% of wavelength samples across the spaxels used for the spectral fits described in Section \ref{subsubsec:loki_line_fitting}.

The reduction produced twelve MRS sub-band cubes, with spatial sampling of
$0\farcs13$, $0\farcs17$, $0\farcs20$, and $0\farcs35$ per spatial pixel
(hereafter ``spaxel'') in Channels 1--4, respectively. Since the telescope’s thermal background is strongest in Channel 4\footnote{See the JWST User Documentation on \href{https://jwst-docs.stsci.edu/jwst-mid-infrared-instrument/miri-observing-modes/miri-medium-resolution-spectroscopy}{MIRI MRS wavelength coverage} and \href{https://jwst-docs.stsci.edu/known-issues/miri-known-issues/miri-mrs-known-issues}{known issues}.}, and the detector response declines toward the long-wavelength end of the channel, we excluded Channel 4 LONG (4C) because its spectrum shows strong residual oscillations (Figure \ref{app:ch4long}). The eleven retained sub-bands cover approximately 4.9–24.5 µm in the observed frame. 

We obtained parallel MIRI imaging of A2597 during the background MRS pointings. We used filters F560W, F770W, and F1000W in 2023, and F560W, F770W and F1280W in the repeat 2024 observations, F560W and F770W therefore have greater depth, while F1000W and F1280W have single-epoch coverage. We used the standard three-stage imaging pipeline to correct detector effects, perform background subtraction, WCS assignment, flat fielding, photometric calibration, and mosaic the exposures.

\subsubsection{NIRSpec}
\label{subsubsec:nirspec}

NIRSpec observed A2597 on October 31, 2024 with a four-point square IFU mosaic centered on the BCG. It covers $\sim6\arcsec\times6\arcsec$ ($\sim9\times9$ kpc$^2$) with the G235H/F170LP grating--filter combination, spanning 1.66 -- 3.17 \micron\ at a spectral resolution of $\sim90-150$ \kms. Four dithers at each mosaic position gave 16 exposures and 11,680 s on source. NIRSpec had no dedicated background observations.

We reduced the data using the same pipeline version and reference context in Section \ref{subsubsec:miri} but with the modifications stated below. During Stage 1, we increased the large cosmic-ray event expansion factor from the default of 2 to 5 because visual inspection showed residual halos in the slope images. The count-rate images were further cleaned using the \textsc{RegalJumper} package \citep{shajib_tdcosmo_2026}, which flagged count rates more than 0.5 DN s$^{-1}$ above twice or below half the local median, estimated with a $1\times11$ pixel kernel along the dispersion axis. We then proceeded to Stages 2 and 3, which assigned the wavelength solution and WCS, applied flat-field, pathloss, and photometric calibrations, and combined the four mosaic positions into a calibrated cube with $0\farcs1$ spaxels and an extracted 1D spectrum.

\begin{figure}
\centering
\includegraphics[width=\columnwidth]{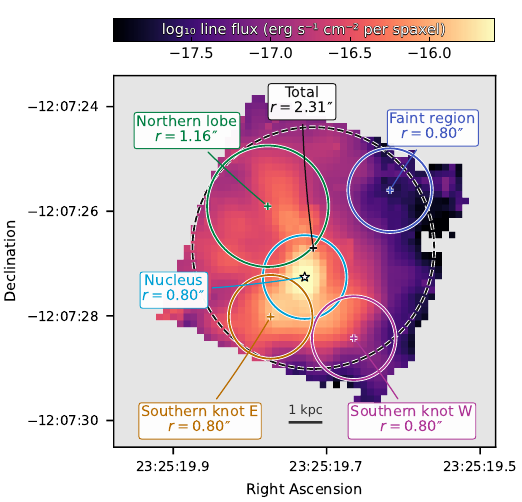}
\caption{Spectral extraction apertures overlaid on the MIRI/MRS \htwo\ 0--0 S(3) flux map. The dashed circle encloses the total aperture, while solid circles sample the nucleus, northern lobe, two bright southern knots, and a region of faint molecular emission. Crosses mark the aperture centers, and labels give their radii. The star marks the VLA 8.4 GHz radio core registered to the ALMA continuum position.}
\label{fig:extraction_apertures}
\end{figure}

\subsubsection{Emission Line and Stellar Continuum Fitting with LOKI}
\label{subsubsec:loki_line_fitting}

We fit the MRS and NIRSpec cubes with v3.8.0 of Likelihood Optimization of gas Kinematics in IFUs (LOKI), a Julia code for fitting optical and infrared IFU spectra \citep{reefe_loki_2025}. 

We first prepared the spectra for fitting by shifting the cubes to A2597's rest frame ($z=0.0821$), masking bad pixels and the NIRSpec detector gap, and interpolating residual NaNs. Despite the reduction described in Section \ref{subsubsec:nirspec}, we found the NIRSpec cube still contained unflagged spikes around 2.5 \micron in the rest frame. To correct this, we flagged deviations greater than $10\sigma$ from the local $5 \times 5$-pixel median as outliers across nine channels spanning 2.5005–2.5038 \micron, affecting 3.3\% of the spaxels examined. 

The MRS bands have different spatial sampling, so we resampled all eleven onto the Channel 1 SHORT grid ($0\farcs13$ pixels) to combine their spectra at common sky positions. We then extracted spectra from the six circular apertures shown in Figure \ref{fig:extraction_apertures} in both instruments. The total aperture radius of $2\farcs31$ ($\sim3.6$ kpc) is set by Channel 1's field of view, the smallest in MRS. The remaining apertures sample the nuclear region, northern and southern filaments, and a faint comparison region away from the bright filaments.

To account for the different contributions of stars and dust at near- and mid-infrared wavelengths, we modeled the NIRSpec and MRS continua separately. The NIRSpec spectra show prominent $K$-band CO bandheads near 2.3 \micron, formed by overlapping molecular absorption lines in the atmospheres of cool, evolved stars. These features constrain the underlying stellar continuum, which we fit with synthetic stellar spectra from the PHOENIX library \citep{husser_new_2013}. 

At mid-infrared wavelengths, thermal dust emission, PAH bands, and silicate absorption also shape the continuum. We modeled starlight with 25 stellar-population templates spanning 9--13.7 Gyr and thermal dust emission with modified blackbodies. We included PAH templates in the initial continuum fit, then refined individual bands with Drude profiles following \textsc{PAHFIT} \citep{smith_mid-infrared_2007}. To keep emission lines from biasing the continuum fit, we masked $\pm1000$ \kms\ around each line and $\pm5000$ \kms\ around \netwo\ 12.81 \micron, whose broad wings affected the nearby 12.7 \micron\ PAH feature. Uncertain continuum levels leave several PAH measurements poorly constrained (gray components in Figure \ref{fig:jwst_spectra}), especially the 17 \micron\ band, where overlapping MRS wavelength segments disagree. We used the fitted silicate absorption to correct line fluxes for dust attenuation, omitting a warm-silicate emission component because it was poorly constrained. Because some spaxel spectra poorly constrain the silicate optical depth, we restricted the spaxel fits to $0\leq\tau_{9.7}\leq0.42$, using the integrated nuclear spectrum to set the upper bound. Allowing deeper absorption in faint regions produced much larger flux corrections with little improvement in the fit. For the regional aperture spectra, the higher signal-to-noise allowed us to fit the absorption depths independently, without imposing a limit.

We then allowed LOKI to fit the emission lines in each cube in two ways: 1) with one Gaussian per line and 2) allowing a second Gaussian to capture additional velocity structure and/or broad wings if necessary. Because some lines are much weaker than others, fitting every transition independently would introduce many poorly constrained parameters. We therefore tied velocities and widths across lines expected to share kinematics, while leaving their fluxes independent. In NIRSpec, the ro-vibrational \htwo\unskip, \ion{H}{i}, and \fetwo\ lines formed separate groups, except \htwo\ 2--1 S(1), which was fit independently because of the detector gap. In MRS, we allowed the first components of \htwo\ 0--0 S(1)--S(5) to vary between bands to accommodate wavelength-calibration and instrumental-resolution differences, but tied their second components. The fainter S(6)--S(9) lines shared kinematics within each component, as did the \fetwo\ lines; \netwo\ was grouped with \ion{H}{i}, while \nethree\ and \sthree\ were fit separately. We selected between one and two components using an F-test on representative lines from each group and retained a second Gaussian when the nominal $p$-value was below 0.003 \citep{protassov_statistics_2002}. We also used the Akaike and Bayesian information criteria as an additional check on whether a second Gaussian was needed. Assuming independent errors between wavelength channels, both criteria favored allowing a second Gaussian in all six apertures for each instrument.

Finally, LOKI created line intensity and kinematics maps from the fitted profiles. We characterize each profile by its median velocity, $v_{50}$, and the width enclosing the central 80\% of its flux, $W_{80}=v_{90}-v_{10}$ \citep{harrison_kiloparsec-scale_2014}. We summed both Gaussians before measuring these quantities when the fit retained a second component. LOKI subtracts the instrumental $W_{80}$ in quadrature, assuming a Gaussian line-spread function. Intensity, velocity, and width maps require total-line S/N $\geq3$, and comparisons require a detection in each line.\footnote{For \netwo, we use $F/\sigma_F$ because the wide exclusion window prevented a robust local noise estimate.} Component maps also require that the F-test retained two Gaussians. We mask spaxels with unphysical measurements (e.g., line widths above $10^6\,\mathrm{km\,s^{-1}}$) in the corresponding line maps. For cross-channel comparisons, we match the cubes to the coarser PSF and spatial grid before fitting.

\begin{figure*}
    \centering
\includegraphics[width=\textwidth]{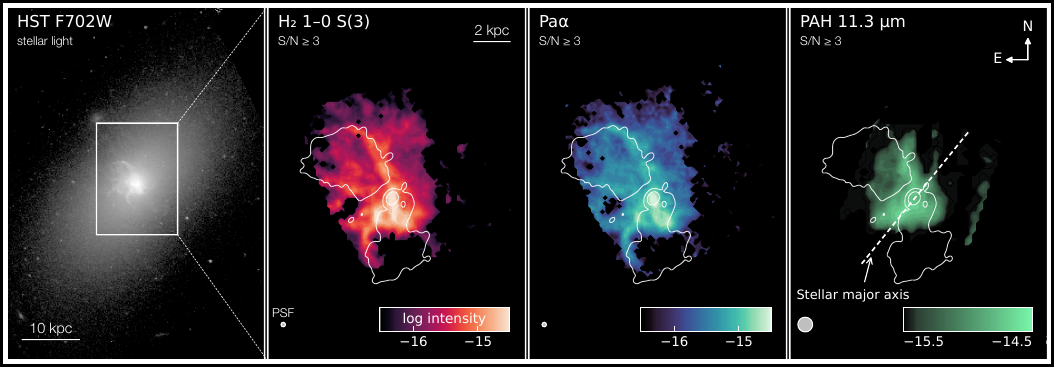}
\caption{\textit{Left to right:} HST F702W stellar light and surface brightness maps of \htwo\ 1--0 S(3), Pa$\alpha$, and continuum-subtracted 11.3\,\micron\ PAH emission. The molecular and ionized gas share bright knots near the nucleus and narrow filaments along the edges of the radio lobes. The PAH emission follows a similar filamentary structure. White contours trace VLA 8.4 GHz emission at $3\sigma$ and $48\sigma$ (0.23 and 3.64 mJy beam$^{-1}$, respectively). The dashed white line marks the projected stellar major axis ($141^\circ$ east of north), measured from the outer HST F702W isophotes from Figure \ref{fig:overview}  and centered on the radio core.}
    \label{fig:flux_gallery}
\end{figure*}

\subsubsection{Extinction Correction}
\label{subsubsec:extinction}

Although infrared observations are less affected by dust than optical observations, extinction can still bias the measured line fluxes. Since the molecular and ionized gas need not lie behind the same dust column, we assessed their extinction separately. For MRS, the fitted $9.7\,\micron$ silicate optical depth sets the mid-infrared extinction curve, which corrects \htwo\ and ionized-gas lines at their respective wavelengths. For NIRSpec, LOKI derives line attenuation from the stellar continuum with the \citet{calzetti_dust_2000} curve and $E(B-V)_\star=0.44E(B-V)_{\rm gas}$. We then test whether either phase needs a further correction using the LOKI-corrected line ratios.

Molecular extinction can be measured with \htwo\ ro-vibrational lines that share an upper energy level \citep[e.g.,][]{zannese_jwst_2025}. Each level has a vibrational quantum number $v$ and a rotational quantum number $J$, describing the molecule's vibrational and rotational states. Transitions from one upper $(v, J)$ level can end at different lower levels: for example, 1--0 S(1) and 1--0 Q(3) both start at $(v, J) = (1, 3)$. Since both lines sample the same upper-level population, so molecular physics fixes their intrinsic intensity ratio:
\begin{equation}
    \left(\frac{I_1}{I_2}\right)_{\rm int} = \frac{A_1 \lambda_2}{A_2 \lambda_1},
\end{equation}
where $I_1$ and $I_2$ are line intensities, $\lambda_1$ and $\lambda_2$ are rest wavelengths, and $A_1$ and $A_2$ are Einstein $A$ coefficients, the spontaneous emission rates. Differential extinction can shift this ratio, giving an additional visual extinction $A_V$
\begin{equation}
    A_V = {\frac{2.5}{k(\lambda_2) - k(\lambda_1)} \, \log_{10}}\!\left[\frac{(I_1/I_2)_{\rm LOKI}}{(I_1/I_2)_{\rm int}}\right],
\label{eq:av_pair}
\end{equation}
where $k(\lambda)\equiv A(\lambda)/A_V$ and $(I_1/I_2)_{\rm LOKI}$ is the ratio after LOKI's attenuation correction. We use wavelengths and Einstein $A$ coefficients from \citet{roueff_full_2019}. With no directly measured extinction curve for A2597, we adopt the \citet{gordon_one_2023} Milky Way law with $R_V=3.1$.

The G235H bandpass contains several suitable pairs connecting the 1--0 S, Q, and O branches, e.g., Q(3)/S(1) and Q(4)/S(2). We require both lines to have S/N$\ge10$, reject pairs with neighboring transitions within one $W_{80}$ of either line, using the width of the highest-S/N \htwo\ line in the aperture, and exclude negative-extinction estimates when selecting a positive correction, as these can arise from flux uncertainties or systematic errors. We restrict the extinction measurement to the bright 1--0 transitions, excluding lines potentially contaminated by the stellar CO bandheads (e.g., S(6), Q(6), and Q(8)). Accepted pairs in the total aperture give different extinctions: $A_V=0.94\pm0.45$ mag from Q(1)/O(3) and $2.14\pm0.21$ mag from S(5)/Q(7). To test how strongly additional extinction could change the inferred \htwo\ populations, we conservatively adopt the maximum $A_V$ measured in the total aperture, $A_V=2.14\pm0.21$ mag from S(5)/Q(7), and apply it uniformly to all regions. This choice maximizes the extinction correction to the near-infrared ro-vibrational \htwo\ lines relative to the mid-infrared rotational lines, but does not account for differing extinction across the region itself. The \htwo\ line fluxes were then corrected by $10^{0.4\, k(\lambda)\, A_V}$, leading to $\sim$ 5--38\% increases across the different lines. Unless stated otherwise, the aperture excitation fits, warm-mass estimates, and heating-model comparisons apply this additional screen after LOKI's correction to both MRS rotational and NIRSpec ro-vibrational H$_2$ fluxes. Tables \ref{tab:h2_total}, \ref{tab:ionized_lines}, and \ref{tab:stack_only} report extinction-corrected fluxes, while Table \ref{tab:channel_fluxes} uses observed fluxes for the comparison with \textit{Spitzer}.

For the ionized gas, we used the nuclear-aperture Pa$\alpha$/Br$\gamma$ ratio after the LOKI attenuation correction. We adopted the intrinsic Case B ratio from \citet{hummer_recombination-line_1987} for $T_e=10^4$ K and $n_e=10^3$ cm$^{-3}$, consistent with the electron density measured from the optical [\ion{S}{ii}] doublet \citepalias{tremblay_galaxy-scale_2018}. Applying the \citet{gordon_one_2023} extinction curve gives a poorly constrained additional $A_V=2.7\pm3.8$ mag. As an independent check, we summed the MUSE H$\alpha$ and H$\beta$ fluxes from \citetalias{tremblay_galaxy-scale_2018} within our nuclear and total apertures and inferred $A_V\approx1.0$ and $0.9$ mag, respectively. The extinction inferred from the total-aperture Balmer decrement would increase the observed Pa$\alpha$ flux by 12\%, close to the 15\% increase from LOKI's continuum-based attenuation estimate. The corresponding corrections to the observed [Ne II] and [Ne III] fluxes are only about 3\% each, with negligible effect on their ratio. We therefore retain the attenuation-corrected ionized-line fluxes from LOKI without applying a further correction.

\begin{figure*}
    \centering
\includegraphics[width=\textwidth]{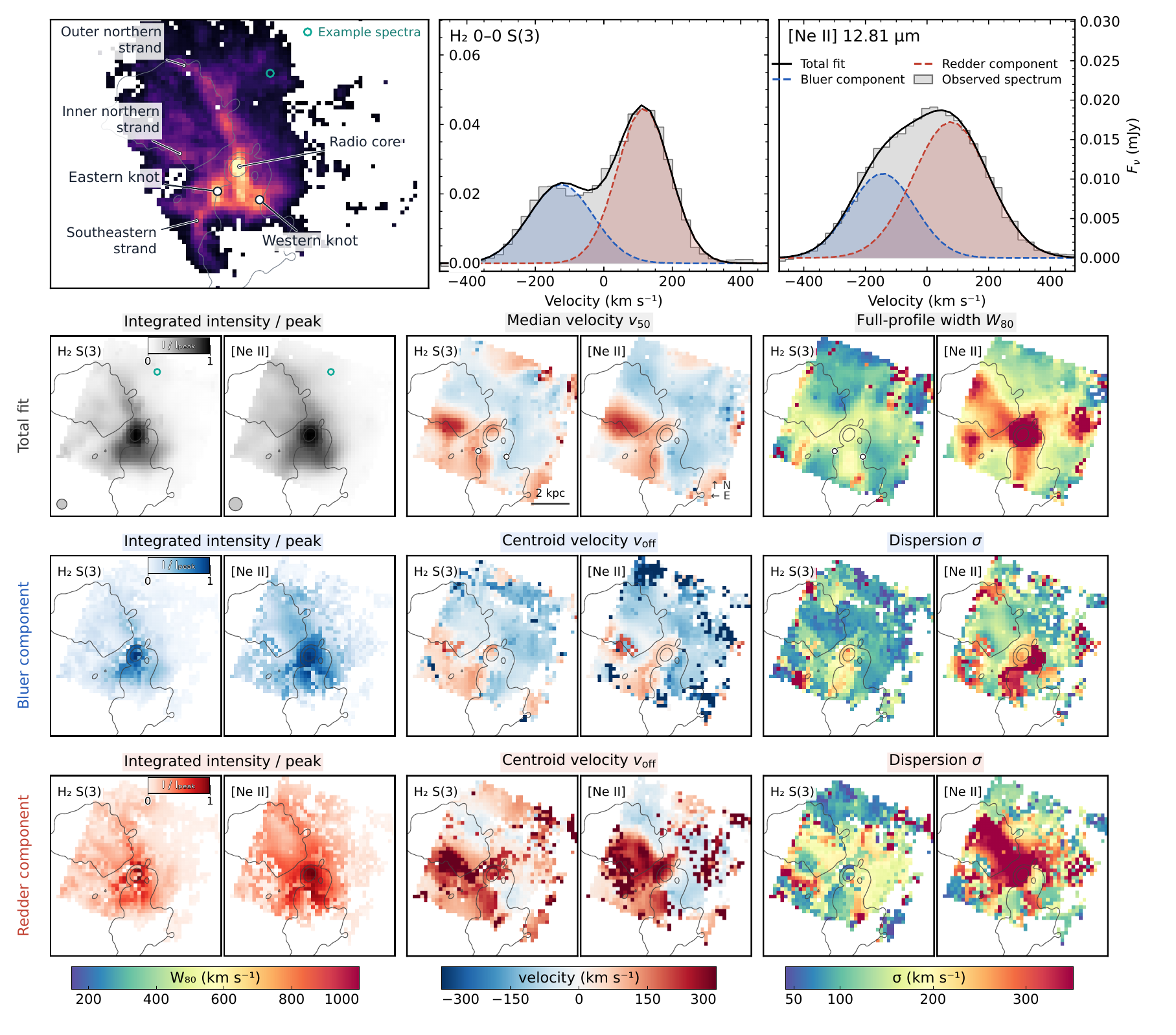}
\caption{Morphology and kinematics of the warm molecular and ionized gas. \textit{Top row:} The high-resolution NIRSpec \htwo\ 1--0 S(3) map resolves the individual molecular strands and knots discussed in Section \ref{subsubsec:distribution}. The adjacent MIRI/MRS spectra illustrate the two-component LOKI fits to \htwo\ 0--0 S(3) and \netwo\ 12.81\,\micron\ at the position marked by the teal circle. \textit{Second row:} Integrated intensity, median velocity ($v_{50}$), and width ($W_{80}$) maps of the full \htwo\ and \netwo\ profiles, shown on the left and right of each pair, respectively. The two gas phases share similar distributions and bulk motions, but the ionized gas exhibits substantially broader profiles. White dots mark the eastern and western knot peaks, and black contours trace the radio emission. \textit{Third and fourth rows:} Integrated intensity, centroid velocity ($v_{\rm off}$), and velocity dispersion ($\sigma$) of the bluer and redder Gaussian components, shown where the F-test favors two components. Each integrated-intensity map is normalized to 1.}
    \label{fig:kinematics}
\end{figure*}

\begin{figure*}
    \centering
    \includegraphics[width=\textwidth]{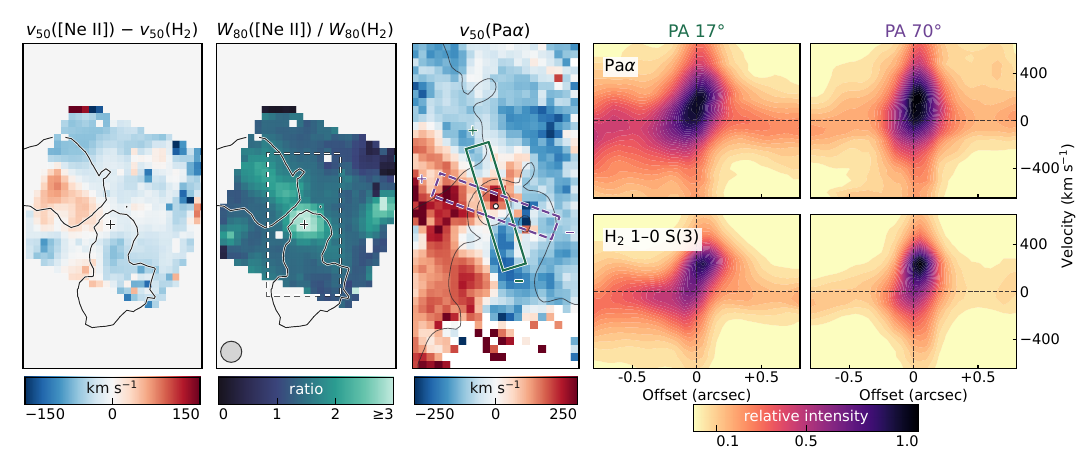}
    \caption{Kinematics of the warm molecular and ionized gas in A2597. The first two maps compare [Ne II] 12.81\,\micron\ and \htwo\ 0--0 S(3) using the median velocity difference ([Ne II] minus \htwo\unskip) and the $W_{80}$ ratio ([Ne II]/\htwo\unskip). Both maps require S/N $\geq3$ in both lines and are shown at a common resolution of $0\farcs61$ (gray circle). Contours trace the $3\sigma$ radio emission and crosses mark the radio core. The dashed box outlines the Pa$\alpha$ median velocity map, which shows both $0\farcs30$-wide slits centered on the radio core. The nuclear position--velocity diagrams on the right trace Pa$\alpha$ (top) and \htwo\ 1--0 S(3) (bottom) along the nuclear velocity gradient (PA $17^\circ$) and the parsec-scale VLBA jet axis (PA $70^\circ$). Dashed lines mark the nuclear position and systemic velocity. Both diagrams in each row share an intensity scale normalized to unity.}
    \label{fig:nuclear_pv}
\end{figure*}

\subsection{Archival Observations}
\label{subsec:archivalobs}

We supplement the JWST data with archival ALMA \co\ observations tracing the cold molecular gas and VLT/MUSE optical integral-field spectroscopy of the warm ionized gas \citep{tremblay_galaxy-scale_2018}. We also use \textit{Chandra} X-ray imaging tracing the hot gas \citepalias{omoruyi_deep_2026} and \textit{HST} optical, near-infrared, and ultraviolet imaging \citep{tremblay_far-ultraviolet_2015}. Additional spectroscopy includes VLT/SINFONI observations of the warm \htwo\ \citepalias{oonk_distribution_2010} and \textit{Spitzer} observations of \htwo\ and PAHs \citep{donahue_infrared_2007,donahue_pahs_2011}, while VLA radio continuum data trace the AGN's lobes \citep{taylor_h_1999,clarke_low-frequency_2005,birzan_radiative_2008,tremblay_residual_2012,omoruyi_deep_2026}.

\subsubsection{Positional Alignment}
\label{subsubsec:alignment}

Given the $\sim0\farcs1$--$0\farcs3$ absolute astrometric accuracy of JWST's instruments \citep{patapis_geometric_2024}, we registered the data to the ALMA nuclear continuum position. For the $0\farcs715\times0\farcs533$ synthesized beam of the ALMA observations, the nominal absolute astrometric uncertainty is $\sim0\farcs03$, providing a more precise reference for aligning our multiwavelength dataset. Before registration, the NIRSpec and MRS centroids differed by $0\farcs117$. We corrected the world-coordinate reference points by shifting NIRSpec by $-0\farcs015$ in R.A. and $+0\farcs484$ in declination, and MRS by $-0\farcs013$ and $+0\farcs367$, respectively. After registration, the JWST nuclear centroids are consistent with the ALMA-registered radio core.

\section{Results}
\label{sec:results}

JWST detects nine pure rotational \htwo\ lines, dozens of ro-vibrational lines, and a series of low-ionization and recombination lines in the central A2597 BCG. Tables \ref{tab:h2_total} and \ref{tab:ionized_lines} in Appendix \ref{app:line_fluxes} present the measured fluxes, and Appendix \ref{app:stack_only} discusses additional lines identified in the spaxel fits. No coronal lines are confidently detected.

\subsection{Warm Molecular Hydrogen}
\label{subsec:h2_results}

We identify nine pure rotational \htwo\ lines, 0--0 S(1)--S(9), and dozens of ro-vibrational lines in the 1--0, 2--1, and 3--2 bands (Table \ref{tab:h2_total}). These lines reveal a network of narrow molecular filaments and knots surrounding the radio lobes, with complex, overlapping velocity components and motions distinct from those of the stars. The molecular gas is also locally warmer along the lobe edges, and its excitation favors collisional heating. Despite containing a substantial mass of $\sim8\times10^7$ \msun, the warm molecular reservoir would radiate away its thermal energy in about a century, raising the question of how energy is deposited into and dissipated within the molecular gas.

\subsubsection{Gas Distribution}
\label{subsubsec:distribution}

Although the warm \htwo\ is cospatial with the $\sim30$ kpc ionized H$\alpha$ nebula, its emission is brightest within the central few kiloparsecs (Figure \ref{fig:overview}). To assess how much of the warm molecular emission falls within our field of view, we compare the S(2) and S(3) fluxes integrated over the MIRI sub-band 3A footprint (50.4 arcsec$^2$) and the full Channel 2 footprint (33.5 arcsec$^2$), respectively, with the \textit{Spitzer} measurements of \citetalias{donahue_pahs_2011}. The combined JWST flux accounts for 72\% and 74\% of the published \textit{Spitzer} flux in our one- and two-component fits, respectively, after converting the published \textit{Spitzer} fluxes to the observed frame (Table \ref{tab:channel_fluxes}). However, D11 extracted both lines from a $9\arcsec\times3\farcs6$ aperture (Figure \ref{fig:spitzer_jwst_footprints}) and scaled their spectrum by a factor of 3.42 to match their broadband photometry. Our observations thus recover most of the previously reported rotational emission, although the continuum-based scaling of the \textit{Spitzer} spectrum prevents us from determining what fraction of the remaining emission lies beyond the MIRI/MRS footprints.

The \htwo\ 1--0 S(3) map in Figure \ref{fig:flux_gallery} resolves the central molecular emission into narrow filaments and compact knots surrounding the radio lobes, revealing the internal structure of the northern and southern filaments previously identified with SINFONI at a seeing-limited resolution of $\sim1\arcsec$ \citepalias{oonk_distribution_2010}. We label these structures in the upper-left panel of Figure \ref{fig:kinematics}. The outer northern strand extends $\sim3\arcsec$ along the edge of the northern lobe before branching westward, while the inner northern strand follows the lobe's underside for $\sim2\arcsec$ before curving back toward the inner radio contours. Just south of the nucleus, two bright knots to the east and west dominate the emission, with a faint southeastern strand extending from near the eastern knot along the edge of the southern radio lobe. Emission from the 2--1 transitions is largely confined to the nucleus, the southern knots, and the innermost regions of the northern filament (Appendix Figure \ref{appfig:h2_atlas}).

\begin{figure*}
    \centering
    \includegraphics[width=\textwidth]{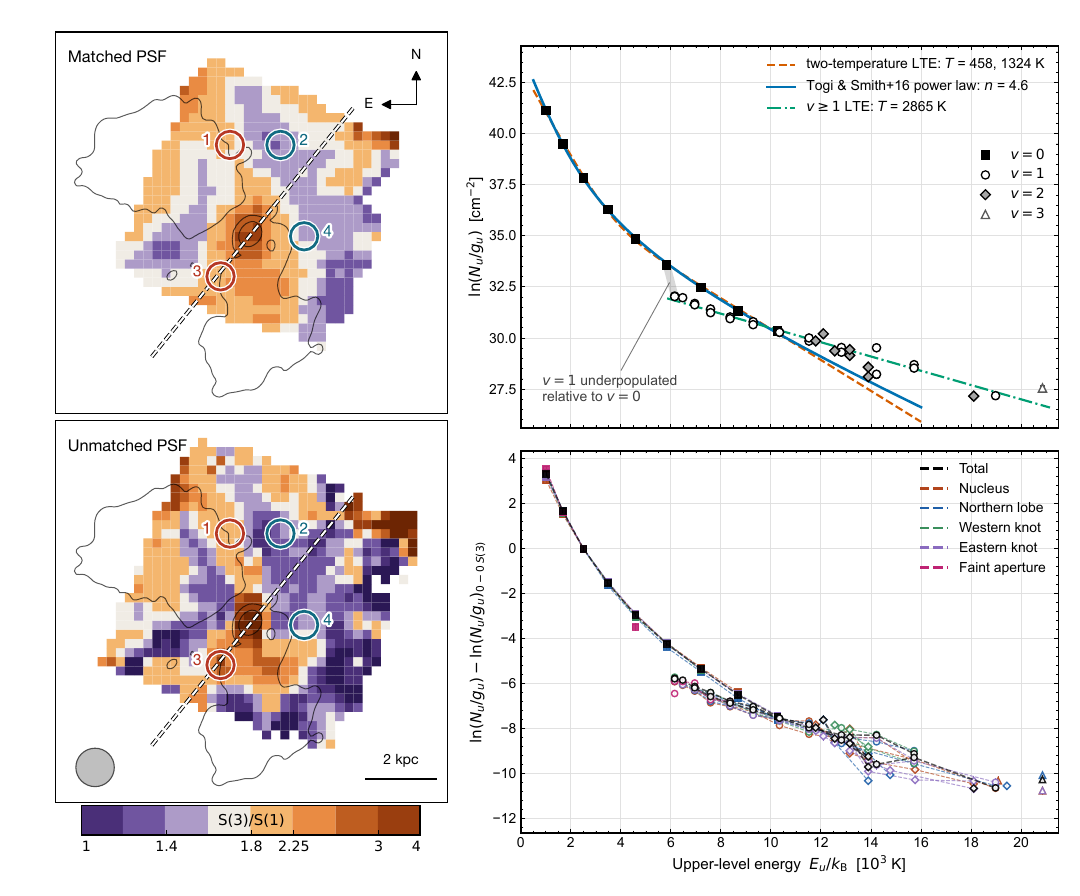}
    \caption{\htwo\ excitation in A2597. The maps on the left show the \htwo\ 0--0 S(3)/S(1) flux ratio with (top) and without (bottom) PSF matching, both on the native S(3) grid. For the upper-left map, we smooth S(3) to the S(1) line's resolution, shown by the gray circle in the lower-left map. The $0\farcs51$-diameter apertures sample the northern filament (1), gas immediately to its west (2), the southern radio-lobe edge (3), and gas outside the lobe at the same projected nuclear distance (4). Both maps reveal elevated excitation temperatures along portions of the radio lobes. The upper-right excitation diagram shows the total-aperture rotational ladder with a two-temperature LTE fit (dashed orange) and a continuous power-law temperature distribution (\citealp{togi_lighting_2016}; solid blue). A separate single-temperature LTE fit to the $v\geq1$ populations gives an excitation temperature of $\sim2900$ K (dash-dotted green). Where the ladders overlap in energy, the measured $v=1$ populations generally lie below the rotational ladder. The lower-right diagrams show the six extraction apertures normalized to the \htwo\ 0--0 S(3) population. Dashed lines connect the measured populations within each vibrational ladder and branch.}
    \label{fig:ratio_maps}
    \label{fig:excitation}
\end{figure*}

\subsubsection{Velocity Structure}
\label{subsubsec:velocity}

To investigate the motions of these molecular structures, we examine the velocity field traced by the bright \htwo\ 0--0 S(3) line. The rotational and ro-vibrational lines trace similar large-scale motions, and we defer the comparison with the ionized gas to Section \ref{subsubsec:ion_gas}. The second row of Figure \ref{fig:kinematics} shows the integrated intensity, median velocity ($v_{50}$), and line width ($W_{80}$) of the full line profiles, represented by the black curves in the spectra above. Although red- and blueshifted regions are interspersed throughout the nebula, a broad velocity asymmetry is apparent across the bend in the 8.4 GHz radio structure, with predominantly blueshifted gas to the northwest and redshifted gas to the southeast. Closer to the nucleus, the velocity field exhibits a swirl-like pattern, with redshifted emission in the eastern knot and blueshifted emission in the western knot.

The median velocity map, however, masks much of the complexity of the gas motions. The example \htwo\ spectrum in the top-right panels of Figure \ref{fig:kinematics} shows two velocity components overlapping along a single line of sight, which we distinguish as bluer and redder based on their relative velocities. The F-test (Section \ref{subsubsec:loki_line_fitting}) favors two components in approximately 86\% of the spaxels with detected \htwo\ 0--0 S(3), with a median centroid separation of $\sim130$ \kms.\footnote{In 90\% of MRS spaxels where the F-test retained a second Gaussian in at least one line group, both AIC and BIC also favored the fit allowing two components.}  Similar overlapping components are observed in CO(2--1) within the central $\sim10$ kpc (\citetalias{tremblay_galaxy-scale_2018}, Figure 9). The decomposed intensity maps show that both components extend throughout the nebula, rather than being confined to the predominantly blueshifted and redshifted regions of the total-profile map. Both retain the broad northwest--southeast velocity asymmetry, indicating that this pattern does not arise solely from their spatial overlap. However, we caution against interpreting the two fitted components as distinct physical structures, as unresolved line-of-sight motions can produce similar profiles.

The warm molecular gas does not closely follow the stellar velocity field, with velocities differing by more than 100 \kms\ in about 40\% of the spaxels where both can be measured (Appendix \ref{app:stellar_kin}), consistent with \citetalias{tremblay_galaxy-scale_2018}. The broadest \htwo\ profiles occur near the nucleus and in the eastern knot, suggesting that the radio source may be what's primarily influencing the gas motions. \citetalias{oonk_distribution_2010} suggested that the broad lines between the lobes could arise from a turbulent wake produced by the AGN's motion through the surrounding medium, interpreting the radio morphology as a possible wide-angle tail. However, VLBA imaging shows that the current jet axis aligns in projection with the northern lobe (Figure 3 of \citetalias{omoruyi_deep_2026}), supporting earlier suggestions that the southern lobe was deflected \citep{sarazin_comparison_1995,taylor_h_1999,pollack_vla_2005,tremblay_multiphase_2012}. VLT/MUSE electron-density maps also reveal dense ionized gas extending parallel to the northern lobe \citep[Figure 14b of][]{tremblay_galaxy-scale_2018}, potentially marking the site of interaction between the radio source and the surrounding gas. We discuss the possible role of jet--cloud interactions in the molecular gas motions and heating in Section \ref{subsubsec:shocks}.

Despite the disordered large-scale motions, a compact circumnuclear disk may still be present. Redshifted CO absorption reveals cold gas moving toward the nucleus of A2597 \citep{tremblay_cold_2016}, some of which could settle into a disk similar to those observed in the Perseus BCG, NGC 1275 \citep{oosterloo_closing_2024}, and more recently the Centaurus BCG, NGC 4696 \citep{hlavacek_larrondo_centaurus_2026,marquis_mapping_2026}. We investigate this possibility using position--velocity (PV) diagrams of Pa$\alpha$ and \htwo\ 1--0 S(3), extracted along two $0\farcs30$-wide slits centered on the radio core (Figure \ref{fig:nuclear_pv}, right). The first slit follows the nuclear velocity gradient at PA $17^\circ$, while the second follows the projected parsec-scale VLBA jet at PA $\sim70^\circ$. Both lines reveal a compact velocity gradient, with redshifted emission northeast of the nucleus and near-systemic and blueshifted emission extending southwest. In both tracers, the velocity contrast is stronger along the $17^\circ$ slit than along the jet axis. \citetalias{oonk_distribution_2010} also reported a velocity gradient suggestive of rotation in A2597, measuring velocities of about $\pm80$ \kms\ along a $1\arcsec$-wide slit at PA $105.5^\circ$, centered 1 kpc south of the stellar nucleus. The nuclear gradient observed here resembles that of the molecular and ionized gas in the circumnuclear disk in Centaurus. However, a disk comparable in size to that in Centaurus ($\sim120$ pc in radius) or the smaller disk in NGC 1275 would be unresolved at our NIRSpec resolution of $\sim250$ pc, preventing us from disentangling the contributions of disk rotation and a possible jet-driven outflow to the observed velocity field.

\subsubsection{Collisional Excitation}
\label{subsubsec:excitation}

If the jets are continuously stirring the warm molecular gas, they should leave a measurable imprint on its excitation. To investigate this possibility, we use the detected \htwo\ transitions to construct excitation diagrams. For optically thin emission, the upper-level column density is given by
\begin{equation}
N_u = (1+z)^4\frac{4\pi \lambda_{ul}}{hc}\frac{I_{ul,\rm obs}}{A_{ul}},
\label{eq:column}
\end{equation}
where $I_{ul,\rm obs}$ is the observed line surface brightness, integrated over velocity and corrected for attenuation, $\lambda_{ul}$ is the rest wavelength, and the factor $(1+z)^4=1.37$ converts the observed surface brightness to the emitted value. An excitation diagram plots $\ln(N_u/g_u)$ against the upper-level energy $E_u/k_B$, where $g_u$ is the statistical weight. Under single-temperature local thermodynamic equilibrium (LTE), the populations follow a Boltzmann distribution, $N_u/g_u \propto e^{-E_u/k_BT}$, so the points fall on a straight line with slope $-1/T$. The relative populations of two energy levels therefore measure the excitation temperature.

We mapped spatial variations in the excitation temperature using the \htwo\ 0--0 S(3)/S(1) line ratio shown on the left of Figure \ref{fig:ratio_maps}. At matched spatial resolution, selected regions bordering the radio lobes are about 25--40 K warmer than nearby gas.\footnote{Since S(3) lies in the 9.7\,\micron\ silicate absorption trough, extinction could affect the inferred temperature contrasts. However, omitting the correction or relaxing the optical-depth cap changes the contrasts by at most $\sim5$ K.} Along the northern filament (aperture 1), the median temperature is $430.0^{+9.4}_{-8.6}$ K, compared with $405.5^{+3.0}_{-3.1}$ K immediately to its west (aperture 2). Similarly, the gas along the southern lobe edge (aperture 3) has a median temperature of $457.5^{+1.3}_{-1.1}$ K, compared with $417.9^{+1.5}_{-1.6}$ K outside the lobe at the same projected radius of $0\farcs98$ (aperture 4).\footnote{To estimate the median temperature and its uncertainty in each aperture, we repeat the PSF matching and temperature measurements for 20,000 Monte Carlo realizations of the S(1) and S(3) fluxes, perturbed according to their fitted uncertainties. We adopt the median of the resulting aperture medians and the 16th and 84th percentiles as the uncertainty bounds.} We also show the temperature map without PSF matching to illustrate the finer spatial structure in the emission, but base our quantitative comparisons on the PSF-matched map to avoid introducing artificial variations in the line ratio. 

To probe the broader temperature distribution of the molecular gas, we construct excitation diagrams using all nine detected rotational transitions and the ro-vibrational lines, requiring S/N $\geq5$ for each transition. We adopt an ortho-to-para ratio of $\mathrm{OPR}=3$, appropriate for high-temperature LTE and consistent with fits in which the OPR was left free. The excitation diagram for the total aperture (upper right of Figure \ref{fig:excitation}) reveals a clear departure from a single-temperature LTE distribution. A two-temperature LTE fit describes the rotational ladder with $T_1=458\pm19$ K and $T_2=1324\pm51$ K, while a separate fit to the $v\geq1$ levels gives $T_{\rm vib}\approx2900$ K.\footnote{Our derived temperatures are broadly consistent with those inferred from earlier infrared observations of A2597. Fitting the three $K$-band \htwo\ lines used by \citetalias{oonk_distribution_2010}, 1--0 S(1), S(3), and S(5), at approximately matched apertures and spatial resolution gives temperatures of 2445 and 2512 K in the nucleus and inner northern filament, respectively, compared with 2385 and 2277 K from refitting their measurements. Similarly, fitting the 0--0 S(2) and S(3) lines over the approximate Spitzer SL1 extraction aperture \citepalias{donahue_pahs_2011} gives 467 K from MIRI and 564 K from Spitzer, although incomplete JWST coverage of the extraction aperture and differences in spatial resolution limit this comparison.} Under LTE, levels at similar energies should have comparable normalized populations, regardless of vibrational state. Instead, the vibrational populations lie systematically below the rotational populations at comparable upper-level energies, even after applying the additional extinction correction of $A_V=2.14$ (Section \ref{subsubsec:extinction}).

We quantify the vibrational deficit using the ratio of the normalized populations of rotational and vibrational levels at similar energies, $D\equiv(N_u/g_u)_{\rm rot}/(N_u/g_u)_{\rm vib}$, correcting for the small differences in upper-level energy assuming a temperature of 2000 K. In the nuclear aperture, we find $D\approx4.8$ when comparing 0--0 S(6) with either 1--0 Q(1) or Q(2), and $D\approx1.6$ and 1.3 when comparing 0--0 S(9) with 1--0 S(5) and Q(7), respectively. The deficit is insensitive to the adopted extinction correction: for the S(6)/Q(1) pair, $D$ decreases from 5.4 to 4.8 as $A_V$ increases from 0 to 2.14 mag. The Q-branch lines, however, fall in a spectral region affected by stellar absorption, which could lead us to underestimate their fluxes. To assess this effect, we refit the Q-branch lines using an alternative stellar continuum constructed from a stack of spaxels with weak line emission. The resulting population ratios change by at most 10\%, insufficient to account for the observed vibrational deficit.

To examine how the excitation varies across the inner nebula, we compare the regional excitation diagrams after normalizing them to the 0--0 S(3) population (lower right of Figure \ref{fig:excitation}). The relative level populations are broadly similar across the nucleus and lobes, with differences in the $v=0$ and $v=1$ populations within the adopted uncertainties. Even the fainter gas away from the brightest filaments follows the same broad excitation pattern, despite having a lower S(3)/S(1) excitation temperature ($421\pm23$ K) than the nucleus ($490\pm23$ K) and eastern knot ($469\pm23$ K). The faint aperture has only four rotational lines above the S/N threshold, preventing a direct measurement of the vibrational deficit. Fitting the seven $v=1$ transitions detected in all five regional apertures gives vibrational temperatures of $\sim2100$--2300 K in the four brighter apertures and $2900\pm500$ K in the faint aperture.

The vibrational underpopulation can be understood in terms of the different densities required to thermalize the rotational and vibrational levels. Using the H--\htwo\ collisional rate coefficients of \citet{lique_revisited_2015} and radiative transition probabilities of \citet{roueff_full_2019}, we calculate the critical densities as the ratio of the summed radiative decay rates to the summed collisional de-excitation rate coefficients, considering transitions within $v=0$ for the rotational levels and from $v=1$ to $v=0$ for the vibrational levels. At $T=1000$--$2000$ K, the relevant rotational levels have critical densities of $n_{\rm crit}\approx2\times10^{3}$--$4\times10^{4}$ cm$^{-3}$, while those of the ro-vibrational levels are approximately two to twelve times higher. Interestingly, the critical densities differ by a factor of $\sim10$ for the S(6)/Q(2) pair but only $\sim2$ for S(9)/S(5), mirroring the relative magnitudes of the vibrational deficits measured above. This is consistent with collisions bringing the rotational levels closer to LTE while radiative decay keeps the vibrational levels underpopulated. Accounting for collisions with both atomic and molecular hydrogen \citep{le_bourlot_cooling_1999}, we estimate total hydrogen-nucleus densities of order $10^3$--$10^4$ cm$^{-3}$, depending on the gas temperature and atomic hydrogen fraction. At these densities, collisions can bring the lower rotational levels close to LTE while the vibrational and some of the highest rotational levels remain subthermally populated.

Although the vibrational deficit favors collisional excitation, it does not identify its source. The elevated excitation temperatures and disturbed gas motions near the radio lobes suggest that jet-driven interactions play a significant role in heating and stirring the molecular gas. However, the broadly similar excitation of gas near and away from the radio lobes suggests that the excitation signatures associated with the lobes may not be confined to their immediate surroundings. In Section \ref{subsec:origin}, we consider whether jet-driven motions dissipate energy beyond the lobe boundaries and whether X-rays or cosmic rays could also heat the molecular gas across the nebula.

\subsubsection{Mass and Thermal Energy}
\label{subsubsec:h2_mass}

\begin{table}[!ht]
\centering
\caption{\textsc{Warm Molecular Gas Properties}}
\label{tab:h2_mass}
\begingroup
\footnotesize
\setlength{\tabcolsep}{3pt}
\renewcommand{\arraystretch}{1.05}
\begin{tabular}{@{}lcccccc@{}}
\hline
Region & \multicolumn{2}{c}{$T_{\rm exc}$ (two-T)} & $M_{\rm 2T}$ & $n$ & $T_\ell$ & $M_{\rm warm}$ \\
 & \multicolumn{2}{c}{(K)} & ($10^6\,M_{\odot}$) & & (K) & ($10^6\,M_{\odot}$) \\
& Warm & Hot & & & & \\
\hline
Nucleus & $493$ & $1370$ & $13.4$ & $4.54$ & $292$ & $21.6$ \\[-2pt]
 & $\pm21$ & $\pm62$ & $\pm1.6$ & $^{+0.13}_{-0.14}$ & $^{+21}_{-31}$ & $^{+6.7}_{-3.4}$ \\[2pt]
Northern lobe & $441$ & $1295$ & $12.6$ & $4.79$ & $254$ & $23.4$ \\[-2pt]
 & $\pm19$ & $\pm56$ & $\pm1.7$ & $^{+0.16}_{-0.13}$ & $^{+24}_{-25}$ & $^{+6.6}_{-4.4}$ \\[2pt]
Western knot & $454$ & $1291$ & $4.3$ & $4.70$ & $272$ & $7.3$ \\[-2pt]
 & $\pm21$ & $\pm51$ & $\pm0.6$ & $^{+0.15}_{-0.13}$ & $^{+25}_{-24}$ & $^{+2.1}_{-1.3}$ \\[2pt]
Eastern knot & $488$ & $1363$ & $9.7$ & $4.64$ & $284$ & $16.7$ \\[-2pt]
 & $\pm22$ & $\pm60$ & $\pm1.3$ & $^{+0.15}_{-0.14}$ & $^{+26}_{-26}$ & $^{+4.7}_{-3.4}$ \\[2pt]
Faint aperture & \textemdash & \textemdash & \textemdash & $5.73$ & $289$ & $1.22$ \\[-2pt]
 &  &  &  & $^{+0.63}_{-0.51}$ & $^{+40}_{-43}$ & $^{+0.56}_{-0.30}$ \\[2pt]
\hline
Total ($r=2\farcs31$) & $458$ & $1324$ & $43.9$ & $4.65$ & $260$ & $81.4$ \\[-2pt]
 & $\pm19$ & $\pm51$ & $\pm5.6$ & $^{+0.14}_{-0.11}$ & $^{+30}_{-26}$ & $^{+24.0}_{-30.0}$ \\[2pt]
\hline
\end{tabular}
\endgroup
\par\vspace{2pt}\noindent
\parbox{\columnwidth}{\footnotesize\textit{Notes.}
The adopted MRS aperture spectra are fitted with up to two components, a residual extinction correction of $A_V=2.14$ (Section \ref{subsubsec:extinction}), and a 10\% systematic uncertainty added in quadrature. Both models use S(1)--S(9) where available. S(8) is excluded in the western knot. The faint aperture uses only S(1)--S(5), and its hot component reaches the lower temperature bound. For the two-temperature LTE fits, the warm and hot components are restricted to $100$--$900$ K and $900$--$4000$ K, respectively, and $M_{\rm 2T}$ is their summed H$_2$ mass. The continuous power-law fits of \citet{togi_lighting_2016} give slope $n$, lower cutoff $T_\ell$, and mass $M_{\rm warm}$ integrated from $T_\ell$ to 2000 K. Both masses exclude helium. The two-temperature uncertainties come from the fit covariance. The power-law intervals are the 16th--84th percentiles of the parametric bootstrap. See Section \ref{subsubsec:h2_mass} for the total-aperture mass uncertainty.}
\end{table}

Having characterized the excitation of the warm molecular gas, we now examine how much mass it contains and how much energy is required to keep it warm. To estimate the gas mass, we used the temperatures and column densities inferred from the excitation diagrams for the total aperture and the five regional apertures (Table \ref{tab:h2_mass}). The two-temperature LTE fit to the nine rotational lines, S(1)--S(9), gives a total warm \htwo\ mass of $(4.4\pm0.6)\times10^{7}$ \msun, dominated by the $\sim458$ K component. Since the molecular gas likely spans a continuous range of temperatures, we also fit the rotational ladder with the power-law temperature distribution of \citet{togi_lighting_2016}, $dN\propto T^{-n}\,dT$, fixing the upper temperature cutoff at 2000 K and allowing the lower cutoff to vary. We obtain $n=4.65^{+0.14}_{-0.11}$ and $T_\ell=260^{+30}_{-26}$ K. The slope lies within the range measured in SINGS galaxies ($n=3.8$--6.4) and is close to the mean for AGN hosts ($n=4.5$, \citealt{kennicutt_sings_2003,togi_lighting_2016}). Integrating over the fitted temperature range gives a warm molecular hydrogen mass of $M_{\rm warm}=(8.1^{+2.4}_{-3.0})\times10^{7}$ \msun, excluding helium.\footnote{We estimate the mass uncertainty by refitting the excitation ladder after perturbing the logarithmic level populations according to the statistical flux errors and an additional independent 10\% uncertainty per line. We take the lowest 16th percentile and highest 84th percentile of the mass distributions for upper temperature cutoffs of 2000 and 3000 K. A cutoff of 1500 K gives a poorer fit to the rotational ladder, while excluding S(7)--S(9) from the 2000 K fit lowers the mass by $\sim12\%$, within the quoted uncertainty.} By accounting for gas at lower temperatures, the continuous distribution gives a mass nearly twice that inferred from the two-temperature fit. The importance of probing cooler gas is particularly apparent when comparing these masses with the $\sim3\times10^4$ \msun\ of hot \htwo\ inferred from earlier near-infrared observations \citepalias{oonk_distribution_2010}, which we also recover when using the same transition and aperture.

The warm \htwo\ mass inferred from the power-law fit corresponds to $\sim4\%$ of the $2.0\times10^9$ \msun\ cold \htwo\ mass inferred from ALMA CO observations within the same aperture, adopting the CO line ratio and Galactic conversion factor used by \citetalias{tremblay_galaxy-scale_2018}, with the helium contribution removed. Previous IRAM 30-m and ALMA observations place the galaxy-wide molecular gas mass at $1.8\times10^{9}$ and $3.2\times10^{9}$ \msun, respectively \citep{tremblay_residual_2012,tremblay_galaxy-scale_2018}. As an independent check on the galaxy-wide mass budget, adopting a Milky Way-like hydrogen-to-dust mass ratio of 100 \citep{draine_infrared_2007} for the Herschel cold dust mass of $2.3\times10^{7}$ \msun\ \citep{edge_herschel_2010} gives a molecular hydrogen mass of approximately $2.3\times10^{9}$ \msun, assuming that the hydrogen is predominantly molecular. The agreement between the CO- and dust-based mass estimates suggests that a Galactic CO conversion factor is a reasonable starting point for A2597.

To assess how sensitive the warm-to-cold molecular mass ratio is to the adopted conversion factor, we use preliminary constraints from proprietary ALMA $^{13}$CO observations of A2597 (program 2026.1.00857.S, PI Russell). Following the method of \citet{gray_13co_2026}, we obtain a range of $\alpha_{\rm CO}=0.7$--$6.0$ \msun\ (K km s$^{-1}$ pc$^2$)$^{-1}$, including helium. A detailed analysis of these observations is deferred to a forthcoming paper by Gray et al. Removing the helium contribution gives cold \htwo\ masses of $(0.33$--$2.8)\times10^9$ \msun\ within our aperture. Across this range, the warm-to-cold molecular mass ratio is $\sim3$--25\% using the power-law warm mass estimate, or $\sim1.6$--13\% using the two-temperature estimate.

The cold molecular mass budget also constrains how far we can extrapolate the power-law temperature distribution toward lower temperatures. Using a Galactic CO conversion factor, \citet{togi_lighting_2016} calibrated a lower cutoff of approximately 50 K for nearby SINGS galaxies, while their adopted conversion factor of $0.8\,\msun$ (K km s$^{-1}$ pc$^2$)$^{-1}$ for ULIRGs gave a mean cutoff of $80\pm13$ K. Since our preliminary $^{13}$CO constraints span both conversion factors, we explore extrapolations to both temperatures. Extrapolating to 80 K gives a molecular gas mass of $(6.0^{+2.5}_{-1.4})\times10^{9}$ \msun, already exceeding the upper end of our aperture-matched CO-derived mass range, while extrapolating to 50 K gives $3.3\times10^{10}$ \msun, substantially exceeding mass estimates for the galaxy as a whole. The power-law distribution inferred from the warm gas therefore appears to break down before reaching these temperatures. We consequently adopt the mass integrated over the fitted temperature range, $T_\ell$--2000 K, for the remainder of this paper.

Using this warm molecular gas mass, we estimate the gas's thermal energy and the timescale over which it is radiated away. For molecular hydrogen, the thermal energy can be approximated as
\begin{equation}
E_{\rm thermal}\approx\frac{5}{2}\frac{M_{\rm warm}}{m_{\rm H_2}}k_B\langle T\rangle,
\end{equation}
where $\langle T\rangle$ is the mass-weighted temperature of the gas. For the fitted power-law temperature distribution, $\langle T\rangle=356$ K. Dividing the thermal energy by the total \htwo\ S(1)--S(9) luminosity of $2.23\times10^{42}$ erg s$^{-1}$ gives a characteristic cooling time of $t_{\rm cool}=E_{\rm thermal}/L_{\rm H_2}\approx85$ yr. Varying the assumed mean temperature between 270 and 1500 K while holding the warm mass fixed gives thermal energies of $4.5\times10^{51}$--$2.5\times10^{52}$ erg and cooling times of 64--356 yr. Even at the upper end of this temperature range, the gas would radiate away its thermal energy in only a few hundred years. Maintaining the observed warm molecular reservoir therefore requires ongoing heating or replenishment.

\subsection{Warm Ionized Gas}
\label{subsec:ionized}

The ionized gas spectrum is dominated by fine-structure lines with ionization potentials spanning 7.9--41.0 eV, primarily from the [Fe], [Ar], and [Ne] families, and hydrogen recombination lines from the Paschen and Brackett series. Although the ionized gas shares the morphology and bulk motions of the molecular gas, its emission lines are substantially broader in width. Despite this, due to its much smaller mass, the ionized gas carries about 14\% of the inferred kinetic energy of the two warm phases. The ionized-line ratios favor shock excitation over stellar photoionization, suggesting that the Pa$\alpha$-inferred star formation rate of $\sim 5$ \msun\ yr$^{-1}$ overestimates the contribution from young stars. 

\begin{figure}[!ht]
    \centering
    \includegraphics[width=\linewidth]{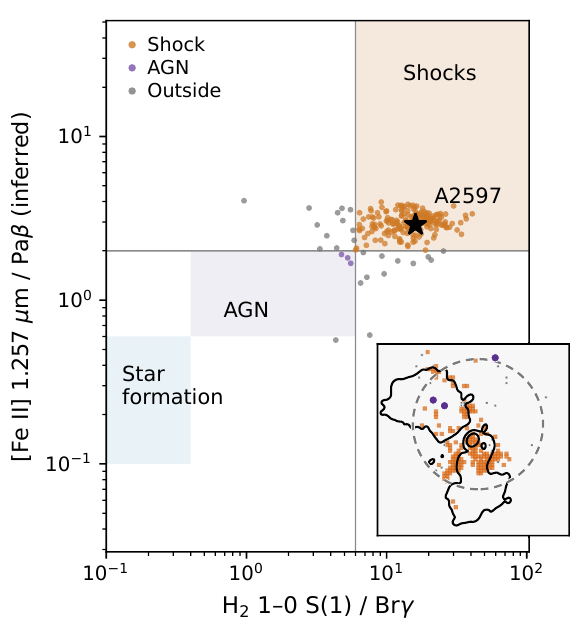}
\caption{Near-infrared excitation diagnostic for A2597, adapted from \citet{riffel_molecular_2013,riffel_agnifs_2021}. The diagram includes 214 spaxels with S/N $\geq3$ in all four lines: \htwo\ 1--0 S(1), Br$\gamma$, \fetwo\ 1.644\,\micron, and Pa$\alpha$. Orange and purple points fall within the regions associated with shock and AGN excitation, respectively, while gray points fall outside both. The star marks the extinction-corrected total-aperture measurement. The bottom-right inset shows the spatial distribution of these spaxels, with the dashed circle marking the total aperture.}
    \label{fig:nir_diagnostic}
\end{figure}

\subsubsection{Kinematic Comparison with the Warm Molecular Gas}
\label{subsubsec:ion_gas}

Figure \ref{fig:kinematics} presents the bright [Ne II] 12.81 \micron\ line as a representative tracer of the warm ionized gas and compares its distribution and kinematics with those of the warm molecular gas traced by \htwo\ 0--0 S(3). The full set of ionized-line maps, which show broadly similar spatial distributions and kinematics to those of [Ne II], is presented in Appendix \ref{app:ionized_atlas}. The paired intensity maps in the second row show how closely the warm molecular and ionized emission follow the same structures, particularly the northern strands and the eastern and western knots identified in the top row. The corresponding median-velocity maps also show the same overall pattern in both phases, with redshifted emission east of the nucleus and blueshifted emission toward the northwest. Where both lines are detected, the median absolute difference between the [Ne II] and \htwo\ 0--0 S(3) total-profile velocities is approximately 32 \kms\ (Figure \ref{fig:nuclear_pv}, leftmost panel). This velocity pattern is also seen in the colder molecular gas traced by ALMA CO(2--1) and the hotter ionized gas traced by MUSE \citepalias{tremblay_galaxy-scale_2018}, consistent with a common bulk flow across all gas phases for which spatially resolved kinematic measurements are currently available in A2597.

Although they share similar bulk velocities, the warm molecular and ionized gas differ substantially in line width. The $W_{80}$ maps in the second row of Figure \ref{fig:kinematics} reveal broad \htwo\ and [Ne II] profiles extending laterally from the projected radio axis, with median widths of 384 and 572 \kms, respectively. After matching the spatial resolution, the [Ne II] profiles remain 1.4--1.5 times as broad as those of \htwo, as shown in the second panel from the left in Figure \ref{fig:nuclear_pv}. The median width difference remains 139 \kms\ more than $0\farcs30$ outside the $3\sigma$ radio contours. The line-width contrast is also apparent in the integrated NIRSpec spectra, where $W_{80}$ is approximately 740--855 \kms\ for [Fe II] 1.644 \micron\ and 650 \kms\ for Pa$\alpha$, compared with 530--560 \kms\ for \htwo\ 1--0 S(3). The warm molecular profiles are, however, broader than those of the cold molecular gas traced by ALMA CO(2--1), with a median \htwo-to-CO $W_{80}$ ratio of 1.8 across their overlapping regions at matched angular resolution.

The broader ionized profiles are not accompanied by a systematically larger velocity separation between the fitted redder and bluer components. Where both lines have well-constrained two-component fits, the median separation of the bluer and redder centroids is $\sim100$ \kms\ in both phases. The relative separation varies locally, with the [Ne II] separation exceeding that of \htwo\ by up to $\sim180$ \kms\ along the northern radio lobe, while the \htwo\ separation exceeds that of [Ne II] by up to $\sim260$ \kms\ just west of the lobe's base. The broader ionized profiles therefore reflect, at least in part, a wider range of gas velocities within the individual components, rather than greater velocity separations between them.

We also examine whether the differences in line width persist when integrating the emission over a common area. In the chaotic cold accretion (CCA) simulations of \citet{gaspari_shaken_2018}, in which cold clouds condense out of a turbulent hot atmosphere and rain toward the central black hole, integrating emission over projected radii of 0.5--15 kpc yielded velocity dispersions close to that of the hot gas, with an RMS deviation of 13\%. For a similar comparison in A2597, we select positions with usable emission in all three tracers within the $2\farcs31$-radius total aperture. We calculate the flux-weighted velocity moments from the fitted MRS profiles and the CO moment maps, correcting for instrumental broadening, match the maps to $1\arcsec$ resolution, and sum the moments over the common footprint. The resulting dispersions, which incorporate both local line widths and spatial variations in velocity, are 101, 197, and 462 \kms\ for CO(2--1), \htwo\ 0--0 S(3), and [Ne II] 12.81 \micron, respectively. \footnote{Excluding the central $0\farcs80$ gives dispersions of 93, 186, and 338 \kms.} Unlike the near-equality found in the simulations, the integrated velocity dispersions of the three gas phases remain substantially different, even when excluding the nucleus.

\subsubsection{Kinetic Energy Budget}
\label{subsubsec:kinetic_energy}

To assess how the kinetic energy is distributed among the warm molecular and ionized gas phases, we first estimate the ionized hydrogen mass from the total-aperture Pa$\alpha$ luminosity, following \citetalias{oonk_distribution_2010}. We adopt an electron temperature of $10^4$ K, consistent with optical measurements of the nebula \citep{voit_deep_1997}, and an electron density of about $300$ cm$^{-3}$, inferred from the MUSE [S II] $\lambda6717/\lambda6731$ flux ratio of 1.19 measured within the same aperture \citepalias{tremblay_galaxy-scale_2018}. This gives an ionized hydrogen mass of $7.4\times10^6$ \msun. Together with the molecular mass estimates from Section \ref{subsubsec:h2_mass}, this gives a cold molecular, warm molecular, and warm ionized hydrogen mass ratio of approximately $(45$--$380){:}11{:}1$.

Assuming isotropic motions, we estimate the kinetic energy of each phase as $E_{\rm kin}=3M\sigma_{\rm los}^2/2$. For Pa$\alpha$ and \htwo\ 0--0 S(3), we calculate the velocity dispersion of the full line profile from the Gaussian fits to the total-aperture spectra:
\begin{equation}
\sigma_{\rm full}=\sqrt{\sigma_{\rm widths}^{2}+\sigma_{\rm centroids}^{2}},
\end{equation}
where $\sigma_{\rm widths}$ is the flux-weighted root-mean-square width of the individual Gaussians after instrumental correction, and $\sigma_{\rm centroids}$ is the flux-weighted root-mean-square offset of their centroids from the flux-weighted center of the full profile. Assuming that the flux fractions trace the mass fractions, we adopt dispersions of 255 \kms\ for Pa$\alpha$ and 190 \kms\ for \htwo\ 0--0 S(3). For the cold molecular gas, we measure a dispersion of 111 \kms\ from the second moment of the summed CO profile, corrected for finite channel width. Despite narrower line profiles, the warm \htwo\ carries about six times the kinetic energy of the warm ionized gas ($8.7\times10^{55}$ versus $1.4\times10^{55}$ erg). Adopting the lower electron density of $200\,\mathrm{cm^{-3}}$ used by \citetalias{oonk_distribution_2010}, based on the [S II] measurements of \citet{heckman_dynamical_1989}, would reduce this ratio to about four.

\begin{figure*}
\centering
\includegraphics[width=\textwidth]{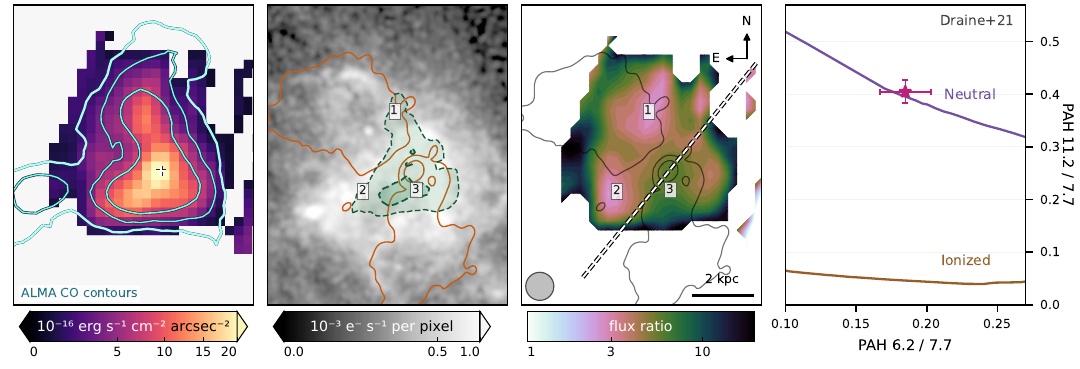}
\caption{PAH emission and excitation diagnostics in A2597. The left map shows JWST/MIRI 11.3\,\micron\ PAH surface brightness (S/N $\geq3$) overlaid with ALMA CO(2--1) contours at 0.12, 0.30, and 0.60 Jy beam$^{-1}$ km s$^{-1}$ in cyan, with the cross marking the radio core. The middle-left map shows the HST FUV emission at its native resolution, with dashed green contours marking PAH detections at S/N = 34 and 67. The middle-right map shows the \htwo\ 0--0 S(3)/PAH 11.3\,\micron\ flux ratio, with a median of 5.3. The dashed diagonal line marks the stellar major axis of the BCG identified in the left panel of Figure \ref{fig:overview}. Numbers in the two middle maps identify the northern (1), southeastern (2), and southwestern (3) regions used to compare the local FUV emission with the H$_2$-to-PAH flux ratio. The right plot compares the nuclear PAH band ratios with the models of \citet{draine_excitation_2021}. Purple and tan tracks trace the dependence of the band ratios on grain size for neutral and ionized PAHs, respectively, at a fixed starlight spectrum (mMMP) and intensity ($U=10^5$). The magenta star shows the measured ratio and its formal uncertainties.}
\label{fig:pah}
\end{figure*}

\subsubsection{Constraints on Ionization and Star Formation}
\label{subsubsec:ionization}

To constrain the excitation of the ionized gas, Figure \ref{fig:nir_diagnostic} compares \fetwo\ 1.257 \micron/Pa$\beta$ with \htwo\ 1--0 S(1)/Br$\gamma$, a near-IR diagnostic used to distinguish between stellar photoionization, AGN excitation, and shocks \citep{riffel_molecular_2013,colina_understanding_2015}. Because \fetwo\ 1.257 \micron\ and Pa$\beta$ fall outside our wavelength coverage, we infer their fluxes from the intrinsic \fetwo\ 1.644/1.257 ratio of 0.7646 \citep{colina_fe_1993} and the Case B Pa$\alpha$/Pa$\beta$ ratio of 2.05 \citep{osterbrock_astrophysics_2006}. The extinction-corrected ratios from the total aperture, \htwo\unskip/Br$\gamma=16.1$ and inferred \fetwo\ 1.257/Pa$\beta=2.89$, place A2597 in the shock region of the diagnostic. Of the 214 spaxels with fitted S/N $\geq3$ in all four measured lines, 187 exceed both shock thresholds, \htwo\unskip/Br$\gamma>6$ and \fetwo/Pa$\beta>2$. Only three spaxels fall in the empirical AGN region. Of the 24 spaxels outside both regions, 23 exceed just one of the two shock thresholds, and 19 have weak Br$\gamma$ detections with S/N between 3 and 5. The spaxels in the shock region trace emission north and south of the nucleus.

Although few spaxels exhibit AGN-like line ratios, a contribution from AGN photoionization on unresolved scales remains possible. In Centaurus, for example, comparisons of the \htwo\ 1--0 S(1)/Pa$\alpha$ and \htwo\ 1--0 S(5)/Pa$\alpha$ ratios with photoionization models suggest an AGN contribution in two compact nuclear regions smaller than our spatial resolution in A2597 \citep{pereira_revealing_2026}. To further assess the AGN's radiative output in A2597, we turn to the coronal lines, none of which we confidently detect. Extrapolating the [Ne V]--bolometric luminosity relation of \citet{bonato_exploring_2014} to our $3\sigma$ nuclear [Ne V] flux limit of $1.6\times10^{-17}$ erg s$^{-1}$ cm$^{-2}$ (Table \ref{tab:ionized_lines}) gives a nominal bolometric luminosity of $\sim7\times10^{41}$ erg s$^{-1}$ and an Eddington ratio of $\sim4\times10^{-6}$.\footnote{The inferred luminosity falls below the calibrated range of the [Ne V] relation and should therefore be treated as indicative rather than a formal upper limit.} The nominal radiative luminosity is about 300 times lower than the time-averaged total cavity power ($\sim2\times10^{44}$ erg s$^{-1}$), consistent with previous evidence for a radiatively weak, mechanically dominated AGN (\citetalias{oonk_distribution_2010}, \citetalias{donahue_pahs_2011}, \citealp{tremblay_multiphase_2012}, \citetalias{tremblay_galaxy-scale_2018}, \citetalias{omoruyi_deep_2026}).

Other diagnostics are less definitive about the excitation mechanism. The \nethree/\netwo\ ratio of 0.32 lies within the range of star-forming luminous infrared galaxies \citep{inami_mid-infrared_2013}, but can also be reproduced by radiative shocks with $v_s\sim100$–200 \kms\ \citep{allen_mappings_2008,inami_mid-infrared_2013}. The enhanced \nethree/\netwo\ emission (Figure \ref{appfig:neon_ratio}) is elongated along a position angle of $\sim71^\circ$, consistent in projection with the parsec-scale jet (\citealp{taylor_h_1999,pollack_vla_2005}, \citetalias{omoruyi_deep_2026}). We measure \fetwo\ 1.644 \micron/Br$\gamma=12.6$ in the total aperture, compared with 6.3 in NGC 1275 and $\sim1.4$–2.5 in the starburst and Seyfert systems compared by \citet{krabbe_near_2000}. The ionized-gas diagnostics therefore favor a substantial nonstellar contribution.

Because nonstellar excitation likely dominates the ionized emission lines, their luminosities provide upper limits on the star formation rate. Converting the attenuation-corrected Pa$\alpha$ luminosity to H$\alpha$ under Case B and applying the \citet{murphy_calibrating_2011} calibration gives ${\rm SFR}<5.1$ \msun\ yr$^{-1}$ for a Kroupa IMF. The \netwo$+$\nethree\ luminosity gives ${\rm SFR}\lesssim10$ \msun\ yr$^{-1}$ after an approximate conversion to the same IMF scale, or $\lesssim15$ \msun\ yr$^{-1}$ using the original Salpeter-based calibration of \citet{ho_mid-infrared_2007}, adopting Ne$^+$ and Ne$^{2+}$ fractions of 0.75 and 0.25, respectively. If all the ionized-line emission within our aperture came from young stars, the Pa$\alpha$-inferred SFR would lie near the upper end of the galaxy-wide infrared estimates of $\sim2$--5 \msun\ yr$^{-1}$ \citep{donahue_infrared_2007,tremblay_residual_2012,edge_herschel_2010}, while the neon-inferred SFR would exceed this range. Although uncertainties in SFR calibrations and dust attenuation complicate this comparison, the line-ratio diagnostics suggest that a significant fraction of the observed emission arises from nonstellar processes.

\begin{figure*}
\centering
\includegraphics[width=\linewidth]{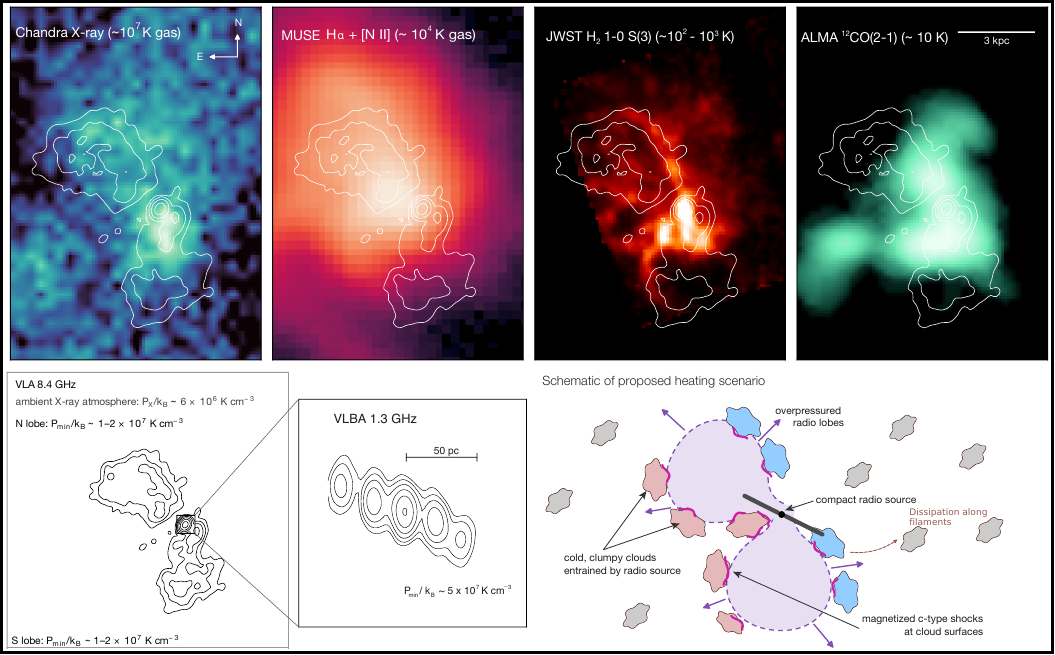}
\caption{Multiphase gas surrounding the radio lobes in A2597. Across the top, from left to right, Chandra X-ray, MUSE H$\alpha$+[N\,II], JWST \htwo\ 1--0 S(3), and ALMA CO(2--1) emission trace the hot, warm ionized, warm molecular, and cold molecular gas, respectively. The warm and cold molecular gas form filaments and clumps around the radio lobes. The VLA image at lower left and the VLBA image in the lower middle show the minimum synchrotron pressures inferred by \citet{pollack_vla_2005}. The kpc-scale radio lobes are moderately overpressured relative to the surrounding X-ray atmosphere, while the compact nuclear radio source has a substantially higher inferred pressure. The schematic at lower right shows the proposed jet--cloud interaction (Section \ref{subsubsec:shock_energetics}), in which expanding radio lobes drive slow, magnetized shocks into cold molecular clouds, heating the gas without necessarily disrupting the clouds. The dashed arrow illustrates how jet-driven motions may transport energy along the filaments, heating molecular gas beyond the lobe boundaries.}
\label{fig:multiphase_shocks}
\end{figure*}

\subsection{PAHs}
\label{subsec:pahs}

To better assess the contribution of young stars to the observed emission, we examine the infrared bands of polycyclic aromatic hydrocarbons, large carbon-rich molecules that absorb UV and optical photons and reradiate the energy through characteristic infrared bands \citep{tielens_interstellar_2008}. PAHs blend features from molecules with different sizes, structures, and ionization states. In our data, PAHs are most clearly detected in the nuclear region at 6.2, 7.7, 8.6, and 11.3 \micron\ (Figure \ref{fig:jwst_spectra}, lowest panel), with the 11.3 \micron\ feature providing the most reliable map of the extended PAH emission. 

The rightmost panel of Figure \ref{fig:flux_gallery} reveals 11.3 \micron\ PAH emission extending along the gas filaments in A2597, with the brightest emission near the nucleus. Of the gas phases examined, the PAH emission most closely follows the morphology of the cold molecular gas traced by ALMA CO(2--1), as shown on the left of Figure \ref{fig:pah}. A similar correspondence between PAH and CO emission is observed in nearby star-forming galaxies in the PHANGS--JWST survey \citep{chown_polycyclic_2025}. Interestingly, several of the brightest FUV knots tracing young stars lie outside the bright PAH contours in the middle-left map of Figure \ref{fig:pah}. Although the FUV filaments extend well beyond the JWST field \citep{oonk_far-ultraviolet_2011}, the offsets within our field persist after matching the spatial resolution. Differential extinction and the relative locations of the UV sources and PAH-bearing gas could both contribute to these offsets.

The weak spatial correspondence between the PAH emission and the FUV knots complicates the use of PAHs as a star formation tracer in A2597, since their emission depends on both the PAH population and the radiation field illuminating it. Using the clipped-band definitions of \citet{draine_excitation_2021}, we measure nuclear PAH ratios of $F_{6.2}/F_{7.7}\approx0.18$ and $F_{11.3}/F_{7.7}\approx0.40$, as shown on the right of Figure \ref{fig:pah}.\footnote{The clipped-band flux is integrated over 10.8--11.7 \micron\ and labeled 11.2 \micron\ by \citet{draine_excitation_2021}, while the spatial maps use the 11.3 \micron\ complex fitted with LOKI.} These ratios favor a substantial contribution from neutral PAHs, since neutral molecules emit more strongly at 11.3 \micron\ relative to 7.7 \micron\ than ionized molecules. Similarly strong 11.3 \micron\ emission is observed in dusty ellipticals, where old stars may contribute to PAH excitation \citep{kaneda_properties_2008}. However, both large neutral PAHs in intense starlight and smaller neutral PAHs in much weaker starlight can reproduce the observed ratios, leaving the radiation-field strength and the source of PAH excitation uncertain. The 3.3 \micron\ band, which is particularly sensitive to small PAHs, could help break the degeneracy between PAH size and radiation-field strength but lies outside our NIRSpec wavelength coverage.

If young stars dominate the PAH excitation in A2597, we can estimate the SFR from the total PAH luminosity. Summing the LOKI Drude complexes at 6.2, 7.7, and 11.3 \micron\ gives a total-aperture luminosity of $6.55\times10^{41}$ erg s$^{-1}$. Unlike the clipped-band measurements used for the nuclear ratios above, these fluxes are derived from fits to the continuum across the MRS bandpass (Section \ref{subsubsec:loki_line_fitting}). Applying the \citet{shipley_new_2016} calibration gives an SFR of $0.18^{+0.07}_{-0.05}$ \msun\ yr$^{-1}$, where the uncertainty includes the PAH flux errors and the calibration's 0.135 dex scatter. This is a factor of $\sim4$ times lower than the foreground-corrected FUV-equivalent SFR of $0.79$ \msun\ yr$^{-1}$ within the same aperture \citep{kennicutt_star_2012}. This difference could reflect how much stellar light reaches the PAH-bearing gas or the destruction of PAHs by strong UV radiation \citep{egorov_phangsjwst_2023}. Correcting for internal extinction would increase the FUV-inferred SFR further, so the foreground-corrected value alone cannot rule out SFRs as high as the ionized-line upper limits in Section \ref{subsubsec:ionization}.

Regardless of these uncertainties, the luminosity of the warm \htwo\ relative to the PAH emission remains remarkably high. For spaxels with S/N $\geq20$ in both features, the median \htwo\ S(3)/PAH 11.3 \micron\ ratio is 5.2, about 150 times the $0.034\pm0.007$ ratio measured in the star-forming region of M58 \citep{ogle_radio_2024}. Although a deficit of PAH emission could contribute to this difference, such extreme ratios are characteristic of molecular hydrogen emission galaxies (MOHEGs), in which shocks and other nonstellar processes are thought to dominate the \htwo\ heating \citep{ogle_jet-powered_2010,guillard_strong_2012}.

\section{Discussion}
\label{sec:discussion}

The new JWST observations presented reveal the warm molecular heart of the multiphase nebula at the center of A2597. The cold molecular, warm molecular, and warm ionized gas trace broadly the same filamentary structures and share similar bulk motions, as shown in Figures \ref{fig:multiphase_shocks} and \ref{fig:kinematics}, consistent with these phases belonging to the same population of clouds (\citealp{tremblay_cold_2016}, \citetalias{tremblay_galaxy-scale_2018}). Given the fitted temperature distribution, the warm molecular gas would radiate away its thermal energy in only $\sim10^2$ yr (Section \ref{subsubsec:h2_mass}), requiring continued heating or replenishment to sustain its observed luminosity. Below, we examine how energy is deposited into the molecular gas and what the observed gas motions reveal about its circulation through the cluster's core.

\subsection{What's Heating the Warm Molecular Gas?}
\label{subsec:origin}

The subthermal populations of the ro-vibrational \htwo\ levels relative to the rotational ladder favor collisional excitation but do not uniquely identify the excitation source. The close correspondence between the radio lobes and regions of disturbed gas motions and elevated excitation temperatures suggests that the jets are depositing energy into the surrounding molecular clouds. Slow, magnetized shocks can reproduce much of the observed \htwo\ excitation, while faster shocks propagating through more diffuse gas may contribute to the ionized emission. However, the broadly similar molecular excitation near and away from the radio lobes raises the question of how this energy is distributed throughout the nebula. Here, we examine whether jet-driven shocks can account for the observed excitation and luminosity, and assess the contributions of stellar UV radiation, X-rays, and cosmic rays.

\subsubsection{Multiphase Shock Propagation}
\label{subsubsec:shocks}

The underpopulation of the ro-vibrational \htwo\ levels, the ionized-gas line ratios, and the high \htwo\unskip/PAH ratios all suggest that stellar UV radiation alone cannot account for the observed emission. Shocks offer a possible explanation for both the molecular and ionized emission, although the conditions required to excite the two phases may differ. In J-type shocks, gas is compressed and heated abruptly at a narrow front, which can dissociate \htwo\ at sufficiently high shock speeds \citep{hollenbach_molecule_1989}. In C-type shocks, the magnetic field acts first on charged particles, which then compress and heat the neutral gas more gradually through collisions \citep{draine_theory_1993}. Both can produce strong ro-vibrational \htwo\ emission, but the resulting excitation and survival of the molecules depend on the shock velocity, gas density, and magnetic field strength.

\begin{figure*}
    \centering
    \includegraphics[width=\textwidth]{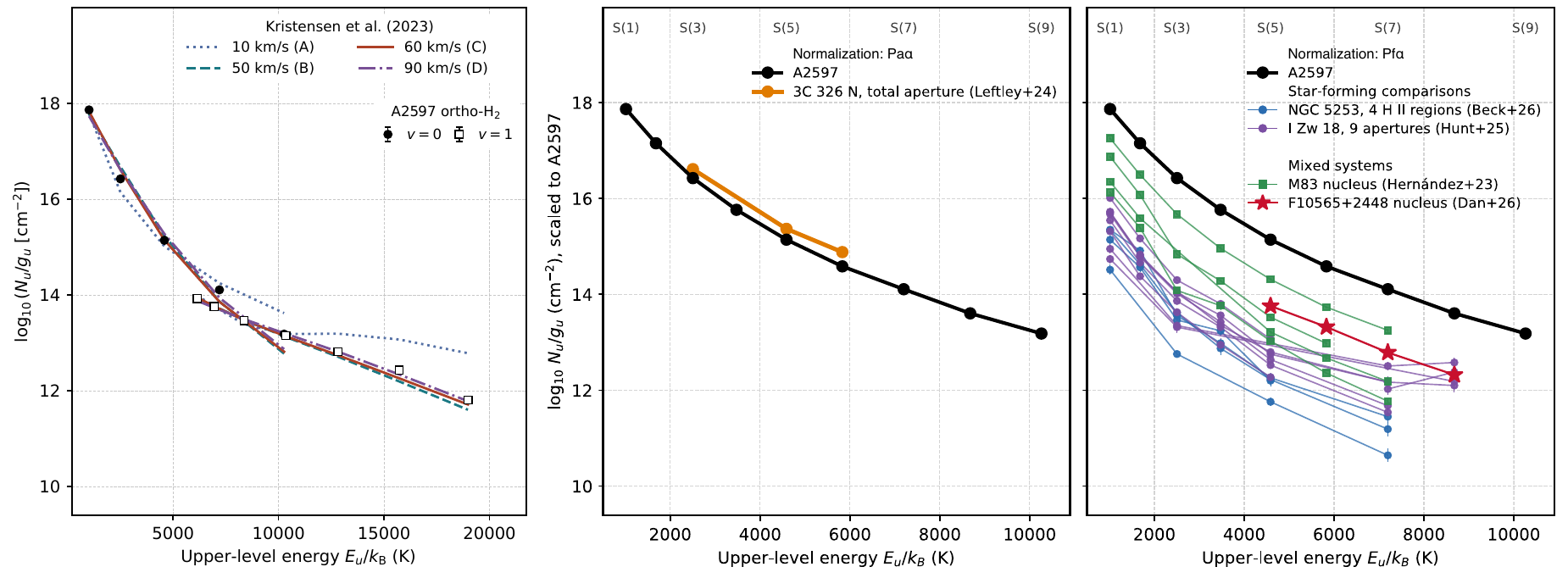}
    \caption{\htwo\ excitation in A2597 compared with shock models and JWST observations of other galaxies. The left diagram compares extinction-corrected ortho-\htwo\ populations with the best-fitting C-type shock model at each of 10, 50, 60, and 90 \kms\ \citep{kristensen_shock_2023}, with each model scaled using its fitted shock area (Table \ref{tab:heating_models}). The middle and right diagrams show rotational excitation ladders scaled to the extinction-corrected recombination-line surface brightness of A2597. The middle diagram uses Pa$\alpha$ for the radio galaxy 3C 326 N \citep{leftley_jwstnirspec_2024}. The right diagram uses Pf$\alpha$ for the star-forming dwarfs NGC 5253 and I Zw 18, the nuclear starburst M83, and the composite starburst/AGN F10565+2448 \citep{beck_nebular_2026,hunt_ionized_2025,hunt_molecular_2025,hernandez_m83_2023,dan_resolving_2026}.}
    \label{fig:h2_recombination_comparison}
\end{figure*}

We compare the observed \htwo\ excitation ladder with the C-type shock models of \citet{kristensen_shock_2023}, using the procedure described in Appendix \ref{app:heating_models}. We restrict the comparison to ortho-\htwo\ levels (odd $J$), since the relative populations of ortho- and para-\htwo\ depend on the uncertain preshock ortho-to-para ratio and its evolution through the shock. The left panel of Figure \ref{fig:h2_recombination_comparison} shows the best-fitting model at each of four shock speeds, 10, 50, 60, and 90 \kms. The models broadly reproduce the observed excitation pattern, including the vibrational underpopulation, although no single model matches all the rotational line strengths. The 50--90 \kms\ models have preshock densities of $n_{\rm H}=100$ cm$^{-3}$ and reach peak densities of approximately 640--1480 cm$^{-3}$, whereas the 10 \kms\ model starts at $10^4$ cm$^{-3}$ and reaches a peak density of $2.1\times10^4$ cm$^{-3}$. Model C (60 \kms) best fits the ortho-\htwo\ level populations, but overpredicts S(3) by about 50\% and produces only about 40\% of the observed S(9) luminosity.

We now consider whether the gas densities, magnetic field strengths, and radiation fields in these models are reasonable for A2597. The peak densities of the 50--90 \kms\ models are closer to the range of densities suggested by our \htwo\ excitation analysis in Section \ref{subsubsec:excitation} than that of the 10 \kms\ model. The magnetic field scaling parameters of $b\approx3$--10 in the 50--90 \kms\ models correspond to preshock fields of $B\sim30$--100 $\mu$G, where $B=b(n_{\rm H}/{\rm cm}^{-3})^{1/2}\,\mu$G \citep{draine_magnetohydrodynamic_1983,crutcher_magnetic_2010}. Such fields could arise through compression of the $\gtrsim2\,\mu$G line-of-sight cluster field inferred from radio polarimetry \citep{pollack_vla_2005} and overlap the lower end of the $\sim80$--250 $\mu$G fields found in simulations of multiphase filaments \citep{fournier_properties_2024}. Magnetic draping could further amplify the field where the radio cavities meet the filaments \citep{lyutikov_draping_2006,dursi_draping_2008}. The 50--90 \kms\ models also reproduce the observed excitation with weak incident FUV fields ($G_0\leq1$), consistent with the limited role of stellar heating suggested by our results. For comparison, \citetalias{oonk_distribution_2010} reproduced the nuclear near-infrared \htwo\ ratios in A2597 with a 22 \kms\ C-type shock, but required a preshock density of $n_{\rm H}=5\times10^6$ cm$^{-3}$ and a magnetic field strength of 5.6 mG. Our excitation ladder, which samples both the rotational and ro-vibrational levels across the inner nebula, can be broadly reproduced without invoking such high densities or magnetic field strengths.

Previous studies have also explored the possibility that shocks contribute to the ionized emission in A2597. \citet{koekemoer_extended_1999} showed that radiative shocks could power the optical emission around the northern radio lobe, adopting $v_{\rm s}\sim300$ \kms\ based on the observed line widths, while \citet{mcdonald_optical_2012} found that the optical line ratios in A2597 were consistent with stellar photoionization and a modest shock contribution. We compare the ionized line ratios measured with JWST with radiative J-shock models from MAPPINGS V \citep{sutherland_effects_2017}, spanning shock speeds of 15--150 \kms\ and preshock densities of $10^{2.5}$--$10^4$ cm$^{-3}$, using the procedure described in Appendix \ref{app:mappings_shocks}. A 120 \kms\ shock with a preshock density of $10^{2.5}$ cm$^{-3}$ provides the best overall fit within our grid but underpredicts the [Fe II], neon, and argon line ratios to Pa$\alpha$ by factors of 1.8--5.3 (Table \ref{tab:mappings_ratios}). Slower shocks better reproduce [Fe II] but produce weaker neon and argon emission. Together, these comparisons suggest that a range of shock velocities and gas densities may be needed to explain the multiphase emission in A2597, although a contribution from photoionization by young stars or the AGN cannot be ruled out.

\begin{figure*}
    \centering
    \includegraphics[width=\textwidth]{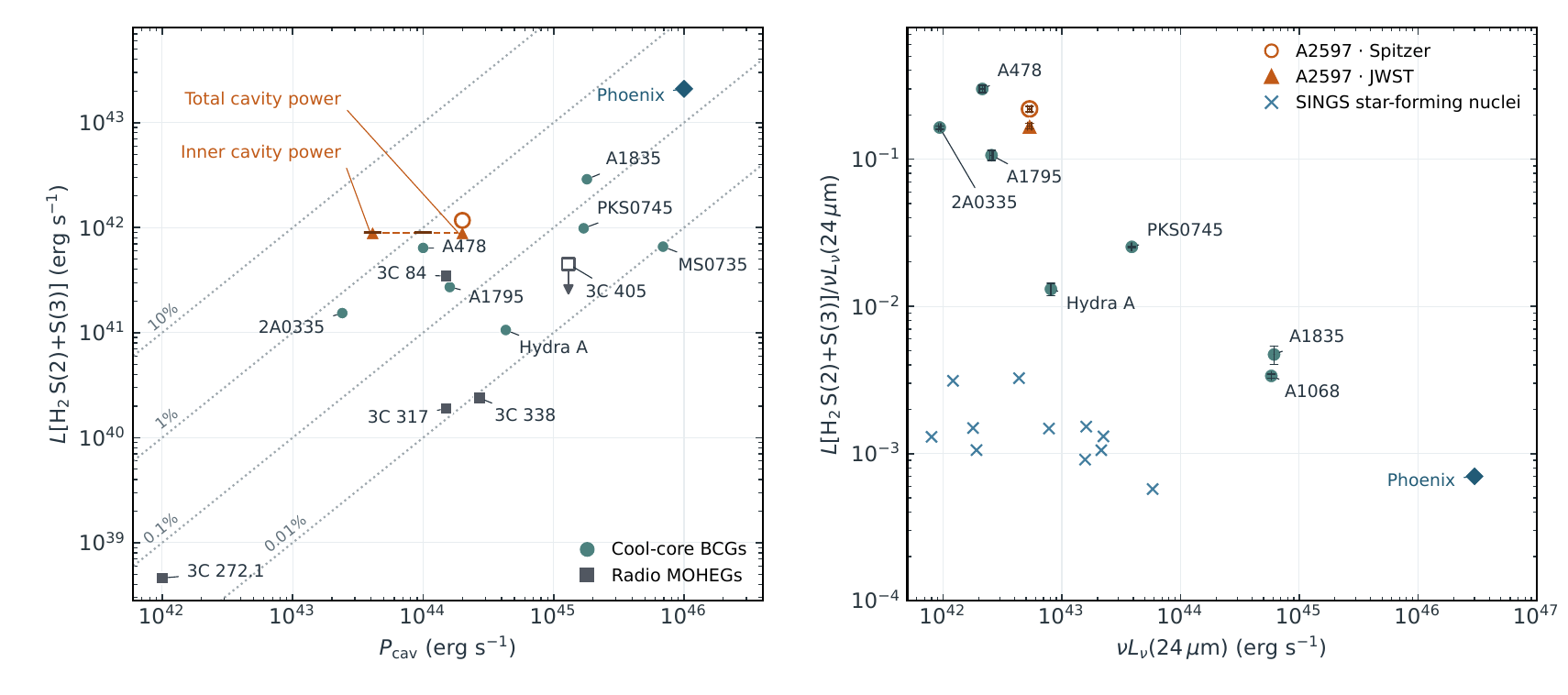}
    \caption{\textit{Left.} \htwo\ S(2)+S(3) luminosity versus cavity power for cool-core BCGs and radio MOHEGs. The orange triangles show the same JWST luminosity at A2597's inner and total cavity powers. Dotted lines mark constant luminosity-to-power ratios. A2597 has a relatively high \htwo\ luminosity for its cavity power among cool-core BCGs, possibly because the surrounding gas confines the jet and keeps it interacting with the molecular reservoir. \textit{Right.} \htwo\ S(2)+S(3) luminosity relative to 24\,\micron\ emission for SINGS star-forming nuclei, cool-core BCGs, and Phoenix. Both A2597 points use the same \textit{Spitzer} 24\,\micron\ luminosity, so the smaller-aperture JWST ratio is a lower limit for the \textit{Spitzer} aperture. Error bars show $1\sigma$ statistical uncertainties where available.}
    \label{fig:sf_v_jet}
\end{figure*}

\subsubsection{Shock Energetics}
\label{subsubsec:shock_energetics}

If the radio jets drive the shocks responsible for the observed \htwo\ emission, their mechanical power must be sufficient to account for the radiative losses of the shocked gas. The 0--0 S(1)--S(9) luminosity within the total aperture is $L(\mathrm{H}_2)=2.23\times10^{42}$ erg s$^{-1}$, equivalent to only $\sim5$\% of the northeastern filament-base cavity power ($4.1\times10^{43}$ erg s$^{-1}$) or about 1.1\% of the total cavity power ($\sim2\times10^{44}$ erg s$^{-1}$, \citetalias{omoruyi_deep_2026}). The mechanical power required to drive the shocks must, however, exceed the luminosity of these lines, since the shocked gas also radiates through other channels. Model C emits $1.90\times10^{42}$ erg s$^{-1}$ in the five ortho-\htwo\ rotational lines, close to the observed $1.69\times10^{42}$ erg s$^{-1}$. These lines carry about 30\% of the incoming mechanical power in the model, giving a required shock power of $6.41\times10^{42}$ erg s$^{-1}$, or about 3.2\% of the total time-averaged cavity power. Given the short cooling time of the warm \htwo\ ($\sim100$ yr), the $5.3\times10^{51}$ erg radiated by these five lines every century must be continually replenished to sustain their observed luminosity. Even if this energy were supplied every 100 yr over the entire 11.5 Myr age of the northeastern filament-base cavity, it would amount to only $\sim4$\% of the cavity enthalpy, or $\sim16$\% when accounting for the total mechanical energy required by model C. If other cooling channels in the atomic or ionized gas raise the total mechanical power required by an order of magnitude above our molecular shock estimate, the northeastern cavity alone would be insufficient, although the shocks would still require only about one-third of A2597's total cavity power.

To put the energetics of A2597 in context, we compare its \htwo\ S(2)+S(3) luminosity relative to jet power with those of other cool-core BCGs and radio MOHEGs in the left panel of Figure \ref{fig:sf_v_jet} (\citetalias{donahue_pahs_2011}, \citealp{rafferty_feedback-regulated_2006,ogle_jet-powered_2010}). Among the cool-core BCGs, this ratio spans roughly $10^{-4}$--$10^{-2}$, with A2597 lying toward the upper end of the distribution. The S(2)+S(3) luminosity accounts for $\sim2$\% of its filament-base cavity power or about 0.45\% of its total cavity power. Interestingly, comparable fractions of jet power are radiated through these lines in systems where the jets encounter molecular gas in quite different environments. In cool-core BCGs, the molecular gas is often distributed in extended filaments that likely condensed from the hot intracluster medium \citep{olivares_ubiquitous_2019}, whereas in other radio MOHEGs, the molecular gas may be supplied by galaxy interactions or reside in rotating disks \citep{ogle_jet-powered_2010,leftley_jwstnirspec_2024}. In A2597, the confinement and deflection of the jets by the surrounding dense multiphase gas, as suggested by the gas morphology and kinematics (Section \ref{subsubsec:velocity}), may prolong their interaction with the molecular reservoir and help explain the relatively high \htwo\ luminosity for its cavity power.

Although the jets appear capable of powering the observed molecular emission in A2597, the total radiative losses across the molecular, atomic, and ionized gas could be substantially larger. In 3C 305, for example, \citet{sebastian_jwst_2026} find that the modeled UV--IR luminosity of shock-ionized gas exceeds previous jet-power estimates by a factor of $\sim3$--7. Those estimates, based on the energetics and expansion age of the jet-driven outflow and radio lobes or on radio-luminosity scaling relations \citep{hardcastle_nature_2012}, may underestimate the jet power if shocks dominate the ionized-gas heating. In A2597, the X-ray cavities provide an independent estimate of the time-averaged mechanical power. In a forthcoming paper, we will jointly model the molecular and ionized emission to determine whether the jets can supply sufficient energy to sustain the observed emission across all gas phases.

\subsubsection{Transferring Jet Energy to the Molecular Gas}
\label{subsubsec:jet_energy_transfer}

Evidence for jet-driven shocks in A2597 already exists on large scales. Deep \textit{Chandra} observations revealed a nearly circular X-ray surface-brightness edge at $\sim50$ kpc, with a density jump and tentative temperature increase consistent with a weak shock of Mach number $\sim1.1$ \citepalias{omoruyi_deep_2026}. Old 330 MHz radio plasma lies just inside this edge, suggesting a shock driven by the expanding radio lobes. Closer to the supermassive black hole, the younger 8.4 GHz radio lobes are embedded within the multiphase nebula, where their expansion could similarly drive shocks into the surrounding gas. The broadest \htwo\ profiles occur near the southern radio deflection and beneath the northern lobe, with broad emission extending away from the jet axis, particularly in the ionized gas (Figure \ref{fig:kinematics}). Similar off-axis broadening is attributed to jet--disk interactions in Seyfert galaxies and radio-quiet quasars \citep{venturi_magnum_2021,girdhar_quasar_2022,audibert_jet-induced_2023}, although the role of disk orientation is less clear in A2597 and some other radio-loud AGNs \citep{riffel_jet-driven_2026}.

While the line widths do not directly constrain the shock speeds, the expanding lobes could drive faster shocks through diffuse gas and slower shocks into dense molecular clouds, as modeled for Stephan's Quintet \citep{guillard_h2_2009}. This density-dependent response could help explain why the ionized gas exhibits broader profiles than the molecular gas despite their similar bulk motions, as also observed between H$\alpha$ and CO in A2597 \citepalias{tremblay_galaxy-scale_2018} and between ionic and \htwo\ lines in other radio galaxies \citep{guillard_strong_2012}. The different lines may even sample layers of different densities within the same clouds, as proposed for NGC 1275 \citep{riffel_ionized_2020}.

Whether the radio lobes can drive the modeled shocks directly into the molecular clouds depends on the pressure at the lobe--cloud interface and the surface area over which the shocks dissipate energy. For Model C, the shock ram pressure is $P_{\rm ram}/k_{\rm B}=\rho v_{\rm s}^2/k_{\rm B}\sim6.1\times10^7$ K cm$^{-3}$, where $\rho=1.4m_{\rm H}n_{\rm H}$. This exceeds the minimum synchrotron pressures of the kpc-scale radio lobes ($\sim(1\text{--}2)\times10^7$ K cm$^{-3}$) and the compact radio source ($\sim5\times10^7$ K cm$^{-3}$), shown in the lower-left and lower-middle panels of Figure \ref{fig:multiphase_shocks} \citep{pollack_vla_2005}. The 10 \kms\ shock model requires an even higher ram pressure of $\sim1.7\times10^8$ K cm$^{-3}$ because of its much higher preshock density. Since the synchrotron pressures are minimum estimates, direct shock driving remains possible, particularly for Model C. 

The fitted shock surface area of Model C, $2.66\times10^7$ pc$^2$, is comparable to the projected CO(2--1) area of $2.62\times10^7$ pc$^2$ enclosed by the outer contour in the left map of Figure \ref{fig:pah} within our total aperture. The available molecular cloud surface area could be considerably larger if the gas is fragmented into small clouds with low volume filling factors, as expected from studies of cooling multiphase gas \citep{mccourt_characteristic_2018,farber_multiphase_2023}.

Even if the radio lobes cannot exert sufficient pressure over the required cloud surface area, they could drive shocks indirectly through collisions between molecular clouds \citep{ogle_jet-powered_2010,guillard_strong_2012}. The bluer and redder \htwo\ components overlap spatially in regions of broad emission, as might be expected if the expanding lobes displace clouds in different directions. If these components trace colliding streams of comparable density, their typical line-of-sight velocity separation of $\sim130$ \kms\ would correspond to an inflow speed of $\sim65$ \kms\ on each side in a symmetric, head-on collision along the line of sight. At $n_{\rm H}=100$ cm$^{-3}$, the resulting ram pressure of $\sim7\times10^7$ K cm$^{-3}$ is comparable to that required by Model C. 

Spatial overlap alone does not establish that the clouds are colliding, however, since the velocity components could instead trace the near and far sides of an expanding shell \citep{veilleux_galactic_2005}. To test whether velocity separation is related to molecular heating, we matched the maps to $1\arcsec$ resolution and derived temperatures from the \htwo\ 0--0 S(3)/S(1) ratio. We selected pairs of spaxels separated by at least $1\arcsec$ on the sky, with projected nuclear radii differing by no more than $0\farcs30$ and velocity separations differing by at least 30 \kms. To control for differences in the line profiles, we required the widths of the corresponding bluer and redder S(3) components to agree within 10\% of their pairwise mean and the bluer component's fraction of the total flux to differ by no more than 0.05. In 58 of the 64 matched pairs drawn from 46 spaxels, the molecular gas was warmer where the velocity components were closer together, with a median temperature difference of 14 K across all pairs. If the components trace colliding streams, the warmer gas at smaller velocity separations could mark regions where the streams have already exchanged momentum, reducing their relative speed and heating the gas. We treat this trend as tentative, however, because many pairs sample overlapping regions.

The dissipation of jet-driven gas motions through shocks and cloud collisions could also explain why the molecular excitation remains broadly similar beyond the radio lobe boundaries. Although the molecular gas is warmer along these boundaries, the faint aperture and bright inner filaments exhibit broadly similar rotational and $v=1$ \htwo\ excitation despite their different surface brightnesses and distances from the lobes (Section \ref{subsubsec:excitation}). The lobes may drive turbulent motions that dissipate energy throughout the molecular reservoir rather than only at the lobe--cloud interfaces. \citet{li_direct_2020} inferred a turbulent driving scale of $\sim4$ kpc from the H$\alpha$ and CO velocity structure functions in the inner filaments of A2597, comparable to the size of the inner X-ray cavities. The dissipation of these motions could produce similar shock conditions throughout the inner nebula, with differences in the amount of shocked gas contributing to variations in \htwo\ surface brightness. 

Magnetic fields may also facilitate energy transport along the filaments, although the existing Faraday rotation measurements cover only a small part of the southern radio lobe and primarily probe the intervening magnetized gas \citep{pollack_vla_2005}. Radio polarimetry of NGC 3079 and NGC 3516 has revealed magnetic fields aligned with radio filaments and ordered, possibly helical fields along radio lobes, respectively \citep{sebastian_filamentary_2019,ghosh_structures_2025,ghosh_lobes_2025}. More sensitive multifrequency radio polarimetry of A2597 could help determine whether ordered magnetic fields follow the molecular filaments, while infrared spectroscopy of the outer filaments could establish how far these excitation conditions persist.

\subsubsection{Star Formation's Contributions to Gas Excitation and Response to Jet Feedback}
\label{subsubsec:sf}

Early \textit{HST} observations of A2597 favored stellar UV excitation of the warm \htwo\ over X-ray heating and shocks \citep{donahue_hubble_2000}, although the limited coverage of rotational and higher-vibrational transitions prevented a definitive distinction between these mechanisms. With our broader coverage of the \htwo\ excitation ladder, we can now place more direct constraints on the contribution from UV fluorescence. In low-density gas, far-ultraviolet photons excite \htwo\ into electronic states that subsequently decay, preferentially populating higher vibrational levels. If UV fluorescence dominated the excitation in this regime, we would expect the vibrational levels to be overpopulated relative to the rotational ladder. In A2597, we instead observe the opposite (Section \ref{subsubsec:excitation}). The reference fluorescent model of \citet{black_fluorescent_1987} predicts 2--1 S(3)/1--0 S(3) $\approx0.52$, compared with an observed ratio of $\sim0.11$ in the total aperture of A2597. Even if UV fluorescence accounts for all the observed 2--1 S(3) emission, its contribution to the 1--0 S(3) flux would be at most $0.11/0.52\approx21$\% under this model. Collisions in dense UV-illuminated gas can lower this ratio, however, as seen in the Orion Bar, where the observed ratio ranges from $\sim0.28$ to 0.36 \citep{peeters_pdrs4all_2024}. Thus, while our measurements disfavor low-density UV fluorescence, the vibrational populations alone do not rule out heating by young stars.

The rotational \htwo\ emission in A2597 is unusually luminous relative to tracers of star formation. As shown in the right panel of Figure \ref{fig:sf_v_jet}, the ratio of A2597's S(2)+S(3) luminosity to its \textit{Spitzer} 24\,\micron\ luminosity is more than 100 times the median for the SINGS star-forming nuclei \citep{roussel_warm_2007}. We find similar discrepancies when comparing the rotational excitation ladders of galaxies observed with JWST after scaling them to the hydrogen recombination-line surface brightness of A2597. At equal Pfund $\alpha$ (Pf$\alpha$, 7.46 \micron) surface brightness, the published measurements of NGC 5253 and I Zw 18 give median rotational \htwo\ line strengths of only 0.16 and 0.48\% of those in A2597, respectively, as shown in the right panel of Figure \ref{fig:h2_recombination_comparison} \citep{beck_nebular_2026,hunt_ionized_2025,hunt_molecular_2025}. These dwarf galaxies are imperfect controls, since their low metallicities may affect the dust abundance, molecular content, and radiation field. Differences in the cloud populations within each aperture may also affect the \htwo\unskip-to-recombination-line ratios, particularly since translucent clouds are also known to contribute substantial rotational \htwo\ emission with little accompanying recombination emission \citep{ingalls_spitzer_2011}. The nuclear regions of M83 and F10565+2448 come closer to A2597's rotational \htwo\ emission, although both allow contributions from other heating processes: M83 hosts a nuclear starburst with evidence for shocks \citep{hernandez_m83_2023}, while F10565+2448 hosts both a starburst and an AGN \citep{dan_resolving_2026}.

The differences in \htwo\unskip-to-recombination-line ratios could be smaller if we have underestimated the amount of star formation in A2597. The FUV-derived SFR of $0.79\,\msun\,\mathrm{yr}^{-1}$, corrected only for Milky Way foreground extinction, is substantially lower than the Pa$\alpha$-derived estimate of $5.1\,\msun\,\mathrm{yr}^{-1}$. Correcting the FUV emission for internal extinction using the MUSE H$\alpha$/H$\beta$ map, assuming that the stellar color excess is 44\% of that of the ionized gas, raises the inferred SFR to $2.25\,\msun\,\mathrm{yr}^{-1}$, still below the Pa$\alpha$-derived estimate. To test whether even more heavily obscured star formation could account for the excess rotational \htwo\ emission, we apply the strongest extinction correction considered by \citet{oonk_far-ultraviolet_2011} for their 18 kpc-radius aperture to the FUV emission within our $2\farcs31$-radius JWST aperture. This yields an SFR of $\sim18\,\msun\,\mathrm{yr}^{-1}$, approximately 3.5 times the Pa$\alpha$-derived estimate. Even after increasing the normalization of the comparison ladders by this factor, the median rotational \htwo\ line strengths in NGC 5253 and I Zw 18 reach only 0.56 and 1.7\% of those in A2597, respectively. Thus, even under this extreme extinction scenario, the sampled star-forming regions produce far less rotational \htwo\ emission per unit star formation than would be required to explain A2597's \htwo\ luminosity.

Unlike the star-forming dwarfs, the radio galaxy 3C 326 N, where mechanical heating is thought to dominate the molecular emission, shows \htwo\ line strengths relative to recombination-line emission much closer to those of A2597. After scaling the 3C 326 N excitation ladder to the extinction-corrected Pa$\alpha$ surface brightness of A2597, its S(3), S(5), and S(6) line strengths are only $\sim1.5$--2.0 times higher than those of A2597, as shown in the middle panel of Figure \ref{fig:h2_recombination_comparison} \citep{leftley_jwstnirspec_2024}. Similarly bright \htwo\ emission has been attributed to jet-driven shocks in 3C 305 \citep{sebastian_jwst_2026}, although the matched-aperture line fluxes needed for the same comparison are not reported. These comparisons, together with the vibrational populations and the evidence for jet--gas interactions discussed above, favor mechanical heating over stellar heating as the dominant source of the \htwo\ emission in A2597. In future work, we will extend this aperture-matched comparison across host stellar mass and examine how molecular cloud properties affect the \htwo\unskip-to-recombination-line ratios in regions dominated by star formation, shocks, and AGN heating.

Despite similarities in their molecular emission, A2597 and 3C 326 N appear to differ in their star formation efficiencies. Within the total JWST aperture, the CO-derived cold \htwo\ mass of $2.0\times10^9\,\msun$ and the extinction-corrected FUV star formation rate of $2.25\,\msun\,\mathrm{yr}^{-1}$ imply a molecular depletion time of about 0.9 Gyr, comparable to those measured in the centers of nearby star-forming disk galaxies \citep{fisher_molecular_2013,querejeta_stellar_2021}. In 3C 326 N, the star formation rate inferred from the infrared spectral energy distribution is only $\sim0.09\,\msun\,\mathrm{yr}^{-1}$ \citep{lanz_star_2016}. Assuming a cold molecular mass near the ALMA CO(1--0) upper limit of $8\times10^8\,\msun$, \citet{leftley_jwstnirspec_2024} find that the star formation rate surface density falls a factor of $\sim23$ below the Kennicutt--Schmidt relation. They attribute this deficit to jet-driven turbulence suppressing star formation, consistent with the earlier interpretation of the broad [C II] emission \citep{guillard_exceptional_2015}. The relatively normal depletion time in A2597 suggests, however, that jet-driven turbulence does not necessarily suppress star formation. The stellar ages estimated from UV and optical colors in A2597 span roughly 5--700 Myr \citep{oonk_far-ultraviolet_2011}, bracketing the estimated X-ray cavity ages of 10--200 Myr and suggesting that star formation has occurred during the period spanned by repeated feedback episodes \citep{tremblay_residual_2012}. There is even some evidence that the jets may promote star formation locally: the northern FUV arc follows the leading edge of the northern radio lobe and contains some of the youngest stellar populations inferred from these colors \citep{tremblay_residual_2012}. Spectroscopically dating the young stellar populations near and away from the radio lobes and comparing their ages with those of the X-ray cavities may help establish whether the expanding lobes have triggered or suppressed star formation.

\subsubsection{Additional Sources of Molecular Heating}
\label{subsubsec:additional_heating}

Although the radio lobes appear to shape and disturb A2597's molecular nebula, the broadly similar \htwo\ excitation near and far from the lobes motivates considering other heating mechanisms. Radiation from the surrounding X-ray atmosphere, particularly from cooling plasma, could be absorbed by the molecular filaments, while cosmic rays supplied by the radio source could contribute if they propagate beyond the lobe boundaries. Both X-rays and cosmic rays ionize molecular gas, producing energetic electrons that can heat and excite \htwo\ even in relatively cool, dense clouds \citep{tine_infrared_1997}. Radiation from cooling intracluster gas has long been proposed as a source of excitation for both the ionized \citep{voit_self-irradiated_1990,donahue_photoionization_1991} and molecular gas \citep{jaffe_hii_2005}, with \citet{polles_excitation_2021} reproducing observed ro-vibrational \htwo\ line ratios in cool-core filaments using models that include this radiation. In the Perseus Horseshoe filament, \citet{ferland_collisional_2009} reproduced the observed \htwo\ spectrum to within a factor of two using particle heating, requiring ionization rates well above their adopted Galactic background.

From the deprojected emissivity of the diffuse atmosphere in A2597, we estimate a 0.2--2 keV flux of $\sim3\times10^{-3}$ erg s$^{-1}$ cm$^{-2}$ at $r\sim1.5$ kpc \citepalias{omoruyi_deep_2026}. Fits to the \textit{XMM--Newton} Reflection Grating Spectrometer spectrum imply an absorbed cooling luminosity of $2.1\times10^{43}$ erg s$^{-1}$ \citep{fabian_hidden_2023}, approximately ten times the \htwo\ 0--0 S(1)--S(9) luminosity in our total aperture. If this power were emitted isotropically from the center, it would correspond to a flux of $\sim8\times10^{-2}$ erg s$^{-1}$ cm$^{-2}$ at 1.5 kpc. How much of this power reaches the molecular filaments depends on where the cooling radiation is emitted and absorbed \citep{fabian_hidden_2022,fabian_hidden_2023}. The contribution from cosmic rays is similarly uncertain, since the observed radio emission provides little constraint on the low-energy particles responsible for ionization inside molecular clouds \citep{padovani_cosmic_2009}.

Our exploratory \textsc{Cloudy} models, shown in Figure \ref{fig:cloudy_examples} and described in Appendix \ref{app:cloudy_examples}, broadly reproduce the rotational \htwo\ excitation through X-ray and cosmic-ray heating. After scaling each model to match the 0--0 S(3) line, the RMS differences across the remaining eight rotational lines are 0.365 and 0.438 dex for the X-ray and cosmic-ray models, respectively. Although the X-ray model adopts an incident flux 26 times greater than our diffuse-atmosphere estimate, this flux is comparable to that inferred from the absorbed cooling luminosity if the radiation is emitted centrally and reaches the molecular filaments. However, the X-ray model does not reproduce all the vibrational line strengths, while the cosmic-ray model predicts an \htwo\ 0--0 S(2)/Pa$\alpha$ ratio of 0.37, compared with the observed ratio of 1.9--2.0. The vibrational and recombination lines therefore reveal limitations of both heating models that the rotational ladder alone would miss.

Ultimately, X-rays, cosmic rays, and mechanical dissipation could all contribute to heating the same filaments, with the radio lobes supplying shocks and energetic particles while the surrounding cooling plasma provides additional radiative heating. Distinguishing their contributions requires modeling the emission across gas phases. The [C\,II] and [O\,I] lines detected with \textit{Herschel}/PACS extend the measured line budget beyond \htwo, although their larger apertures limit direct comparisons with our JWST measurements \citep{edge_herschel_2010}. In a forthcoming paper incorporating new \textit{HST}/COS spectroscopy of A2597, we will jointly model the UV, optical, and infrared emission to estimate how much power the shocks require and test whether the mechanical power inferred from the X-ray cavities is sufficient. Because models of gas excitation and emission may not fully capture the complex gas conditions within galaxies, comparisons with regions where X-ray irradiation or cosmic-ray ionization rates are independently constrained could provide useful empirical benchmarks, as we have begun to do for star-forming environments in Figure \ref{fig:h2_recombination_comparison}. The challenge, however, is isolating individual heating mechanisms, since even spatially resolved apertures can encompass gas exposed to several excitation processes. 

\subsection{Sustaining the Multiphase Fountain}
\label{subsec:fountain}

At the observed luminosity, the warm \htwo\ in A2597 radiates away its thermal energy in only $\sim 10^2$ yr for the fitted temperature distribution (Section \ref{subsubsec:h2_mass}). Applying the same calculation to two other cool-core BCGs with published JWST/MIRI rotational \htwo\ measurements gives similarly short cooling times of tens of years in MACS 1931$-$26 and approximately a century in Phoenix \citep{ghodsi_warm_2025,reefe_cold_2025}. Regardless of the heating mechanism, these short cooling times require repeated heating or a continuous supply of gas passing through the warm molecular phase. 

The motions driven by the expanding radio lobes could provide a longer-lived energy reservoir. Dividing the kinetic energy of each molecular phase within the total aperture by the \htwo\ 0--0 S(1)--S(9) luminosity gives dissipation times of about 1.2 Myr for the warm gas and $\sim2$--15 Myr for the cold gas over the mass range in Section \ref{subsubsec:h2_mass}. These timescales are upper limits, since bulk motions may contribute to the measured line widths and only part of the kinetic energy may be radiated through the observed \htwo\ lines. For comparison, \citet{ghodsi_warm_2025} infer warm-\htwo\ dissipation times of 0.26 Myr in the MACS 1931$-$26 BCG and 0.72 Myr in its tail, while the annular estimates of \citet[][Figure 14]{reefe_cold_2025} span $\sim$20--110 Myr across the inner $\sim15$ kpc of Phoenix.

\begin{figure}
    \centering
    \includegraphics[width=\columnwidth,height=.44\textheight,keepaspectratio]{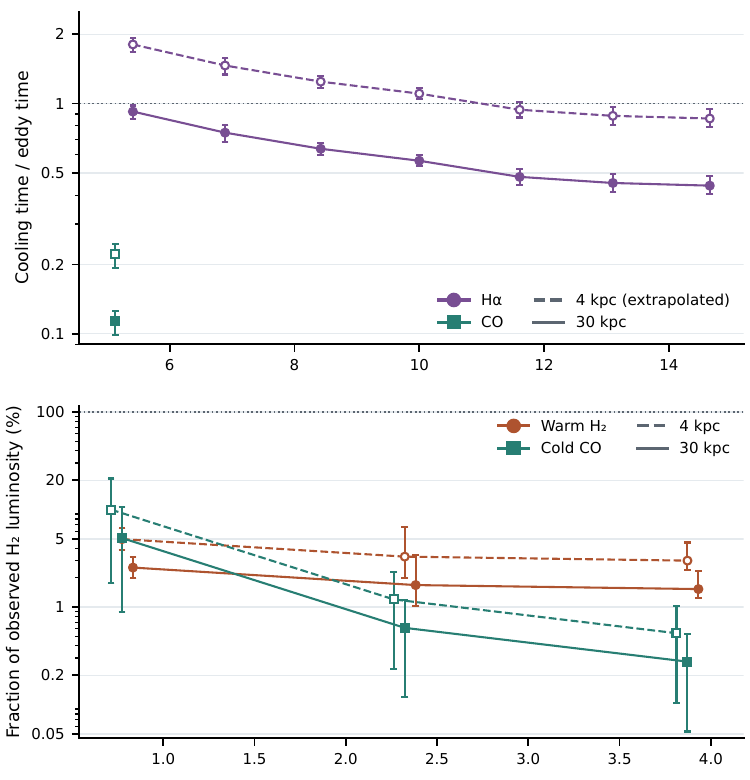}
    \caption{Radial profiles of gas cooling and molecular energy dissipation in A2597 as a function of projected radius in kpc, measured in $1\arcsec$-wide annuli. \textit{Top:} Hot-atmosphere cooling time from \protect\citetalias{omoruyi_deep_2026} relative to the eddy turnover time inferred from H$\alpha$ and CO(2--1). The 4 kpc driving-scale calculation is extrapolated across the plotted radii. \textit{Bottom:} Fraction of the observed \htwo\ S(1)--S(5) luminosity that molecular kinetic energy could supply if dissipated over one eddy time, using H$\alpha$ and CO eddy times for the warm and cold gas, respectively. The outermost annulus has limited coverage (17\% for warm \htwo\ and 9\% for the common CO/\htwo\ footprint). Error bars account for uncertainties in the timescales and molecular masses. Dotted lines mark unity in both panels.}
    \label{fig:timescales}
\end{figure}

The lifetime of an energy reservoir does not, by itself, determine how rapidly that energy can be dissipated. To test whether turbulent dissipation over an eddy turnover time could sustain the observed emission, we compare $E_{\rm kin}/t_{\rm eddy}$ with the \htwo\ 0--0 S(1)--S(5) luminosity in each annulus, as shown in the bottom panel of Figure \ref{fig:timescales}. This power ratio is equivalent to $t_{\rm diss}/t_{\rm eddy}$. Unlike the aperture-integrated estimates above, this calculation uses local line widths rather than including velocity differences between regions. In the $1\arcsec$--$2\arcsec$ annulus, for example, the warm molecular reservoir could sustain the observed luminosity for 1.44 Myr but supplies only 1.7\% of the required power if its energy dissipates over the 86 Myr eddy turnover time at a 30 kpc driving scale. Moreover, the cold-gas dissipation time is shorter than or comparable to the estimated ages of the innermost X-ray cavities ($\sim10$--13 Myr; \citetalias{omoruyi_deep_2026}). Sustaining the observed \htwo\ emission over these cavity lifetimes therefore likely requires continued mechanical driving, with energy dissipated on timescales shorter than the eddy turnover time, deposited directly into shocks, or supplemented by other heating mechanisms. Most of the \htwo\ emission occurs at line-of-sight velocities below the estimated escape speed of $\sim600$--650 \kms\ \citepalias{tremblay_galaxy-scale_2018}. Although the three-dimensional velocities remain uncertain, much of the molecular gas may remain bound and repeatedly heat as it circulates through the galaxy. The mass processed by shocks over a cavity lifetime can therefore exceed the mass transported inward.

Condensation from the hot atmosphere could also replenish the circulating molecular reservoir. We compare the hot-gas cooling time with the eddy turnover time using $C=t_{\rm cool,hot}/t_{\rm eddy}$, with $C\sim1$ indicating conditions favorable for condensation \citep{gaspari_shaken_2018}. We estimate $t_{\rm eddy}=2\pi r^{2/3}L^{1/3}/\sigma_{\rm 3D}$, adopting $\sigma_{\rm 3D}=\sqrt{3}\,\sigma_{\rm los}$ for isotropic motions and driving scales of $L=4$ kpc for the inner filaments and $L=30$ kpc for the broader nebula. At 5.4 kpc, the first H$\alpha$ bin with X-ray coverage, we obtain $C=0.92^{+0.06}_{-0.07}$ for the 30 kpc driving scale, while extrapolating the 4 kpc calculation to the same radius gives $C=1.81^{+0.11}_{-0.13}$, as shown in the top panel of Figure \ref{fig:timescales}. To constrain the cooling rate more directly, we search for [\ion{Ne}{vi}] emission, which traces gas cooling through $\sim10^{5.5}$ K \citep{reefe_directly_2025}. We obtain attenuation-corrected $3\sigma$ flux limits of $7.77\times10^{-17}$ and $3.57\times10^{-16}$ erg s$^{-1}$ cm$^{-2}$ in the nuclear and total apertures, respectively, estimating the noise from line-free windows of the same width as our $\pm400$ \kms\ search window. Adopting the intrinsic [Ne VI] luminosity of $5\times10^{36}$ erg s$^{-1}$ per \msun\ yr$^{-1}$ predicted for a 0.55-solar steady cooling flow by \citet[Section 4.1 and Table 2]{fabian_hidden_2024}, these correspond to cooling-rate upper limits of $\sim250$ and $\sim1200$ \msun\ yr$^{-1}$. These limits are too high to constrain either the classical \textit{Chandra} cooling rate of $\sim210$ \msun\ yr$^{-1}$ within the central $\sim60$ kpc \citepalias{omoruyi_deep_2026} or the rate of $67^{+139}_{-19}$ \msun\ yr$^{-1}$ (90\% confidence) inferred from the \textit{XMM--Newton} RGS spectrum using an intrinsically absorbed cooling-flow model \citep{fabian_hidden_2023}, which also probe different temperatures and apertures.

Some of the circulating molecular gas may ultimately fuel the radio activity that heats it. Redshifted CO absorption against the radio core provides evidence for inward-moving cold gas \citep{tremblay_cold_2016}, while the compact, disk-like velocity gradient in our Pa$\alpha$ and \htwo\ 1--0 S(3) position--velocity cuts suggests that some gas could settle into a circumnuclear disk. Such structures form from inflowing gas in simulations \citep{li_simulating_2012,beckmann_dense_2019,guo_magnetized_2024} and have been observed in molecular gas in Perseus \citep{oosterloo_closing_2024} and ionized gas in M87 \citep{osorno_revisiting_2023}. In Centaurus, JWST resolves a rotating disk of radius $\sim120$ pc and traces its kinematic connection to a larger filament \citep{marquis_mapping_2026,hlavacek_larrondo_centaurus_2026}. The Bondi radius in Centaurus is estimated to be $\sim70$ pc \citep{fabian_hst_2016}, giving approximately four resolution elements across the Bondi diameter at the $\sim35$ pc resolution of the Pa$\alpha$ observations \citep{marquis_mapping_2026}. At our effective NIRSpec resolution of $\sim250$ pc, a disk comparable to that in Centaurus would span only one resolution element, while the $\sim100$ pc diameter disk in NGC 1275 would remain unresolved \citep{oosterloo_closing_2024}. Adopting $M_{\rm BH}=1.3\times10^9\,\msun$ \citepalias{omoruyi_deep_2026}, we estimate a Bondi radius of $\sim22$ pc in A2597, also well below our resolution, although a cooler central gas component would increase this radius.

The transition from extended filaments to circumnuclear gas may also involve a change in the dominant excitation mechanism. In Centaurus, the filaments exhibit \htwo\ 1--0 S(1)/Pa$\alpha$ ratios of 0.89--1.43, while the compact nuclear regions have much lower ratios of 0.22--0.31 and lie near the AGN photoionization sequence in the S(1)/Pa$\alpha$ versus S(5)/Pa$\alpha$ diagnostic \citep{pereira_revealing_2026}. In A2597, \citetalias{oonk_distribution_2010} measured a ratio of $1.29\pm0.05$ in the nucleus and 0.75--1.33 along filaments extending to $\sim22$ kpc. Our extinction-corrected JWST ratios span 1.06--1.53 across the six apertures, with a nuclear ratio of 1.42, although emission from a compact region with lower \htwo\unskip/Pa$\alpha$ could be blended with that of the surrounding filaments. Higher-resolution observations would help establish whether A2597 hosts a circumnuclear disk connected to its larger molecular filaments and whether the excitation changes as the gas approaches the black hole. Nevertheless, the coexistence of inward-moving clouds and disturbed gas throughout the nebula is consistent with the multiphase fountain expected in chaotic cold accretion. Indeed, \citet{gaspari_shaken_2018} identified A2597 as a candidate for chaotic cold accretion from the narrow, redshifted CO absorption and broader surrounding emission. Interactions between circulating clouds can dissipate kinetic energy and redistribute angular momentum, allowing some gas to fall inward and fuel the radio activity while the remaining gas continues to circulate and be repeatedly heated.

\section{Conclusion}
\label{sec:conclusion}

How active galactic nuclei transfer energy to the coldest, densest gas in their host galaxies is central to understanding how feedback regulates star formation and black hole growth. With JWST MIRI/MRS and NIRSpec IFU observations of the Abell 2597 brightest cluster galaxy, we have examined this process in unprecedented detail, resolving the warm molecular gas into a network of narrow filaments and compact knots surrounding the inner radio lobes. Our detection of nine rotational and dozens of ro-vibrational \htwo\ lines, together with low-ionization metal lines, hydrogen recombination lines, and PAH emission, allows us to investigate how the energy released by the central black hole is distributed throughout the multiphase nebula. Our four main results are as follows:

\begin{enumerate}[leftmargin=*]
\item \textit{Kinematics.} The warm molecular and ionized gas share complex velocity patterns, with overlapping \htwo\ velocity components and molecular motions that differ substantially from those of the stars. Both phases exhibit broad profiles extending laterally from the radio axis. Despite its broader profiles, the warm ionized gas accounts for about 14\% of the combined inferred kinetic energy of the two warm phases, due to its substantially lower mass (Sections \ref{subsubsec:velocity} and \ref{subsubsec:ion_gas}).

\item \textit{Gas excitation.} The \htwo\ vibrational levels are systematically underpopulated relative to the rotational levels, favoring collisional excitation, while the normalized excitation ladders remain remarkably similar across the inner nebula despite large variations in surface brightness. Near-infrared line ratios also favor a substantial nonstellar contribution to the ionized emission. If powered entirely by young stars, the attenuation-corrected Pa$\alpha$ and PAH luminosities imply SFRs of $\sim5.1$ and $\sim0.18\,\msun\,\mathrm{yr}^{-1}$, respectively. Comparisons with star-forming galaxies suggest that star formation is unlikely to dominate molecular heating in A2597, even allowing for substantial obscured star formation. X-rays and cosmic rays could contribute to heating throughout the nebula, although their relative importance remains unconstrained (Sections \ref{subsubsec:excitation}, \ref{subsec:ionized}, \ref{subsec:pahs}, \ref{subsubsec:sf}, and \ref{subsubsec:additional_heating}).

\item \textit{Jet-driven heating and star formation.} The disturbed gas kinematics and elevated molecular temperatures along the radio lobe boundaries favor jet-driven shocks as the main heating source of the luminous \htwo. A 60 \kms\ magnetized shock model requires about 3.2\% of the total cavity power to reproduce the luminosity of five ortho-\htwo\ rotational lines. Although the pressures at the lobe--cloud interfaces remain uncertain, head-on collisions between molecular clouds with the observed typical velocity separation of $\sim130$ \kms\ could generate the ram pressure required by this shock model. If the jets dominate molecular heating, the similar \htwo\ excitation across the inner nebula suggests that their energy dissipates well beyond the lobe boundaries, possibly through turbulence. Despite the evidence for substantial mechanical heating, the cold molecular gas depletion time of $\sim0.9$ Gyr is comparable to those in the centers of nearby star-forming disk galaxies, suggesting that efficient coupling of jet energy to the molecular gas does not necessarily suppress star formation (Sections \ref{subsubsec:shocks}--\ref{subsubsec:additional_heating}).

\item \textit{Gas circulation and black hole fueling.} The $\sim8.1\times10^7\,\msun$ of warm \htwo\ accounts for $\sim3$--25\% of the cold molecular mass, depending on the CO conversion factor, and would radiate its thermal energy in only $\sim10^2$ yr. The kinetic energy reservoirs of the warm and cold molecular gas could sustain this emission for at most about 1.2 and $\sim2$--15 Myr, respectively. However, dissipation over an eddy turnover time cannot supply the full observed luminosity, suggesting that sustained mechanical heating requires continued driving and more rapid dissipation. Our [\ion{Ne}{vi}] nondetection places an upper limit of $\sim250\,\msun\,\mathrm{yr}^{-1}$ on the nuclear cooling rate, but is too high to constrain the rates inferred from X-ray spectroscopy. The compact nuclear velocity gradient in Pa$\alpha$ and \htwo, together with previous evidence for cold gas inflow, is consistent with the multiphase fountain envisioned in chaotic cold accretion, in which some of the circulating molecular gas fuels the AGN activity that in turn heats and disturbs the surrounding reservoir (Sections \ref{subsubsec:h2_mass}, \ref{subsubsec:velocity}, and \ref{subsec:fountain}). 
\end{enumerate}

If the radio jets truly are the dominant source of molecular heating, our results suggest that substantial energy transfer to the molecular gas need not be accompanied by gas expulsion or suppressed star formation. In Abell 2597, at least, the jets appear to repeatedly heat and stir a molecular reservoir that continues to form stars and may fuel subsequent episodes of AGN activity. Understanding the impact of AGN feedback on galaxy growth therefore continues to depend on how much energy the black hole releases and how that energy dissipates through the multiphase gas.

\section*{Acknowledgments}
We are particularly grateful to Bruce Draine and Jenny E. Greene for productive discussions that helped shape the interpretation of the data. We are also grateful to Aimee Schechter for her thoughtful feedback on the manuscript.

MR acknowledges support from the National Science Foundation Graduate Research Fellowship under Grant No. 2141064. M.G. acknowledges support from the ERC Consolidator Grant \textit{BlackHoleWeather} (101086804). T.E.C. acknowledges 6.1 Base Funding for basic research in radio astronomy at the U.S. Naval Research Laboratory. M.D. acknowledges support from JWST award JWST-GO-05018.002-A. Y.L. acknowledges support from NASA grant 80NSSC22K0668 and NSF grants AST-2514692, AST-2510198, and CAREER award AST-2516092. C.P.O. acknowledges support from the Natural Sciences and Engineering Research Council of Canada and the Canadian Space Agency through grant 23JWGO2B09. S.W.R. acknowledges support from the Chandra X-ray Center through NASA contract NAS8-03060 and the Smithsonian Institution. H.R.R. acknowledges a Research Leadership Award from the Leverhulme Trust. Y.S. acknowledges NASA award 80NSSC24K1776 and Chandra awards GO5-26073X and GO5-26051X.  

This work uses observations from JWST program 4094, a NASA/ESA/CSA mission. We obtained the data from the Mikulski Archive for Space Telescopes at the Space Telescope Science Institute, which the Association of Universities for Research in Astronomy operates for NASA under contract NAS5-03127.

This work uses ALMA data from ADS/JAO.ALMA\#2012.1.00988.S and ADS/JAO.ALMA\#2026.1.00857.S. ALMA partners include ESO on behalf of its member states, NSF (USA), NINS (Japan), NRC (Canada), NSTC and ASIAA (Taiwan), and KASI (Republic of Korea), in cooperation with the Republic of Chile. ESO, AUI/NRAO, and NAOJ operate the Joint ALMA Observatory. Associated Universities, Inc. operates the National Radio Astronomy Observatory and the Green Bank Observatory for the U.S. National Science Foundation.

\noindent\textit{Facilities:} JWST (MIRI, NIRSpec), ALMA, Chandra (ACIS-S), HST, VLT (MUSE, SINFONI), Spitzer, VLA, LOFAR, Gemini-N, Nordic Optical Telescope.

\noindent\textit{Software:} Astropy \citep{robitaille_astropy_2013,collaboration_astropy_2018,collaboration_astropy_2022},
CASA \citep{mcmullin_casa_2007},
CIAO \citep{fruscione_ciao_2026},
IPython \citep{perez_ipython_2007},
LOKI \citep{reefe_loki_2025},
Matplotlib \citep{caswell_matplotlibmatplotlib_2022},
NumPy \citep{van_der_walt_numpy_2011},
PDRTpy \citep{pound_photodissociation_2022},
PySpecKit \citep{ginsburg_pyspeckit_2011},
SciPy \citep{virtanen_scipy_2020}
.

The AI tools ChatGPT, Claude, and Grammarly were used to prepare this manuscript. Grammarly Pro was used for grammar editing and text phrasing. Claude Fable 5.1 in CoWork and ChatGPT's Sol version 5.6 in Codex assisted with specific coding and data-analysis tasks, such as independently reproducing and checking results from cited studies, and preparing the analysis code for public release. The lead author takes responsibility for the scientific interpretations and conclusions.

\section*{Data Availability}
The JWST observations are available from the Mikulski Archive for Space Telescopes under the program IDs in Table \ref{tab:observations}. The Chandra observations listed in Table \ref{tab:observations} are available through \href{https://doi.org/10.25574/cdc.384}{Chandra Data Collection 384} \citep{omoruyi_deep_2026}. The machine-readable table of observed fluxes and upper limits in Appendix B will be made available upon publication. The analysis code will be released on GitHub at the same time.

\bibliographystyle{mnras}
\bibliography{references_mnras}

@article{allen_mappings_2008,
	title = {The {MAPPINGS} {III} {Library} of {Fast} {Radiative} {Shock} {Models}},
	journal = {The Astrophysical Journal Supplement Series},
	volume = {178},
	issn = {0067-0049},
	url = {https://iopscience.iop.org/article/10.1086/589652},
	doi = {10.1086/589652},
	language = {en},
	number = {1},
	urldate = {2026-04-29},
	publisher = {IOP Publishing},
	author = {Allen, Mark G. and Groves, Brent A. and Dopita, Michael A. and Sutherland, Ralph S. and Kewley, Lisa J.},
	month = sep,
	year = {2008},
	pages = {20},
}

@article{argyriou_jwst_2023,
	title = {{JWST} {MIRI} flight performance: {The} {Medium}-{Resolution} {Spectrometer}},
	volume = {675},
	copyright = {© The Authors 2023},
	issn = {0004-6361, 1432-0746},
	shorttitle = {{JWST} {MIRI} flight performance},
	url = {https://www.aanda.org/articles/aa/abs/2023/07/aa46489-23/aa46489-23.html},
	doi = {10.1051/0004-6361/202346489},
	language = {en},
	urldate = {2026-08-06},
	journal = {Astronomy \& Astrophysics},
	publisher = {EDP Sciences},
	author = {Argyriou, Ioannis and Glasse, Alistair and Law, David R. and Labiano, Alvaro and Álvarez-Márquez, Javier and Patapis, Polychronis and Kavanagh, Patrick J. and Gasman, Danny and Mueller, Michael and Larson, Kirsten and Vandenbussche, Bart and Glauser, Adrian M. and Royer, Pierre and Dicken, Daniel and Harkett, Jake and Sargent, Beth A. and Engesser, Michael and Jones, Olivia C. and Kendrew, Sarah and Noriega-Crespo, Alberto and Brandl, Bernhard and Rieke, George H. and Wright, Gillian S. and Lee, David and Wells, Martyn},
	month = jul,
	year = {2023},
	pages = {A111},
}

@article{argyriou_nature_2020,
	title = {The nature of point source fringes in mid-infrared spectra acquired with the {James} {Webb} {Space} {Telescope}},
	volume = {641},
	copyright = {© ESO 2020},
	issn = {0004-6361, 1432-0746},
	url = {https://www.aanda.org/articles/aa/abs/2020/09/aa37535-20/aa37535-20.html},
	doi = {10.1051/0004-6361/202037535},
	language = {en},
	urldate = {2026-08-19},
	journal = {Astronomy \& Astrophysics},
	publisher = {EDP Sciences},
	author = {Argyriou, Ioannis and Wells, Martyn and Glasse, Alistair and Lee, David and Royer, Pierre and Vandenbussche, Bart and Malumuth, Eliot and Glauser, Adrian and Kavanagh, Patrick J. and Labiano, Alvaro and Lahuis, Fred and Mueller, Michael and Patapis, Polychronis},
	month = sep,
	year = {2020},
	pages = {A150},
}

@article{birzan_radiative_2008,
	title = {Radiative {Efficiency} and {Content} of {Extragalactic} {Radio} {Sources}: {Toward} a {Universal} {Scaling} {Relation} between {Jet} {Power} and {Radio} {Power}},
	volume = {686},
	issn = {0004-637X},
	shorttitle = {Radiative {Efficiency} and {Content} of {Extragalactic} {Radio} {Sources}},
	url = {https://iopscience.iop.org/article/10.1086/591416/meta},
	doi = {10.1086/591416},
	language = {en},
	number = {2},
	urldate = {2023-10-15},
	journal = {The Astrophysical Journal},
	publisher = {IOP Publishing},
	author = {Bîrzan, L. and McNamara, B. R. and Nulsen, P. E. J. and Carilli, C. L. and Wise, M. W.},
	month = oct,
	year = {2008},
	pages = {859},
}

@article{black_fluorescent_1987,
	title = {Fluorescent {Excitation} of {Interstellar} {H} 2},
	volume = {322},
	issn = {0004-637X},
	url = {https://ui.adsabs.harvard.edu/abs/1987ApJ...322..412B},
	doi = {10.1086/165740},
	urldate = {2024-08-23},
	journal = {The Astrophysical Journal},
	publisher = {IOP},
	author = {Black, John H. and van Dishoeck, Ewine F.},
	month = nov,
	year = {1987},
	note = {ADS Bibcode: 1987ApJ...322..412B},
	pages = {412},
}

@misc{bushouse_jwst_2026,
	howpublished = {Zenodo},
	title = {{JWST} {Calibration} {Pipeline}},
	url = {https://zenodo.org/records/21364698},
	doi = {10.5281/zenodo.21364698},
	urldate = {2026-08-05},
	publisher = {Zenodo},
	author = {Bushouse, Howard and Eisenhamer, Jonathan and Dencheva, Nadia and Davies, James and Greenfield, Perry and Morrison, Jane and Hodge, Phil and Simon, Bernie and Grumm, David and Droettboom, Michael and Slavich, Edward and Sosey, Megan and Pauly, Tyler and Miller, Todd and Jedrzejewski, Robert and Hack, Warren and Davis, David and Crawford, Steven and Law, David and Gordon, Karl and Regan, Michael and Cara, Mihai and MacDonald, Ken and Bradley, Larry and Shanahan, Clare and Jamieson, William and Teodoro, Mairan and Williams, Thomas and Pena-Guerrero, Maria and Graham, Brett and Molter, Edward and Brandt, Timothy and Hayes, Christian and Cooper, Rachel and Clarke, Melanie and Filippazzo, Joseph},
	month = jul,
	year = {2026},
}

@misc{caswell_matplotlibmatplotlib_2022,
	title = {matplotlib/matplotlib: {REL}: v3.5.3},
	shorttitle = {matplotlib/matplotlib},
	url = {https://zenodo.org/record/6982547},
	doi = {10.5281/zenodo.6982547},
	urldate = {2022-08-23},
	publisher = {Zenodo},
	author = {Caswell, Thomas A. and Lee, Antony and Droettboom, Michael and Andrade, Elliott Sales de and Hoffmann, Tim and Klymak, Jody and Hunter, John and Firing, Eric and Stansby, David and Varoquaux, Nelle and Nielsen, Jens Hedegaard and Root, Benjamin and May, Ryan and Elson, Phil and Seppänen, Jouni K. and Dale, Darren and Lee, Jae-Joon and McDougall, Damon and Straw, Andrew and Hobson, Paul and hannah and Gustafsson, Oscar and Gohlke, Christoph and Vincent, Adrien F. and Yu, Tony S. and Ma, Eric and Lucas, Greg and Silvester, Steven and Moad, Charlie and Kniazev, Nikita},
	month = aug,
	year = {2022},
}

@article{clarke_low-frequency_2005,
	title = {Low-{Frequency} {Radio} {Observations} of {X}-{Ray} {Ghost} {Bubbles} in {A2597}: {A} {History} of {Radio} {Activity} in the {Core}},
	volume = {625},
	issn = {0004-637X},
	shorttitle = {Low-{Frequency} {Radio} {Observations} of {X}-{Ray} {Ghost} {Bubbles} in {A2597}},
	url = {https://iopscience.iop.org/article/10.1086/429717/meta},
	doi = {10.1086/429717},
	language = {en},
	number = {2},
	urldate = {2023-11-27},
	journal = {The Astrophysical Journal},
	publisher = {IOP Publishing},
	author = {Clarke, T. E. and Sarazin, C. L. and Blanton, E. L. and Neumann, D. M. and Kassim, N. E.},
	month = jun,
	year = {2005},
	pages = {748},
}

@article{colina_fe_1993,
	title = {[{Fe} ii] 1.64 {Micron} {Emission} in {High}-{Luminosity} and {Ultraluminous} {IRAS} {Galaxies}},
	volume = {411},
	issn = {0004-637X},
	url = {https://ui.adsabs.harvard.edu/abs/1993ApJ...411..565C},
	doi = {10.1086/172858},
	urldate = {2026-08-10},
	journal = {The Astrophysical Journal},
	publisher = {IOP},
	author = {Colina, Luis},
	month = jul,
	year = {1993},
	note = {ADS Bibcode: 1993ApJ...411..565C},
	pages = {565},
}

@article{colina_understanding_2015,
	title = {Understanding the two-dimensional ionization structure in luminous infrared galaxies. {A} near-{IR} integral field spectroscopy perspective},
	volume = {578},
	issn = {0004-6361},
	url = {https://ui.adsabs.harvard.edu/abs/2015A&A...578A..48C},
	doi = {10.1051/0004-6361/201425567},
	urldate = {2026-08-10},
	journal = {Astronomy and Astrophysics},
	publisher = {EDP},
	author = {Colina, Luis and Piqueras López, Javier and Arribas, Santiago and Riffel, Rogério and Riffel, Rogemar A. and Rodriguez-Ardila, Alberto and Pastoriza, Miriani and Storchi-Bergmann, Thaisa and Alonso-Herrero, Almudena and Sales, Dinalva},
	month = jun,
	year = {2015},
	note = {ADS Bibcode: 2015A\&A...578A..48C},
	pages = {A48},
}

@article{collaboration_astropy_2018,
	title = {The {Astropy} {Project}: {Building} an {Open}-science {Project} and {Status} of the v2.0 {Core} {Package}*},
	volume = {156},
	issn = {1538-3881},
	shorttitle = {The {Astropy} {Project}},
	url = {https://dx.doi.org/10.3847/1538-3881/aabc4f},
	doi = {10.3847/1538-3881/aabc4f},
	language = {en},
	number = {3},
	urldate = {2023-05-02},
	journal = {The Astronomical Journal},
	publisher = {The American Astronomical Society},
	author = {Collaboration, The Astropy and Price-Whelan, A. M. and Sipőcz, B. M. and Günther, H. M. and Lim, P. L. and Crawford, S. M. and Conseil, S. and Shupe, D. L. and Craig, M. W. and Dencheva, N. and Ginsburg, A. and VanderPlas, J. T. and Bradley, L. D. and Pérez-Suárez, D. and Val-Borro, M. de and Contributors), (Primary Paper and Aldcroft, T. L. and Cruz, K. L. and Robitaille, T. P. and Tollerud, E. J. and Committee), (Astropy Coordination and Ardelean, C. and Babej, T. and Bach, Y. P. and Bachetti, M. and Bakanov, A. V. and Bamford, S. P. and Barentsen, G. and Barmby, P. and Baumbach, A. and Berry, K. L. and Biscani, F. and Boquien, M. and Bostroem, K. A. and Bouma, L. G. and Brammer, G. B. and Bray, E. M. and Breytenbach, H. and Buddelmeijer, H. and Burke, D. J. and Calderone, G. and Rodríguez, J. L. Cano and Cara, M. and Cardoso, J. V. M. and Cheedella, S. and Copin, Y. and Corrales, L. and Crichton, D. and D’Avella, D. and Deil, C. and Depagne, É and Dietrich, J. P. and Donath, A. and Droettboom, M. and Earl, N. and Erben, T. and Fabbro, S. and Ferreira, L. A. and Finethy, T. and Fox, R. T. and Garrison, L. H. and Gibbons, S. L. J. and Goldstein, D. A. and Gommers, R. and Greco, J. P. and Greenfield, P. and Groener, A. M. and Grollier, F. and Hagen, A. and Hirst, P. and Homeier, D. and Horton, A. J. and Hosseinzadeh, G. and Hu, L. and Hunkeler, J. S. and Ivezić, Ž and Jain, A. and Jenness, T. and Kanarek, G. and Kendrew, S. and Kern, N. S. and Kerzendorf, W. E. and Khvalko, A. and King, J. and Kirkby, D. and Kulkarni, A. M. and Kumar, A. and Lee, A. and Lenz, D. and Littlefair, S. P. and Ma, Z. and Macleod, D. M. and Mastropietro, M. and McCully, C. and Montagnac, S. and Morris, B. M. and Mueller, M. and Mumford, S. J. and Muna, D. and Murphy, N. A. and Nelson, S. and Nguyen, G. H. and Ninan, J. P. and Nöthe, M. and Ogaz, S. and Oh, S. and Parejko, J. K. and Parley, N. and Pascual, S. and Patil, R. and Patil, A. A. and Plunkett, A. L. and Prochaska, J. X. and Rastogi, T. and Janga, V. Reddy and Sabater, J. and Sakurikar, P. and Seifert, M. and Sherbert, L. E. and Sherwood-Taylor, H. and Shih, A. Y. and Sick, J. and Silbiger, M. T. and Singanamalla, S. and Singer, L. P. and Sladen, P. H. and Sooley, K. A. and Sornarajah, S. and Streicher, O. and Teuben, P. and Thomas, S. W. and Tremblay, G. R. and Turner, J. E. H. and Terrón, V. and Kerkwijk, M. H. van and Vega, A. de la and Watkins, L. L. and Weaver, B. A. and Whitmore, J. B. and Woillez, J. and Zabalza, V. and Contributors), (Astropy},
	month = aug,
	year = {2018},
	pages = {123},
}

@article{collaboration_astropy_2022,
	title = {The {Astropy} {Project}: {Sustaining} and {Growing} a {Community}-oriented {Open}-source {Project} and the {Latest} {Major} {Release} (v5.0) of the {Core} {Package}*},
	volume = {935},
	issn = {0004-637X},
	shorttitle = {The {Astropy} {Project}},
	url = {https://dx.doi.org/10.3847/1538-4357/ac7c74},
	doi = {10.3847/1538-4357/ac7c74},
	language = {en},
	number = {2},
	urldate = {2023-05-02},
	journal = {The Astrophysical Journal},
	publisher = {The American Astronomical Society},
	author = {Collaboration, The Astropy and Price-Whelan, Adrian M. and Lim, Pey Lian and Earl, Nicholas and Starkman, Nathaniel and Bradley, Larry and Shupe, David L. and Patil, Aarya A. and Corrales, Lia and Brasseur, C. E. and Nöthe, Maximilian and Donath, Axel and Tollerud, Erik and Morris, Brett M. and Ginsburg, Adam and Vaher, Eero and Weaver, Benjamin A. and Tocknell, James and Jamieson, William and Kerkwijk, Marten H. van and Robitaille, Thomas P. and Merry, Bruce and Bachetti, Matteo and Günther, H. Moritz and Authors, Paper and Aldcroft, Thomas L. and Alvarado-Montes, Jaime A. and Archibald, Anne M. and Bódi, Attila and Bapat, Shreyas and Barentsen, Geert and Bazán, Juanjo and Biswas, Manish and Boquien, Médéric and Burke, D. J. and Cara, Daria and Cara, Mihai and Conroy, Kyle E. and Conseil, Simon and Craig, Matthew W. and Cross, Robert M. and Cruz, Kelle L. and D’Eugenio, Francesco and Dencheva, Nadia and Devillepoix, Hadrien A. R. and Dietrich, Jörg P. and Eigenbrot, Arthur Davis and Erben, Thomas and Ferreira, Leonardo and Foreman-Mackey, Daniel and Fox, Ryan and Freij, Nabil and Garg, Suyog and Geda, Robel and Glattly, Lauren and Gondhalekar, Yash and Gordon, Karl D. and Grant, David and Greenfield, Perry and Groener, Austen M. and Guest, Steve and Gurovich, Sebastian and Handberg, Rasmus and Hart, Akeem and Hatfield-Dodds, Zac and Homeier, Derek and Hosseinzadeh, Griffin and Jenness, Tim and Jones, Craig K. and Joseph, Prajwel and Kalmbach, J. Bryce and Karamehmetoglu, Emir and Kałuszyński, Mikołaj and Kelley, Michael S. P. and Kern, Nicholas and Kerzendorf, Wolfgang E. and Koch, Eric W. and Kulumani, Shankar and Lee, Antony and Ly, Chun and Ma, Zhiyuan and MacBride, Conor and Maljaars, Jakob M. and Muna, Demitri and Murphy, N. A. and Norman, Henrik and O’Steen, Richard and Oman, Kyle A. and Pacifici, Camilla and Pascual, Sergio and Pascual-Granado, J. and Patil, Rohit R. and Perren, Gabriel I. and Pickering, Timothy E. and Rastogi, Tanuj and Roulston, Benjamin R. and Ryan, Daniel F. and Rykoff, Eli S. and Sabater, Jose and Sakurikar, Parikshit and Salgado, Jesús and Sanghi, Aniket and Saunders, Nicholas and Savchenko, Volodymyr and Schwardt, Ludwig and Seifert-Eckert, Michael and Shih, Albert Y. and Jain, Anany Shrey and Shukla, Gyanendra and Sick, Jonathan and Simpson, Chris and Singanamalla, Sudheesh and Singer, Leo P. and Singhal, Jaladh and Sinha, Manodeep and Sipőcz, Brigitta M. and Spitler, Lee R. and Stansby, David and Streicher, Ole and Šumak, Jani and Swinbank, John D. and Taranu, Dan S. and Tewary, Nikita and Tremblay, Grant R. and Val-Borro, Miguel de and Kooten, Samuel J. Van and Vasović, Zlatan and Verma, Shresth and Cardoso, José Vinícius de Miranda and Williams, Peter K. G. and Wilson, Tom J. and Winkel, Benjamin and Wood-Vasey, W. M. and Xue, Rui and Yoachim, Peter and Zhang, Chen and Zonca, Andrea and Contributors, Astropy Project},
	month = aug,
	year = {2022},
	pages = {167},
}

@article{connor_gas-rich_2025,
	title = {A gas-rich cosmic web revealed by the partitioning of the missing baryons},
	volume = {9},
	issn = {2397-3366},
	url = {https://ui.adsabs.harvard.edu/abs/2025NatAs...9.1226C},
	doi = {10.1038/s41550-025-02566-y},
	urldate = {2026-04-22},
	journal = {Nature Astronomy},
	author = {Connor, Liam and Ravi, Vikram and Sharma, Kritti and Ocker, Stella Koch and Faber, Jakob and Hallinan, Gregg and Harnach, Charlie and Hellbourg, Greg and Hobbs, Rick and Hodge, David and Hodges, Mark and Kosogorov, Nikita and Lamb, James and Law, Casey and Rasmussen, Paul and Sherman, Myles and Somalwar, Jean and Weinreb, Sander and Woody, David and Konietzka, Ralf M.},
	month = aug,
	year = {2025},
	note = {ADS Bibcode: 2025NatAs...9.1226C},
	pages = {1226--1239},
}

@article{crawford_extended_2005,
	title = {The extended {Hα}-emitting filaments surrounding {NGC} 4696, the central galaxy of the {Centaurus} cluster},
	volume = {363},
	doi = {10.1111/j.1365-2966.2005.09463.x},
	journal = {{\textbackslash}mnras},
	author = {Crawford, C. S. and Hatch, N. A. and Fabian, A. C. and Sanders, J. S.},
	month = oct,
	year = {2005},
	note = {\_eprint: arXiv:astro-ph/0507627},
	pages = {216--222},
}

@article{crutcher_magnetic_2010,
	title = {{MAGNETIC} {FIELDS} {IN} {INTERS}℡{LAR} {CLOUDS} {FROM} {ZEEMAN} {OBSERVATIONS}: {INFERENCE} {OF} {TOTAL} {FIELD} {STRENGTHS} {BY} {BAYESIAN} {ANALYSIS}},
	volume = {725},
	issn = {0004-637X},
	shorttitle = {{MAGNETIC} {FIELDS} {IN} {INTERS}℡{LAR} {CLOUDS} {FROM} {ZEEMAN} {OBSERVATIONS}},
	url = {https://doi.org/10.1088/0004-637X/725/1/466},
	doi = {10.1088/0004-637X/725/1/466},
	language = {en},
	number = {1},
	urldate = {2026-07-22},
	journal = {The Astrophysical Journal},
	publisher = {The American Astronomical Society},
	author = {Crutcher, Richard M. and Wandelt, Benjamin and Heiles, Carl and Falgarone, Edith and Troland, Thomas H.},
	month = nov,
	year = {2010},
	pages = {466},
}

@article{dan_resolving_2026,
	title = {Resolving the {Multiphase} {Outflow}, {Shock} {Signatures}, and {PAHs} in the {AGN}-starburst {Composite} {ULIRG} {F10565}+2448 with {JWST} {MIRI}/{MRS}},
	volume = {1004},
	issn = {0004-637X},
	url = {https://doi.org/10.3847/1538-4357/ae690e},
	doi = {10.3847/1538-4357/ae690e},
	language = {en},
	number = {1},
	urldate = {2026-07-13},
	journal = {The Astrophysical Journal},
	publisher = {The American Astronomical Society},
	author = {Dan, Kylie Yui and Seebeck, Jerome and Veilleux, Sylvain and Rupke, David and Gonzalez-Alfonso, Eduardo and Garcia-Bernete, Ismael and Liu, Weizhe and Lutz, Dieter and Melendez, Marcio and Pereira Santaella, Miguel and Sturm, Eckhard and Tombesi, Francesco},
	month = jun,
	year = {2026},
	pages = {84},
}

@article{donahue_hubble_2000,
	title = {Hubble {SpaceTelescope} {Observations} of {Vibrationally} {Excited} {MolecularHydrogen} in {Cluster} {Cooling} {FlowNebulae}*},
	volume = {545},
	issn = {0004-637X},
	url = {https://iopscience.iop.org/article/10.1086/317836/meta},
	doi = {10.1086/317836},
	language = {en},
	number = {2},
	urldate = {2024-08-16},
	journal = {The Astrophysical Journal},
	publisher = {IOP Publishing},
	author = {Donahue, Megan and Mack, Jennifer and Voit, G. Mark and Sparks, William and Elston, Richard and Maloney, Philip R.},
	month = dec,
	year = {2000},
	pages = {670},
}

@article{donahue_infrared_2007,
	title = {Infrared {Emission} from the {Nearby} {Cool} {Core} {Cluster} {Abell} 2597},
	volume = {670},
	issn = {0004-637X, 1538-4357},
	url = {https://iopscience.iop.org/article/10.1086/522575},
	doi = {10.1086/522575},
	language = {en},
	number = {1},
	urldate = {2024-02-05},
	journal = {The Astrophysical Journal},
	author = {Donahue, Megan and Jordan, Andres and Baum, Stefi A. and Cote, Patrick and Ferrarese, Laura and Goudfrooij, Paul and Macchetto, Duccio and Malhotra, Sangeeta and O’Dea, Christopher P. and Pringle, James E. and Rhoads, James E. and Sparks, William B. and Voit, G. Mark},
	month = nov,
	year = {2007},
	pages = {231--236},
}

@article{donahue_pahs_2011,
	title = {Pahs, {Ionized} {Gas}, and {Molecular} {Hydrogen} in {Brightest} {Cluster} {Galaxies} of {Cool} {Core} {Clusters} of {Galaxies}},
	journal = {ArXiv e-prints},
	author = {Donahue, M. and de Messières, G. E. and O'Connell, R. W. and Voit, G. M. and Hoffer, A. and McNamara, B. R. and Nulsen, P. E. J.},
	month = mar,
	year = {2011},
	note = {\_eprint: 1103.1410},
}

@article{draine_magnetohydrodynamic_1983,
	title = {Magnetohydrodynamic shock waves in molecular clouds.},
	volume = {264},
	issn = {0004-637X},
	url = {https://ui.adsabs.harvard.edu/abs/1983ApJ...264..485D},
	doi = {10.1086/160617},
	urldate = {2026-07-24},
	journal = {The Astrophysical Journal},
	publisher = {IOP},
	author = {Draine, B. T. and Roberge, W. G. and Dalgarno, A.},
	month = jan,
	year = {1983},
	note = {ADS Bibcode: 1983ApJ...264..485D},
	pages = {485--507},
}

@article{draine_theory_1993,
	title = {Theory of interstellar shocks.},
	volume = {31},
	issn = {0066-4146},
	url = {https://ui.adsabs.harvard.edu/abs/1993ARA&A..31..373D},
	doi = {10.1146/annurev.aa.31.090193.002105},
	urldate = {2026-05-20},
	journal = {Annual Review of Astronomy and Astrophysics},
	author = {Draine, Bruce T. and McKee, Christopher F.},
	month = jan,
	year = {1993},
	note = {ADS Bibcode: 1993ARA\&A..31..373D},
	pages = {373--432},
}

@article{fabian_cooling_1994,
	title = {Cooling {Flows} in {Clusters} of {Galaxies}},
	volume = {32},
	issn = {0066-4146},
	url = {https://www.annualreviews.org/doi/citedby/10.1146/annurev.aa.32.090194.001425},
	doi = {10.1146/annurev.aa.32.090194.001425},
	number = {1},
	urldate = {2022-03-15},
	journal = {Annual Review of Astronomy and Astrophysics},
	publisher = {Annual Reviews},
	author = {Fabian, A. C.},
	month = sep,
	year = {1994},
	pages = {277--318},
}

@article{fabian_hidden_2024,
	title = {Hidden cooling flows - {IV}. {More} details on {Centaurus} and the efficiency of {AGN} feedback in clusters},
	volume = {535},
	issn = {0035-8711},
	url = {https://ui.adsabs.harvard.edu/abs/2024MNRAS.535.2173F},
	doi = {10.1093/mnras/stae2414},
	urldate = {2026-10-16},
	journal = {Monthly Notices of the Royal Astronomical Society},
	publisher = {OUP},
	author = {Fabian, A. C. and Ferland, G. J. and Sanders, J. S. and Russell, H. R. and McNamara, B. R. and Pinto, C. and Hlavacek-Larrondo, J. and Walker, S. A. and Ivey, L. R. and McDonald, M.},
	month = dec,
	year = {2024},
	note = {ADS Bibcode: 2024MNRAS.535.2173F},
	pages = {2173--2188},
}

@article{fabian_observational_2012,
	title = {Observational {Evidence} of {Active} {Galactic} {Nuclei} {Feedback}},
	volume = {50},
	issn = {0066-4146},
	url = {https://ui.adsabs.harvard.edu/abs/2012ARA&A..50..455F/abstract},
	doi = {10.1146/annurev-astro-081811-125521},
	language = {en},
	urldate = {2022-09-27},
	journal = {Annual Review of Astronomy and Astrophysics},
	author = {Fabian, A. C.},
	month = sep,
	year = {2012},
	pages = {455--489},
}

@article{fournier_properties_2024,
	title = {The properties of magnetised cold filaments in a cool-core galaxy cluster},
	volume = {691},
	copyright = {© The Authors 2024},
	issn = {0004-6361, 1432-0746},
	url = {https://www.aanda.org/articles/aa/abs/2024/11/aa51031-24/aa51031-24.html},
	doi = {10.1051/0004-6361/202451031},
	language = {en},
	urldate = {2026-07-25},
	journal = {Astronomy \& Astrophysics},
	publisher = {EDP Sciences},
	author = {Fournier, M. and Grete, P. and Brüggen, M. and Glines, F. W. and O’Shea, B. W.},
	month = nov,
	year = {2024},
	pages = {A239},
}

@article{gaspari_shaken_2018,
	title = {Shaken {Snow} {Globes}: {Kinematic} {Tracers} of the {Multiphase} {Condensation} {Cascade} in {Massive} {Galaxies}, {Groups}, and {Clusters}},
	volume = {854},
	issn = {0004-637X},
	shorttitle = {Shaken {Snow} {Globes}},
	url = {https://doi.org/10.3847/1538-4357/aaaa1b},
	doi = {10.3847/1538-4357/aaaa1b},
	language = {en},
	number = {2},
	urldate = {2022-08-15},
	journal = {The Astrophysical Journal},
	publisher = {American Astronomical Society},
	author = {Gaspari, M. and McDonald, M. and Hamer, S. L. and Brighenti, F. and Temi, P. and Gendron-Marsolais, M. and Hlavacek-Larrondo, J. and Edge, A. C. and Werner, N. and Tozzi, P. and Sun, M. and Stone, J. M. and Tremblay, G. R. and Hogan, M. T. and Eckert, D. and Ettori, S. and Yu, H. and Biffi, V. and Planelles, S.},
	month = feb,
	year = {2018},
	pages = {167},
}

@article{ghodsi_warm_2025,
    author = {Ghodsi, L. and Kuhn, L. and Man, A. W. S. and Andreani, P. and Breuck, C. De and Togi, A. and Dasyra, K. and Lehnert, M. and García-Bernete, I. and Donevski, D. and Bisbas, T. G. and Miyamoto, Y.},
    title = {Warm and Cold Molecular Gas in the Cluster Center of {MACS} 1931$-$26 with {JWST} and {ALMA}},
    journal = {The Astrophysical Journal},
    year = {2026},
    volume = {996},
    pages = {86},
    doi = {10.3847/1538-4357/ae1f1a},
}

@article{ginsburg_pyspeckit_2011,
	title = {{PySpecKit}: {Python} {Spectroscopic} {Toolkit}},
	shorttitle = {{PySpecKit}},
	url = {https://ui.adsabs.harvard.edu/abs/2011ascl.soft09001G},
	urldate = {2022-08-23},
	journal = {Astrophysics Source Code Library},
	author = {Ginsburg, Adam and Mirocha, Jordan},
	month = sep,
	year = {2011},
	note = {ADS Bibcode: 2011ascl.soft09001G},
	pages = {ascl:1109.001},
}

@article{gordon_one_2023,
	title = {One {Relation} for {All} {Wavelengths}: {The} {Far}-ultraviolet to {Mid}-infrared {Milky} {Way} {Spectroscopic} {R}({V})-dependent {Dust} {Extinction} {Relationship}},
	volume = {950},
	issn = {0004-637X},
	shorttitle = {One {Relation} for {All} {Wavelengths}},
	url = {https://ui.adsabs.harvard.edu/abs/2023ApJ...950...86G},
	doi = {10.3847/1538-4357/accb59},
	urldate = {2026-05-06},
	journal = {The Astrophysical Journal},
	publisher = {IOP},
	author = {Gordon, Karl D. and Clayton, Geoffrey C. and Decleir, Marjorie and Fitzpatrick, E. L. and Massa, Derck and Misselt, Karl A. and Tollerud, Erik J.},
	month = jun,
	year = {2023},
	note = {ADS Bibcode: 2023ApJ...950...86G},
	pages = {86},
}

@misc{gray_13co_2026,
	title = {A \$\{\}{\textasciicircum}\{13\}\${CO} {Detection} in a {Massive} {Molecular} {Gas} {Flow} in {Abell} 1795's {Central} {Galaxy}},
	url = {http://arxiv.org/abs/2610.21532},
	doi = {10.48550/arXiv.2610.21532},
	urldate = {2026-10-24},
	publisher = {arXiv},
	author = {Gray, J. A. and Russell, H. R. and Combes, F. and Almaini, O. and Nulsen, P. E. J. and Fabian, A. C. and McNamara, B. R. and Rose, T. and Salomé, P.},
	month = oct,
	year = {2026},
	note = {arXiv:2610.21532 [astro-ph.GA]},
}

@article{guillard_strong_2012,
	title = {{STRONG} {MOLECULAR} {HYDROGEN} {EMISSION} {AND} {KINEMATICS} {OF} {THE} {MULTIPHASE} {GAS} {IN} {RADIO} {GALAXIES} {WITH} {FAST} {JET}-{DRIVEN} {OUTFLOWS}},
	volume = {747},
	issn = {0004-637X},
	url = {https://dx.doi.org/10.1088/0004-637X/747/2/95},
	doi = {10.1088/0004-637X/747/2/95},
	language = {en},
	number = {2},
	urldate = {2024-07-15},
	journal = {The Astrophysical Journal},
	publisher = {The American Astronomical Society},
	author = {Guillard, P. and Ogle, P. M. and Emonts, B. H. C. and Appleton, P. N. and Morganti, R. and Tadhunter, C. and Oosterloo, T. and Evans, D. A. and Evans, A. S.},
	month = feb,
	year = {2012},
	pages = {95},
}

@article{heckman_dynamical_1989,
	title = {Dynamical, {Physical}, and {Chemical} {Properties} of {Emission}-{Line} {Nebulae} in {Cooling} {Flows}},
	volume = {338},
	issn = {0004-637X},
	url = {https://ui.adsabs.harvard.edu/abs/1989ApJ...338...48H},
	doi = {10.1086/167181},
	urldate = {2026-05-20},
	journal = {The Astrophysical Journal},
	publisher = {IOP},
	author = {Heckman, Timothy M. and Baum, Stefi A. and van Breugel, W. J. M. and McCarthy, Patrick},
	month = mar,
	year = {1989},
	note = {ADS Bibcode: 1989ApJ...338...48H},
	pages = {48},
}

@article{hlavacek_larrondo_centaurus_2026,
    author = {Hlavacek-Larrondo, Julie and Choi, Hyunseop and Guo, Minghao and Marquis, Mathieu and Pereira, Olivia and others},
    title = {{JWST} Reveals How Black Holes Are Fed: Kiloparsec-scale Multiphase Filaments Feed Subkiloparsec Circumnuclear Disks},
    journal = {The Astrophysical Journal Letters},
    year = {2026},
    volume = {1006},
    pages = {L9},
    doi = {10.3847/2041-8213/ae81ae},
}

@article{ho_mid-infrared_2007,
	title = {The {Mid}-{Infrared} {Fine}-{Structure} {Lines} of {Neon} as an {Indicator} of {Star} {Formation} {Rate} in {Galaxies}},
	volume = {658},
	issn = {0004-637X},
	url = {https://iopscience.iop.org/article/10.1086/511260},
	doi = {10.1086/511260},
	language = {en},
	number = {1},
	urldate = {2026-03-26},
	journal = {The Astrophysical Journal},
	publisher = {IOP Publishing},
	author = {Ho, Luis C. and Keto, Eric},
	month = mar,
	year = {2007},
	pages = {314},
}

@article{holtzman_star_1996,
	title = {Star {Clusters} in {Interacting} and {Cooling} {Flow} {Galaxies}},
	volume = {112},
	doi = {10.1086/118025},
	journal = {{\textbackslash}aj},
	author = {Holtzman, J. A. and Watson, A. M. and Mould, J. R. and Gallagher, III, J. S. and Ballester, G. E. and Burrows, C. J. and Clarke, J. T. and Crisp, D. and Evans, R. W. and Griffiths, R. E. and Hester, J. J. and Hoessel, J. G. and Scowen, P. A. and Stapelfeldt, K. R. and Trauger, J. T. and Westphal, J. A.},
	month = aug,
	year = {1996},
	pages = {416--+},
}

@article{hummer_recombination-line_1987,
	title = {Recombination-line intensities for hydrogenic ions – {I}. {Case} {B} calculations for {H} {I} and {He} {II}},
	volume = {224},
	issn = {0035-8711},
	url = {https://doi.org/10.1093/mnras/224.3.801},
	doi = {10.1093/mnras/224.3.801},
	number = {3},
	urldate = {2026-07-16},
	journal = {Monthly Notices of the Royal Astronomical Society},
	author = {Hummer, D. G. and Storey, P. J.},
	month = feb,
	year = {1987},
	pages = {801--820},
}

@article{husser_new_2013,
	title = {A new extensive library of {PHOENIX} stellar atmospheres and synthetic spectra},
	volume = {553},
	issn = {0004-6361},
	url = {https://ui.adsabs.harvard.edu/abs/2013A&A...553A...6H},
	doi = {10.1051/0004-6361/201219058},
	urldate = {2026-08-05},
	journal = {Astronomy and Astrophysics},
	publisher = {EDP},
	author = {Husser, T.-O. and Wende-von Berg, S. and Dreizler, S. and Homeier, D. and Reiners, A. and Barman, T. and Hauschildt, P. H.},
	month = may,
	year = {2013},
	note = {ADS Bibcode: 2013A\&A...553A...6H},
	pages = {A6},
}

@article{inami_mid-infrared_2013,
	title = {{MID}-{INFRARED} {ATOMIC} {FINE}-{STRUCTURE} {EMISSION}-{LINE} {SPECTRA} {OF} {LUMINOUS} {INFRARED} {GALAXIES}: {SPITZER}/{IRS} {SPECTRA} {OF} {THE} {GOALS} {SAMPLE}},
	volume = {777},
	issn = {0004-637X},
	shorttitle = {{MID}-{INFRARED} {ATOMIC} {FINE}-{STRUCTURE} {EMISSION}-{LINE} {SPECTRA} {OF} {LUMINOUS} {INFRARED} {GALAXIES}},
	url = {https://doi.org/10.1088/0004-637X/777/2/156},
	doi = {10.1088/0004-637X/777/2/156},
	language = {en},
	number = {2},
	urldate = {2026-08-10},
	journal = {The Astrophysical Journal},
	publisher = {The American Astronomical Society},
	author = {Inami, H. and Armus, L. and Charmandaris, V. and Groves, B. and Kewley, L. and Petric, A. and Stierwalt, S. and Díaz-Santos, T. and Surace, J. and Rich, J. and Haan, S. and Howell, J. and Evans, A. S. and Mazzarella, J. and Marshall, J. and Appleton, P. and Lord, S. and Spoon, H. and Frayer, D. and Matsuhara, H. and Veilleux, S.},
	month = oct,
	year = {2013},
	pages = {156},
}

@article{jaffe_hii_2005,
	title = {{HII} and {H2} in the envelopes of cooling flow central galaxies},
	volume = {360},
	issn = {0035-8711},
	url = {https://ui.adsabs.harvard.edu/abs/2005MNRAS.360..748J},
	doi = {10.1111/j.1365-2966.2005.09073.x},
	urldate = {2026-03-12},
	journal = {Monthly Notices of the Royal Astronomical Society},
	publisher = {OUP},
	author = {Jaffe, W. and Bremer, M. N. and Baker, K.},
	month = jun,
	year = {2005},
	note = {ADS Bibcode: 2005MNRAS.360..748J},
	pages = {748--762},
}

@article{jaffe_molecular_1997,
	title = {Molecular hydrogen emission in cooling flows},
	volume = {284},
	issn = {0035-8711},
	url = {https://doi.org/10.1093/mnras/284.1.L1},
	doi = {10.1093/mnras/284.1.L1},
	number = {1},
	urldate = {2026-05-20},
	journal = {Monthly Notices of the Royal Astronomical Society},
	author = {Jaffe, W. and Bremer, M. N.},
	month = jan,
	year = {1997},
	pages = {L1--L5},
}

@article{kennicutt_sings_2003,
	title = {{SINGS}: {The} {SIRTF} {Nearby} {Galaxies} {Survey}},
	volume = {115},
	issn = {1538-3873},
	shorttitle = {{SINGS}},
	url = {https://iopscience.iop.org/article/10.1086/376941},
	doi = {10.1086/376941},
	language = {en},
	number = {810},
	urldate = {2026-08-31},
	journal = {Publications of the Astronomical Society of the Pacific},
	publisher = {IOP Publishing},
	author = {Kennicutt, Robert C. and Armus, Lee and Bendo, George and Calzetti, Daniela and Dale, Daniel A. and Draine, Bruce T. and Engelbracht, Charles W. and Gordon, Karl D. and Grauer, Albert D. and Helou, George and Hollenbach, David J. and Jarrett, Thomas H. and Kewley, Lisa J. and Leitherer, Claus and Li, Aigen and Malhotra, Sangeeta and Regan, Michael W. and Rieke, George H. and Rieke, Marcia J. and Roussel, Hélène and Smith, John-David T. and Thornley, Michele D. and Walter, Fabian},
	month = aug,
	year = {2003},
	pages = {928},
}

@article{koekemoer_extended_1999,
	title = {The {Extended} {Blue} {Continuum} and {Line} {Emission} around the {Central} {Radio} {Galaxy} in {Abell} 2597},
	volume = {525},
	doi = {10.1086/307911},
	journal = {{\textbackslash}apj},
	author = {Koekemoer, A. M. and O'Dea, C. P. and Sarazin, C. L. and McNamara, B. R. and Donahue, M. and Voit, G. M. and Baum, S. A. and Gallimore, J. F.},
	month = nov,
	year = {1999},
	note = {\_eprint: arXiv:astro-ph/9906335},
	pages = {621--637},
}

@article{krabbe_near_2000,
	title = {Near infrared imaging spectroscopy of {NGC} 1275},
	url = {https://ui.adsabs.harvard.edu/abs/2000A&A...354..439K},
	urldate = {2026-08-10},
	author = {Krabbe, A. and Sams, III, B. J. and Genzel, R. and Thatte, N. and Prada, F.},
	year = {2000},
	note = {ADS Bibcode: 2000A\&A...354..439K},
 journal = {Astronomy and Astrophysics},
 volume = {354},
 pages = {439--448},
}

@article{kristensen_shock_2023,
	title = {Shock excitation of {H2} in the {James} {Webb} {Space} {Telescope} era},
	volume = {675},
	copyright = {© The Authors 2023},
	issn = {0004-6361, 1432-0746},
	url = {https://www.aanda.org/articles/aa/abs/2023/07/aa46254-23/aa46254-23.html},
	doi = {10.1051/0004-6361/202346254},
	language = {en},
	urldate = {2026-04-16},
	journal = {Astronomy \& Astrophysics},
	publisher = {EDP Sciences},
	author = {Kristensen, L. E. and Godard, B. and Guillard, P. and Gusdorf, A. and Forêts, G. Pineau des},
	month = jul,
	year = {2023},
	pages = {A86},
}

@article{leftley_jwstnirspec_2024,
	title = {{JWST}/{NIRSpec} and {MIRI} observations of an expanding, jet-driven bubble of warm {H2} in the radio galaxy {3C} 326 {N}},
	volume = {689},
	copyright = {© The Authors 2024},
	issn = {0004-6361, 1432-0746},
	url = {https://www.aanda.org/articles/aa/abs/2024/09/aa49848-24/aa49848-24.html},
	doi = {10.1051/0004-6361/202449848},
	language = {en},
	urldate = {2026-03-13},
	journal = {Astronomy \& Astrophysics},
	publisher = {EDP Sciences},
	author = {Leftley, J. H. and Nesvadba, N. P. H. and Bicknell, G. V. and Janssen, R. M. J. and Mukherjee, D. and Petrov, R. and Shende, M. B. and Zovaro, H. R. M.},
	month = sep,
	year = {2024},
	pages = {A314},
}

@article{lique_revisited_2015,
	title = {Revisited study of the ro-vibrational excitation of {H2} by {H}: towards a revision of the cooling of astrophysical media},
	volume = {453},
	issn = {0035-8711},
	shorttitle = {Revisited study of the ro-vibrational excitation of {H2} by {H}},
	url = {https://doi.org/10.1093/mnras/stv1683},
	doi = {10.1093/mnras/stv1683},
	number = {1},
	urldate = {2026-08-25},
	journal = {Monthly Notices of the Royal Astronomical Society},
	author = {Lique, François},
	month = oct,
	year = {2015},
	pages = {810--818},
}

@inproceedings{mcmullin_casa_2007,
	series = {Astronomical {Society} of the {Pacific} {Conference} {Series}},
	title = {{CASA} {Architecture} and {Applications}},
	volume = {376},
	booktitle = {Astronomical {Data} {Analysis} {Software} and {Systems} {XVI}},
	author = {McMullin, J. P. and Waters, B. and Schiebel, D. and Young, W. and Golap, K.},
	editor = {Shaw, R. A. and Hill, F. and Bell, D. J.},
	month = oct,
	year = {2007},
	pages = {127},
}

@article{mcnamara_alignment_1999,
	title = {An {Alignment} {Effect} in {FR} {I} {Radio} {Galaxies}: {U}-{Band} {Polarimetry} of the {Abell} 2597 {Cluster} {Central} {Galaxy}},
	volume = {518},
	doi = {10.1086/307262},
	journal = {{\textbackslash}apj},
	author = {McNamara, B. R. and Jannuzi, B. T. and Sarazin, C. L. and Elston, R. and Wise, M.},
	month = jun,
	year = {1999},
	note = {\_eprint: arXiv:astro-ph/9810465},
	pages = {167--176},
}

@article{mcnamara_blue_1993,
	title = {Blue lobe galaxies in the cooling flow clusters {Abell} 1795 and {Abell} 2597},
	volume = {105},
	doi = {10.1086/116440},
	journal = {{\textbackslash}aj},
	author = {McNamara, B. R. and O'Connell, R. W.},
	month = feb,
	year = {1993},
	pages = {417--426},
}

@article{mcnamara_heating_2007,
	title = {Heating {Hot} {Atmospheres} with {Active} {Galactic} {Nuclei}},
	volume = {45},
	url = {https://doi.org/10.1146/annurev.astro.45.051806.110625},
	doi = {10.1146/annurev.astro.45.051806.110625},
	number = {1},
	urldate = {2023-02-10},
	journal = {Annual Review of Astronomy and Astrophysics},
	author = {McNamara, B.R. and Nulsen, P.E.J.},
	year = {2007},
	note = {\_eprint: https://doi.org/10.1146/annurev.astro.45.051806.110625},
	pages = {117--175},
}

@article{mittal_constraining_2015,
	title = {Constraining star formation rates in cool-core brightest cluster galaxies},
	volume = {450},
	issn = {0035-8711},
	url = {https://doi.org/10.1093/mnras/stv754},
	doi = {10.1093/mnras/stv754},
	number = {3},
	urldate = {2023-12-28},
	journal = {Monthly Notices of the Royal Astronomical Society},
	author = {Mittal, Rupal and Whelan, John T. and Combes, Françoise},
	month = jul,
	year = {2015},
	pages = {2564--2592},
}

@article{murphy_calibrating_2011,
	title = {{CALIBRATING} {EXTINCTION}-{FREE} {STAR} {FORMATION} {RATE} {DIAGNOSTICS} {WITH} 33 {GHz} {FREE}–{FREE} {EMISSION} {IN} {NGC} 6946},
	volume = {737},
	issn = {0004-637X},
	url = {https://doi.org/10.1088/0004-637X/737/2/67},
	doi = {10.1088/0004-637X/737/2/67},
	language = {en},
	number = {2},
	urldate = {2026-07-16},
	journal = {The Astrophysical Journal},
	publisher = {The American Astronomical Society},
	author = {Murphy, E. J. and Condon, J. J. and Schinnerer, E. and Kennicutt, R. C. and Calzetti, D. and Armus, L. and Helou, G. and Turner, J. L. and Aniano, G. and Beirão, P. and Bolatto, A. D. and Brandl, B. R. and Croxall, K. V. and Dale, D. A. and Meyer, J. L. Donovan and Draine, B. T. and Engelbracht, C. and Hunt, L. K. and Hao, C.-N. and Koda, J. and Roussel, H. and Skibba, R. and Smith, J.-D. T.},
	month = aug,
	year = {2011},
	pages = {67},
}

@article{odea_hubble_2004,
	title = {Hubble {Space} {Telescope} {STIS} {Far}-{Ultraviolet} {Observations} of the {Central} {Nebulae} in the {Cooling}-{Core} {Clusters} {A1795} and {A2597}},
	volume = {612},
	issn = {0004-637X},
	url = {https://ui.adsabs.harvard.edu/abs/2004ApJ...612..131O},
	doi = {10.1086/422402},
	urldate = {2026-08-11},
	journal = {The Astrophysical Journal},
	publisher = {IOP},
	author = {O'Dea, Christopher P. and Baum, Stefi A. and Mack, Jennifer and Koekemoer, Anton M. and Laor, Ari},
	month = sep,
	year = {2004},
	note = {ADS Bibcode: 2004ApJ...612..131O},
	pages = {131--151},
}

@article{ogle_jet-powered_2010,
	title = {{JET}-{POWERED} {MOLECULAR} {HYDROGEN} {EMISSION} {FROM} {RADIO} {GALAXIES}},
	volume = {724},
	issn = {0004-637X},
	url = {https://dx.doi.org/10.1088/0004-637X/724/2/1193},
	doi = {10.1088/0004-637X/724/2/1193},
	language = {en},
	number = {2},
	urldate = {2024-01-05},
	journal = {The Astrophysical Journal},
	publisher = {The American Astronomical Society},
	author = {Ogle, Patrick and Boulanger, Francois and Guillard, Pierre and Evans, Daniel A. and Antonucci, Robert and Appleton, P. N. and Nesvadba, Nicole and Leipski, Christian},
	month = nov,
	year = {2010},
	pages = {1193},
}

@article{ogle_radio_2024,
	title = {Radio {Jet} {Feedback} on the {Inner} {Disk} of {Virgo} {Spiral} {Galaxy} {Messier} 58},
	language = {en},
	journal = {The Astrophysical Journal},
	author = {Ogle, Patrick M and López, Iván E and Reynaldi, Victoria and Togi, Aditya and Rich, R Michael and Román, Javier and Caceres, Osmin and Donnelly, Grant and Smith, J D T and Appleton, Philip N and Lanz, Lauranne},
	year = {2024},
}

@article{olivares_ubiquitous_2019,
	title = {Ubiquitous cold and massive filaments in cool core clusters},
	volume = {631},
	issn = {0004-6361, 1432-0746},
	url = {https://www.aanda.org/10.1051/0004-6361/201935350},
	doi = {10.1051/0004-6361/201935350},
	language = {en},
	urldate = {2022-04-10},
	journal = {Astronomy \& Astrophysics},
	author = {Olivares, V. and Salome, P. and Combes, F. and Hamer, S. and Guillard, P. and Lehnert, M. D. and Polles, F. L. and Beckmann, R. S. and Dubois, Y. and Donahue, M. and Edge, A. and Fabian, A. C. and McNamara, B. and Rose, T. and Russell, H. R. and Tremblay, G. and Vantyghem, A. and Canning, R. E. A. and Ferland, G. and Godard, B. and Peirani, S. and Pineau des Forets, G.},
	month = nov,
	year = {2019},
	pages = {A22},
}

@article{omoruyi_deep_2026,
    author = {Omoruyi, Osase and Tremblay, Grant and Baum, Stefi A. and Clarke, Tracy E. and Dabhade, Pratik and Fabian, Andrew and Gaspari, Massimo and Gulati, Sanna and Kharb, Preeti and Markevitch, Maxim and Nulsen, Paul and O'Dea, Christopher P. and Randall, Scott and Raychaudhury, Somak and Vaddi, Sravani and Vikhlinin, Alexey and Zuhone, John},
    title = {A Deep {Chandra} View of {A2597}: Bubbles, Shocks, Cold Fueling, and a Plasma Depletion Layer},
    journal = {ApJ},
    volume = {997},
    number = {1},
    pages = {114},
    year = {2026},
    month = jan,
    doi = {10.3847/1538-4357/ae2006},
    url = {https://doi.org/10.3847/1538-4357/ae2006}
}

@article{oonk_distribution_2010,
	title = {The distribution and condition of the warm molecular gas in {Abell} 2597 and {Sersic} 159-03},
	volume = {405},
	issn = {0035-8711},
	url = {https://doi.org/10.1111/j.1365-2966.2010.16535.x},
	doi = {10.1111/j.1365-2966.2010.16535.x},
	number = {2},
	urldate = {2023-01-14},
	journal = {Monthly Notices of the Royal Astronomical Society},
	author = {Oonk, J. B. R. and Jaffe, W. and Bremer, M. N. and van Weeren, R. J.},
	month = jun,
	year = {2010},
	pages = {898--932},
}

@article{oonk_far-ultraviolet_2011,
	title = {Far-ultraviolet emission in the {A2597} and {A2204} brightest cluster galaxies},
	volume = {414},
	issn = {0035-8711},
	url = {https://doi.org/10.1111/j.1365-2966.2011.18551.x},
	doi = {10.1111/j.1365-2966.2011.18551.x},
	number = {3},
	urldate = {2023-01-31},
	journal = {Monthly Notices of the Royal Astronomical Society},
	author = {Oonk, J. B. R. and Hatch, N. A. and Jaffe, W. and Bremer, M. N. and van Weeren, R. J.},
	month = jul,
	year = {2011},
	pages = {2309--2336},
}

@book{osterbrock_astrophysics_2006,
	title = {Astrophysics of gaseous nebulae and active galactic nuclei},
	publisher = {Astrophysics of gaseous nebulae and active galactic nuclei, 2nd. ed. by D.E. Osterbrock and G.J. Ferland. Sausalito, CA: University Science Books, 2006},
	author = {Osterbrock, D. E. and Ferland, G. J.},
	year = {2006},
}

@article{patapis_geometric_2024,
	title = {Geometric distortion and astrometric calibration of the {JWST} {MIRI} {Medium} {Resolution} {Spectrometer}},
	volume = {682},
	copyright = {© The Authors 2024},
	issn = {0004-6361, 1432-0746},
	url = {https://www.aanda.org/articles/aa/abs/2024/02/aa47339-23/aa47339-23.html},
	doi = {10.1051/0004-6361/202347339},
	language = {en},
	urldate = {2026-08-23},
	journal = {Astronomy \& Astrophysics},
	publisher = {EDP Sciences},
	author = {Patapis, Polychronis and Argyriou, Ioannis and Law, David R. and Glauser, Adrian M. and Glasse, Alistair and Labiano, Alvaro and Álvarez-Márquez, Javier and Kavanagh, Patrick J. and Gasman, Danny and Mueller, Michael and Larson, Kirsten and Vandenbussche, Bart and Lee, David and Klaassen, Pamela and Guillard, Pierre and Wright, Gillian S.},
	month = feb,
	year = {2024},
	pages = {A53},
}

@article{perez_ipython_2007,
	title = {{IPython}: {A} {System} for {Interactive} {Scientific} {Computing}},
	volume = {9},
	issn = {1521-9615},
	shorttitle = {{IPython}},
	url = {https://www.computer.org/csdl/magazine/cs/2007/03/c3021/13rRUynZ5rK},
	doi = {10.1109/MCSE.2007.53},
	language = {English},
	number = {03},
	urldate = {2022-08-23},
	journal = {Computing in Science \& Engineering},
	publisher = {IEEE Computer Society},
	author = {Pérez, Fernando and Granger, Brian E.},
	month = may,
	year = {2007},
	pages = {21--29},
}

@article{pollack_vla_2005,
	title = {{VLA} polarimetry observations of {PKS} 2322–123: estimating magnetic fields in the {Abell} 2597 cluster},
	volume = {359},
	issn = {0035-8711},
	shorttitle = {{VLA} polarimetry observations of {PKS} 2322–123},
	url = {https://doi.org/10.1111/j.1365-2966.2005.08984.x},
	doi = {10.1111/j.1365-2966.2005.08984.x},
	number = {4},
	urldate = {2026-05-21},
	journal = {Monthly Notices of the Royal Astronomical Society},
	author = {Pollack, L. K. and Taylor, G. B. and Allen, S. W.},
	month = jun,
	year = {2005},
	pages = {1229--1236},
}

@article{pound_photodissociation_2022,
	title = {The {PhotoDissociation} {Region} {Toolbox}: {Software} and {Models} for {Astrophysical} {Analysis}},
	volume = {165},
	issn = {1538-3881},
	shorttitle = {The {PhotoDissociation} {Region} {Toolbox}},
	url = {https://dx.doi.org/10.3847/1538-3881/ac9b1f},
	doi = {10.3847/1538-3881/ac9b1f},
	language = {en},
	number = {1},
	urldate = {2024-07-15},
	journal = {The Astronomical Journal},
	publisher = {The American Astronomical Society},
	author = {Pound, Marc W. and Wolfire, Mark G.},
	month = dec,
	year = {2022},
	pages = {25},
}

@article{rafferty_feedback-regulated_2006,
	title = {The {Feedback}-regulated {Growth} of {Black} {Holes} and {Bulges} through {Gas} {Accretion} and {Starbursts} in {Cluster} {Central} {Dominant} {Galaxies}},
	volume = {652},
	issn = {0004-637X},
	url = {https://iopscience.iop.org/article/10.1086/507672/meta},
	doi = {10.1086/507672},
	language = {en},
	number = {1},
	urldate = {2023-09-21},
	journal = {The Astrophysical Journal},
	publisher = {IOP Publishing},
	author = {Rafferty, D. A. and McNamara, B. R. and Nulsen, P. E. J. and Wise, M. W.},
	month = nov,
	year = {2006},
	pages = {216},
}

@article{reefe_cold_2025,
	title = {Cold {Gas} and {Star} {Formation} in the {Phoenix} {Cluster} with {JWST}},
	volume = {989},
	issn = {0004-637X},
	url = {https://ui.adsabs.harvard.edu/abs/2025ApJ...989..156R},
	doi = {10.3847/1538-4357/aded90},
	urldate = {2026-01-11},
	journal = {The Astrophysical Journal},
	publisher = {IOP},
	author = {Reefe, Michael and McDonald, Michael and Chatzikos, Marios and Seebeck, Jerome and Mushotzky, Richard and Veilleux, Sylvain and Allen, Steven W. and Bayliss, Matthew and Calzadilla, Michael and Canning, Rebecca and Donahue, Megan and Floyd, Benjamin and Gaspari, Massimo and Hlavacek-Larrondo, Julie and McNamara, Brian and Russell, Helen and Sarkar, Arnab and Sharon, Keren and Somboonpanyakul, Taweewat},
	month = aug,
	year = {2025},
	note = {ADS Bibcode: 2025ApJ...989..156R},
	pages = {156},
}

@article{reefe_directly_2025,
	title = {Directly imaging the cooling flow in the {Phoenix} cluster},
	volume = {638},
	issn = {0028-0836},
	url = {https://ui.adsabs.harvard.edu/abs/2025Natur.638..360R},
	doi = {10.1038/s41586-024-08369-x},
	urldate = {2026-01-11},
	journal = {Nature},
	author = {Reefe, Michael and McDonald, Michael and Chatzikos, Marios and Seebeck, Jerome and Mushotzky, Richard and Veilleux, Sylvain and Allen, Steven W. and Bayliss, Matthew and Calzadilla, Michael and Canning, Rebecca and Floyd, Benjamin and Gaspari, Massimo and Hlavacek-Larrondo, Julie and McNamara, Brian and Russell, Helen and Sharon, Keren and Somboonpanyakul, Taweewat},
	month = feb,
	year = {2025},
	note = {ADS Bibcode: 2025Natur.638..360R},
	pages = {360--364},
}

@misc{reefe_loki_2025,
	title = {{LOKI}: {Likelihood} {Optimization} of gas {Kinematics} in {IFUs}},
	shorttitle = {{LOKI}},
	url = {https://zenodo.org/records/15069243},
	doi = {10.5281/zenodo.15069243},
	urldate = {2026-01-11},
	publisher = {Zenodo},
	author = {Reefe, Michael},
	month = mar,
	year = {2025},
}

@article{riffel_agnifs_2021,
	title = {The {AGNIFS} survey: distribution and excitation of the hot molecular and ionized gas in the inner kpc of nearby {AGN} hosts},
	volume = {504},
	issn = {0035-8711},
	shorttitle = {The {AGNIFS} survey},
	url = {https://doi.org/10.1093/mnras/stab998},
	doi = {10.1093/mnras/stab998},
	number = {3},
	urldate = {2026-04-29},
	journal = {Monthly Notices of the Royal Astronomical Society},
	author = {Riffel, R A and Storchi-Bergmann, T and Riffel, R and Bianchin, M and Zakamska, N L and Ruschel-Dutra, D and Schönell, A J and Rosario, D J and Rodriguez-Ardila, A and Fischer, T C and Davies, R I and Dametto, N Z and Dahmer-Hahn, L G and Crenshaw, D M and Burtscher, L and Bentz, M C},
	month = jul,
	year = {2021},
	pages = {3265--3283},
}

@article{riffel_ionized_2020,
	title = {Ionized and hot molecular outflows in the inner 500 pc of {NGC} 1275},
	volume = {496},
	issn = {0035-8711},
	url = {https://doi.org/10.1093/mnras/staa1922},
	doi = {10.1093/mnras/staa1922},
	number = {4},
	urldate = {2026-03-19},
	journal = {Monthly Notices of the Royal Astronomical Society},
	author = {Riffel, Rogemar A and Storchi-Bergmann, Thaisa and Zakamska, Nadia L and Riffel, Rogério},
	month = aug,
	year = {2020},
	pages = {4857--4873},
}

@article{robitaille_astropy_2013,
	title = {Astropy: {A} community {Python} package for astronomy},
	volume = {558},
	copyright = {© ESO, 2013},
	issn = {0004-6361, 1432-0746},
	shorttitle = {Astropy},
	url = {https://www.aanda.org/articles/aa/abs/2013/10/aa22068-13/aa22068-13.html},
	doi = {10.1051/0004-6361/201322068},
	language = {en},
	urldate = {2023-05-02},
	journal = {Astronomy \& Astrophysics},
	publisher = {EDP Sciences},
	author = {Robitaille, Thomas P. and Tollerud, Erik J. and Greenfield, Perry and Droettboom, Michael and Bray, Erik and Aldcroft, Tom and Davis, Matt and Ginsburg, Adam and Price-Whelan, Adrian M. and Kerzendorf, Wolfgang E. and Conley, Alexander and Crighton, Neil and Barbary, Kyle and Muna, Demitri and Ferguson, Henry and Grollier, Frédéric and Parikh, Madhura M. and Nair, Prasanth H. and Günther, Hans M. and Deil, Christoph and Woillez, Julien and Conseil, Simon and Kramer, Roban and Turner, James E. H. and Singer, Leo and Fox, Ryan and Weaver, Benjamin A. and Zabalza, Victor and Edwards, Zachary I. and Bostroem, K. Azalee and Burke, D. J. and Casey, Andrew R. and Crawford, Steven M. and Dencheva, Nadia and Ely, Justin and Jenness, Tim and Labrie, Kathleen and Lim, Pey Lian and Pierfederici, Francesco and Pontzen, Andrew and Ptak, Andy and Refsdal, Brian and Servillat, Mathieu and Streicher, Ole},
	month = oct,
	year = {2013},
	pages = {A33},
}

@article{roueff_full_2019,
	title = {The full infrared spectrum of molecular hydrogen},
	volume = {630},
	issn = {0004-6361},
	url = {https://ui.adsabs.harvard.edu/abs/2019A&A...630A..58R},
	doi = {10.1051/0004-6361/201936249},
	urldate = {2026-05-04},
	journal = {Astronomy and Astrophysics},
	publisher = {EDP},
	author = {Roueff, E. and Abgrall, H. and Czachorowski, P. and Pachucki, K. and Puchalski, M. and Komasa, J.},
	month = oct,
	year = {2019},
	note = {ADS Bibcode: 2019A\&A...630A..58R},
	pages = {A58},
}

@article{roussel_warm_2007,
	title = {Warm {Molecular} {Hydrogen} in the {Spitzer} {SINGS} {Galaxy} {Sample}},
	volume = {669},
	issn = {0004-637X},
	url = {https://iopscience.iop.org/article/10.1086/521667},
	doi = {10.1086/521667},
	language = {en},
	number = {2},
	urldate = {2026-04-07},
	journal = {The Astrophysical Journal},
	publisher = {IOP Publishing},
	author = {Roussel, H. and Helou, G. and Hollenbach, D. J. and Draine, B. T. and Smith, J. D. and Armus, L. and Schinnerer, E. and Walter, F. and Engelbracht, C. W. and Thornley, M. D. and Kennicutt, R. C. and Calzetti, D. and Dale, D. A. and Murphy, E. J. and Bot, C.},
	month = nov,
	year = {2007},
	pages = {959},
}

@article{sarazin_comparison_1995,
	title = {Comparison of the {Radio}, {Optical}, and {X}-{Ray} {Structures} of the {cD} {Galaxy} in {Abell} 2597},
	volume = {447},
	issn = {0004-637X},
	url = {https://ui.adsabs.harvard.edu/abs/1995ApJ...447..559S},
	doi = {10.1086/175899},
	urldate = {2023-11-27},
	journal = {The Astrophysical Journal},
	author = {Sarazin, Craig L. and Burns, Jack O. and Roettiger, Kurt and McNamara, Brian R.},
	month = jul,
	year = {1995},
	note = {ADS Bibcode: 1995ApJ...447..559S},
	pages = {559},
}

@article{schaye_flamingo_2023,
	title = {The {FLAMINGO} project: cosmological hydrodynamical simulations for large-scale structure and galaxy cluster surveys},
	volume = {526},
	issn = {0035-8711},
	shorttitle = {The {FLAMINGO} project},
	url = {https://doi.org/10.1093/mnras/stad2419},
	doi = {10.1093/mnras/stad2419},
	number = {4},
	urldate = {2026-05-21},
	journal = {Monthly Notices of the Royal Astronomical Society},
	author = {Schaye, Joop and Kugel, Roi and Schaller, Matthieu and Helly, John C and Braspenning, Joey and Elbers, Willem and McCarthy, Ian G and van Daalen, Marcel P and Vandenbroucke, Bert and Frenk, Carlos S and Kwan, Juliana and Salcido, Jaime and Bahé, Yannick M and Borrow, Josh and Chaikin, Evgenii and Hahn, Oliver and Huško, Filip and Jenkins, Adrian and Lacey, Cedric G and Nobels, Folkert S J},
	month = dec,
	year = {2023},
	pages = {4978--5020},
}

@article{shajib_tdcosmo_2026,
	title = {{TDCOSMO} - {XXIV}. {First} spatially resolved kinematics of the lens galaxy obtained using {JWST}-{NIRSpec} to improve time-delay cosmography},
	volume = {707},
	copyright = {© The Authors 2026},
	issn = {0004-6361, 1432-0746},
	url = {https://www.aanda.org/articles/aa/abs/2026/03/aa56126-25/aa56126-25.html},
	doi = {10.1051/0004-6361/202556126},
	language = {en},
	urldate = {2026-08-05},
	journal = {Astronomy \& Astrophysics},
	publisher = {EDP Sciences},
	author = {Shajib, Anowar J. and Treu, Tommaso and Suyu, Sherry H. and Law, David and Yıldırım, Akın and Cappellari, Michele and Galan, Aymeric and Knabel, Shawn and Wang, Han and Birrer, Simon and Courbin, Frédéric and Fassnacht, Christopher D. and Frieman, Joshua A. and Melo, Alejandra and Morishita, Takahiro and Mozumdar, Pritom and Sluse, Dominique and Stiavelli, Massimo},
	month = mar,
	year = {2026},
	pages = {A314},
}

@misc{siegel_joint_2025,
	title = {Joint {X}-ray, kinetic {Sunyaev}-{Zeldovich}, and weak lensing measurements: toward a consensus picture of efficient gas expulsion from groups and clusters},
	shorttitle = {Joint {X}-ray, kinetic {Sunyaev}-{Zeldovich}, and weak lensing measurements},
	url = {https://ui.adsabs.harvard.edu/abs/2025arXiv250910455S},
	doi = {10.48550/arXiv.2509.10455},
	urldate = {2026-04-22},
	publisher = {arXiv},
	author = {Siegel, Jared and Amon, Alexandra and McCarthy, Ian G. and Bigwood, Leah and Yamamoto, Masaya and Bulbul, Esra and Greene, Jenny E. and McCullough, Jamie and Schaller, Matthieu and Schaye, Joop},
	month = sep,
	year = {2025},
	note = {ADS Bibcode: 2025arXiv250910455S},
}

@article{smith_mid-infrared_2007,
	title = {The {Mid}-{Infrared} {Spectrum} of {Star}-forming {Galaxies}: {Global} {Properties} of {Polycyclic} {Aromatic} {Hydrocarbon} {Emission}},
	volume = {656},
	issn = {0004-637X},
	shorttitle = {The {Mid}-{Infrared} {Spectrum} of {Star}-forming {Galaxies}},
	url = {https://iopscience.iop.org/article/10.1086/510549},
	doi = {10.1086/510549},
	language = {en},
	number = {2},
	urldate = {2026-04-20},
	journal = {The Astrophysical Journal},
	publisher = {IOP Publishing},
	author = {Smith, J. D. T. and Draine, B. T. and Dale, D. A. and Moustakas, J. and R. C. Kennicutt, Jr and Helou, G. and Armus, L. and Roussel, H. and Sheth, K. and Bendo, G. J. and Buckalew, B. A. and Calzetti, D. and Engelbracht, C. W. and Gordon, K. D. and Hollenbach, D. J. and Li, A. and Malhotra, S. and Murphy, E. J. and Walter, F.},
	month = feb,
	year = {2007},
	pages = {770},
}

@article{taylor_h_1999,
	title = {H {I} {Absorption} toward the {Nucleus} of the {Radio} {Galaxy} {PKS} 2322-123 in {A2597}},
	volume = {512},
	doi = {10.1086/311873},
	journal = {{\textbackslash}apjl},
	author = {Taylor, G. B. and O'Dea, C. P. and Peck, A. B. and Koekemoer, A. M.},
	month = feb,
	year = {1999},
	note = {\_eprint: arXiv:astro-ph/9811343},
	pages = {L27--L30},
}

@article{tine_infrared_1997,
	title = {Infrared {Response} of {H2} to {X}-{Rays} in {Dense} {Clouds}},
	volume = {481},
	issn = {0004-637X},
	url = {https://iopscience.iop.org/article/10.1086/304048},
	doi = {10.1086/304048},
	language = {en},
	number = {1},
	urldate = {2026-08-23},
	journal = {The Astrophysical Journal},
	publisher = {IOP Publishing},
	author = {Tiné, S. and Lepp, S. and Gredel, R. and Dalgarno, A.},
	month = may,
	year = {1997},
	pages = {282},
}

@article{togi_lighting_2016,
	title = {{LIGHTING} {THE} {DARK} {MOLECULAR} {GAS}: {H2} {AS} {A} {DIRECT} {TRACER}},
	volume = {830},
	issn = {0004-637X},
	shorttitle = {{LIGHTING} {THE} {DARK} {MOLECULAR} {GAS}},
	url = {https://dx.doi.org/10.3847/0004-637X/830/1/18},
	doi = {10.3847/0004-637X/830/1/18},
	language = {en},
	number = {1},
	urldate = {2024-01-17},
	journal = {The Astrophysical Journal},
	publisher = {The American Astronomical Society},
	author = {Togi, Aditya and Smith, J. D. T.},
	month = oct,
	year = {2016},
	pages = {18},
}

@article{tremblay_cold_2016,
	title = {Cold, clumpy accretion onto an active supermassive black hole},
	volume = {534},
	copyright = {2016 Nature Publishing Group, a division of Macmillan Publishers Limited. All Rights Reserved.},
	issn = {1476-4687},
	url = {https://www.nature.com/articles/nature17969},
	doi = {10.1038/nature17969},
	language = {en},
	number = {7606},
	urldate = {2022-04-13},
	journal = {Nature},
	publisher = {Nature Publishing Group},
	author = {Tremblay, Grant R. and Oonk, J. B. Raymond and Combes, Françoise and Salomé, Philippe and O’Dea, Christopher P. and Baum, Stefi A. and Voit, G. Mark and Donahue, Megan and McNamara, Brian R. and Davis, Timothy A. and McDonald, Michael A. and Edge, Alastair C. and Clarke, Tracy E. and Galván-Madrid, Roberto and Bremer, Malcolm N. and Edwards, Louise O. V. and Fabian, Andrew C. and Hamer, Stephen and Li, Yuan and Maury, Anaëlle and Russell, Helen R. and Quillen, Alice C. and Urry, C. Megan and Sanders, Jeremy S. and Wise, Michael W.},
	month = jun,
	year = {2016},
	note = {Number: 7606},
	pages = {218--221},
}

@article{tremblay_far-ultraviolet_2015,
	title = {Far-ultraviolet morphology of star-forming filaments in cool core brightest cluster galaxies},
	volume = {451},
	issn = {0035-8711},
	url = {https://doi.org/10.1093/mnras/stv1151},
	doi = {10.1093/mnras/stv1151},
	number = {4},
	urldate = {2022-10-01},
	journal = {Monthly Notices of the Royal Astronomical Society},
	author = {Tremblay, G. R. and O'Dea, C. P. and Baum, S. A. and Mittal, R. and McDonald, M. A. and Combes, F. and Li, Y. and McNamara, B. R. and Bremer, M. N. and Clarke, T. E. and Donahue, M. and Edge, A. C. and Fabian, A. C. and Hamer, S. L. and Hogan, M. T. and Oonk, J. B. R. and Quillen, A. C. and Sanders, J. S. and Salomé, P. and Voit, G. M.},
	month = aug,
	year = {2015},
	pages = {3768--3800},
}

@article{tremblay_galaxy-scale_2018,
	title = {A {Galaxy}-scale {Fountain} of {Cold} {Molecular} {Gas} {Pumped} by a {Black} {Hole}},
	volume = {865},
	issn = {0004-637X},
	url = {https://doi.org/10.3847/1538-4357/aad6dd},
	doi = {10.3847/1538-4357/aad6dd},
	language = {en},
	number = {1},
	urldate = {2021-09-10},
	journal = {The Astrophysical Journal},
	publisher = {American Astronomical Society},
	author = {Tremblay, G. R. and Combes, F. and Oonk, J. B. R. and Russell, H. R. and McDonald, M. A. and Gaspari, M. and Husemann, B. and Nulsen, P. E. J. and McNamara, B. R. and Hamer, S. L. and O'Dea, C. P. and Baum, S. A. and Davis, T. A. and Donahue, M. and Voit, G. M. and Edge, A. C. and Blanton, E. L. and Bremer, M. N. and Bulbul, E. and Clarke, T. E. and David, L. P. and Edwards, L. O. V. and Eggerman, D. and Fabian, A. C. and Forman, W. and Jones, C. and Kerman, N. and Kraft, R. P. and Li, Y. and Powell, M. and Randall, S. W. and Salomé, P. and Simionescu, A. and Su, Y. and Sun, M. and Urry, C. M. and Vantyghem, A. N. and Wilkes, B. J. and ZuHone, J. A.},
	month = sep,
	year = {2018},
	pages = {13},
}

@article{tremblay_multiphase_2012,
	title = {Multiphase signatures of active galactic nucleus feedback in {Abell} 2597},
	volume = {424},
	issn = {0035-8711},
	url = {https://doi.org/10.1111/j.1365-2966.2012.21281.x},
	doi = {10.1111/j.1365-2966.2012.21281.x},
	number = {2},
	urldate = {2022-02-05},
	journal = {Monthly Notices of the Royal Astronomical Society},
	author = {Tremblay, G. R. and O'Dea, C. P. and Baum, S. A. and Clarke, T. E. and Sarazin, C. L. and Bregman, J. N. and Combes, F. and Donahue, M. and Edge, A. C. and Fabian, A. C. and Ferland, G. J. and McNamara, B. R. and Mittal, R. and Oonk, J. B. R. and Quillen, A. C. and Russell, H. R. and Sanders, J. S. and Salomé, P. and Voit, G. M. and Wilman, R. J. and Wise, M. W.},
	month = aug,
	year = {2012},
	pages = {1026--1041},
}

@article{tremblay_residual_2012,
	title = {Residual cooling and persistent star formation amid active galactic nucleus feedback in {Abell} 2597: {Residual} cooling amid {AGN} feedback in {A2597}},
	volume = {424},
	issn = {00358711},
	shorttitle = {Residual cooling and persistent star formation amid active galactic nucleus feedback in {Abell} 2597},
	url = {https://academic.oup.com/mnras/article-lookup/doi/10.1111/j.1365-2966.2012.21278.x},
	doi = {10.1111/j.1365-2966.2012.21278.x},
	language = {en},
	number = {2},
	urldate = {2022-02-05},
	journal = {Monthly Notices of the Royal Astronomical Society},
	author = {Tremblay, G. R. and O’Dea, C. P. and Baum, S. A. and Clarke, T. E. and Sarazin, C. L. and Bregman, J. N. and Combes, F. and Donahue, M. and Edge, A. C. and Fabian, A. C. and Ferland, G. J. and McNamara, B. R. and Mittal, R. and Oonk, J. B. R. and Quillen, A. C. and Russell, H. R. and Sanders, J. S. and Salomé, P. and Voit, G. M. and Wilman, R. J. and Wise, M. W.},
	month = aug,
	year = {2012},
	pages = {1042--1060},
}

@article{van_der_walt_numpy_2011,
	title = {The {NumPy} {Array}: {A} {Structure} for {Efficient} {Numerical} {Computation}},
	volume = {13},
	issn = {1558-366X},
	shorttitle = {The {NumPy} {Array}},
	doi = {10.1109/MCSE.2011.37},
	number = {2},
	journal = {Computing in Science \& Engineering},
	author = {van der Walt, Stefan and Colbert, S. Chris and Varoquaux, Gael},
	month = mar,
	year = {2011},
	note = {Conference Name: Computing in Science \& Engineering},
	pages = {22--30},
}

@article{veilleux_galactic_2005,
	title = {Galactic {Winds}},
	volume = {43},
	issn = {0066-4146, 1545-4282},
	url = {https://www.annualreviews.org/content/journals/10.1146/annurev.astro.43.072103.150610},
	doi = {10.1146/annurev.astro.43.072103.150610},
	language = {en},
	number = {Volume 43, 2005},
	urldate = {2026-07-27},
	journal = {Annual Review of Astronomy and Astrophysics},
	publisher = {Annual Reviews},
	author = {Veilleux, Sylvain and Cecil, Gerald and Bland-Hawthorn, Joss},
	month = aug,
	year = {2005},
	pages = {769--826},
}

@article{virtanen_scipy_2020,
	title = {{SciPy} 1.0: fundamental algorithms for scientific computing in {Python}},
	volume = {17},
	copyright = {2020 The Author(s)},
	issn = {1548-7105},
	shorttitle = {{SciPy} 1.0},
	url = {https://www.nature.com/articles/s41592-019-0686-2},
	doi = {10.1038/s41592-019-0686-2},
	language = {en},
	number = {3},
	urldate = {2022-08-23},
	journal = {Nature Methods},
	publisher = {Nature Publishing Group},
	author = {Virtanen, Pauli and Gommers, Ralf and Oliphant, Travis E. and Haberland, Matt and Reddy, Tyler and Cournapeau, David and Burovski, Evgeni and Peterson, Pearu and Weckesser, Warren and Bright, Jonathan and van der Walt, Stéfan J. and Brett, Matthew and Wilson, Joshua and Millman, K. Jarrod and Mayorov, Nikolay and Nelson, Andrew R. J. and Jones, Eric and Kern, Robert and Larson, Eric and Carey, C. J. and Polat, İlhan and Feng, Yu and Moore, Eric W. and VanderPlas, Jake and Laxalde, Denis and Perktold, Josef and Cimrman, Robert and Henriksen, Ian and Quintero, E. A. and Harris, Charles R. and Archibald, Anne M. and Ribeiro, Antônio H. and Pedregosa, Fabian and van Mulbregt, Paul},
	month = mar,
	year = {2020},
	note = {Number: 3},
	pages = {261--272},
}

@article{voit_deep_1997,
	title = {A {Deep} {Look} at the {Emission}-{Line} {Nebula} in {Abell} 2597},
	volume = {486},
	issn = {0004-637X},
	url = {https://ui.adsabs.harvard.edu/abs/1997ApJ...486..242V},
	doi = {10.1086/304509},
	urldate = {2024-08-20},
	journal = {The Astrophysical Journal},
	publisher = {IOP},
	author = {Voit, G. Mark and Donahue, Megan},
	month = sep,
	year = {1997},
	note = {ADS Bibcode: 1997ApJ...486..242V},
	pages = {242--252},
}

@article{zannese_jwst_2025,
	title = {{JWST} observations of photodissociation regions - {II}. {Warm} molecular hydrogen spectroscopy in the {Horsehead} nebula},
	volume = {704},
	copyright = {© The Authors 2025},
	issn = {0004-6361, 1432-0746},
	url = {https://www.aanda.org/articles/aa/abs/2025/12/aa56314-25/aa56314-25.html},
	doi = {10.1051/0004-6361/202556314},
	language = {en},
	urldate = {2026-05-06},
	journal = {Astronomy \& Astrophysics},
	publisher = {EDP Sciences},
	author = {Zannese, M. and Guillard, P. and Abergel, A. and Habart, E. and Dell’Ova, P. and Trahin, B. and Bourlot, J. Le and Misselt, K. and Putte, D. Van De and Witt, A. N. and Gordon, K. D. and Noriega-Crespo, A. and Baes, M. and Bouchet, P. and Brandl, B. R. and Elyajouri, M. and Kannavou, O. and Klassen, P. and Ysard, N.},
	month = dec,
	year = {2025},
	pages = {A202},
}

@article{ferland_collisional_2009,
    author = {Ferland, G. J. and Fabian, A. C. and Hatch, N. A. and Johnstone, R. M. and Porter, R. L. and van Hoof, P. A. M. and Williams, R. J. R.},
    title = {Collisional heating as the origin of filament emission in galaxy clusters},
    journal = {Monthly Notices of the Royal Astronomical Society},
    year = {2009},
    volume = {392},
    number = {4},
    pages = {1475--1502},
    doi = {10.1111/j.1365-2966.2008.14153.x},
}

@article{draine_excitation_2021,
	title = {Excitation of {Polycyclic} {Aromatic} {Hydrocarbon} {Emission}: {Dependence} on {Size} {Distribution}, {Ionization}, and {Starlight} {Spectrum} and {Intensity}},
	volume = {917},
	issn = {0004-637X},
	shorttitle = {Excitation of {Polycyclic} {Aromatic} {Hydrocarbon} {Emission}},
	url = {https://dx.doi.org/10.3847/1538-4357/abff51},
	doi = {10.3847/1538-4357/abff51},
	language = {en},
	number = {1},
	urldate = {2024-01-25},
	journal = {The Astrophysical Journal},
	publisher = {The American Astronomical Society},
	author = {Draine, B. T. and Li, Aigen and Hensley, Brandon S. and Hunt, L. K. and Sandstrom, K. and Smith, J.-D. T.},
	month = aug,
	year = {2021},
	pages = {3},
}

@article{edge_herschel_2010,
	title = {Herschel observations of {FIR} emission lines in brightest cluster galaxies},
	volume = {518},
	copyright = {© ESO, 2010},
	issn = {0004-6361, 1432-0746},
	url = {https://www.aanda.org/articles/aa/abs/2010/10/aa14569-10/aa14569-10.html},
	doi = {10.1051/0004-6361/201014569},
	language = {en},
	urldate = {2026-04-20},
	journal = {Astronomy \& Astrophysics},
	publisher = {EDP Sciences},
	author = {Edge, A. C. and Oonk, J. B. R. and Mittal, R. and Allen, S. W. and Baum, S. A. and Böhringer, H. and Bregman, J. N. and Bremer, M. N. and Combes, F. and Crawford, C. S. and Donahue, M. and Egami, E. and Fabian, A. C. and Ferland, G. J. and Hamer, S. L. and Hatch, N. A. and Jaffe, W. and Johnstone, R. M. and McNamara, B. R. and O'Dea, C. P. and Popesso, P. and Quillen, A. C. and Salomé, P. and Sarazin, C. L. and Voit, G. M. and Wilman, R. J. and Wise, M. W.},
	month = jul,
	year = {2010},
	pages = {L46},
}

@article{egorov_phangsjwst_2023,
	title = {{PHANGS}–{JWST} {First} {Results}: {Destruction} of the {PAH} {Molecules} in {H} ii {Regions} {Probed} by {JWST} and {MUSE}},
	volume = {944},
	issn = {2041-8205},
	shorttitle = {{PHANGS}–{JWST} {First} {Results}},
	url = {https://doi.org/10.3847/2041-8213/acac92},
	doi = {10.3847/2041-8213/acac92},
	language = {en},
	number = {2},
	urldate = {2026-05-22},
	journal = {The Astrophysical Journal Letters},
	publisher = {The American Astronomical Society},
	author = {Egorov, Oleg V. and Kreckel, Kathryn and Sandstrom, Karin M. and Leroy, Adam K. and Glover, Simon C. O. and Groves, Brent and Kruijssen, J. M. Diederik and Barnes, Ashley. T. and Belfiore, Francesco and Bigiel, F. and Blanc, Guillermo A. and Boquien, Médéric and Cao, Yixian and Chastenet, Jérémy and Chevance, Mélanie and Congiu, Enrico and Dale, Daniel A. and Emsellem, Eric and Grasha, Kathryn and Klessen, Ralf S. and Larson, Kirsten L. and Liu, Daizhong and Murphy, Eric J. and Pan, Hsi-An and Pessa, Ismael and Pety, Jérôme and Rosolowsky, Erik and Scheuermann, Fabian and Schinnerer, Eva and Sutter, Jessica and Thilker, David A. and Watkins, Elizabeth J. and Williams, Thomas G.},
	month = feb,
	year = {2023},
	pages = {L16},
}

@article{fabian_hidden_2022,
	title = {Hidden cooling flows in clusters of galaxies},
	volume = {515},
	issn = {0035-8711},
	url = {https://doi.org/10.1093/mnras/stac2003},
	doi = {10.1093/mnras/stac2003},
	number = {3},
	urldate = {2022-08-31},
	journal = {Monthly Notices of the Royal Astronomical Society},
	author = {Fabian, A C and Ferland, G J and Sanders, J S and McNamara, B R and Pinto, C and Walker, S A},
	month = sep,
	year = {2022},
	pages = {3336--3345},
}

@article{fabian_hidden_2023,
	title = {Hidden cooling flows in clusters of galaxies – {III}. {Accretion} on to the central black hole},
	volume = {524},
	issn = {0035-8711},
	url = {https://doi.org/10.1093/mnras/stad1870},
	doi = {10.1093/mnras/stad1870},
	number = {1},
	urldate = {2024-09-30},
	journal = {Monthly Notices of the Royal Astronomical Society},
	author = {Fabian, A C and Sanders, J S and Ferland, G J and McNamara, B R and Pinto, C and Walker, S A},
	month = sep,
	year = {2023},
	pages = {716--730},
}

@article{guillard_exceptional_2015,
	title = {Exceptional {AGN}-driven turbulence inhibits star formation in the {3C} {326N} radio galaxy},
	volume = {574},
	copyright = {© ESO, 2015},
	issn = {0004-6361, 1432-0746},
	url = {https://www.aanda.org/articles/aa/abs/2015/02/aa23612-14/aa23612-14.html},
	doi = {10.1051/0004-6361/201423612},
	language = {en},
	urldate = {2026-04-05},
	journal = {Astronomy \& Astrophysics},
	publisher = {EDP Sciences},
	author = {Guillard, P. and Boulanger, F. and Lehnert, M. D. and Forêts, G. Pineau des and Combes, F. and Falgarone, E. and Bernard-Salas, J.},
	month = feb,
	year = {2015},
	pages = {A32},
}

@article{guillard_h2_2009,
	title = {H2 formation and excitation in the {Stephan}'s {Quintet} galaxy-wide collision},
	volume = {502},
	copyright = {© ESO, 2009},
	issn = {0004-6361, 1432-0746},
	url = {https://www.aanda.org/articles/aa/abs/2009/29/aa11263-08/aa11263-08.html},
	doi = {10.1051/0004-6361/200811263},
	language = {en},
	number = {2},
	urldate = {2026-04-06},
	journal = {Astronomy \& Astrophysics},
	publisher = {EDP Sciences},
	author = {Guillard, P. and Boulanger, F. and Forêts, G. Pineau des and Appleton, P. N.},
	month = aug,
	year = {2009},
	pages = {515--528},
}

@article{kaneda_properties_2008,
	title = {Properties of {Polycyclic} {Aromatic} {Hydrocarbons} in {Local} {Elliptical} {Galaxies} {Revealed} by the {Infrared} {Spectrograph} on {Spitzer}},
	volume = {684},
	issn = {0004-637X},
	url = {https://ui.adsabs.harvard.edu/abs/2008ApJ...684..270K},
	doi = {10.1086/590243},
	urldate = {2026-11-11},
	journal = {The Astrophysical Journal},
	publisher = {IOP},
	author = {Kaneda, H. and Onaka, T. and Sakon, I. and Kitayama, T. and Okada, Y. and Suzuki, T.},
	month = sep,
	year = {2008},
	note = {ADS Bibcode: 2008ApJ...684..270K},
	pages = {270--281},
}

@article{kennicutt_star_2012,
	title = {Star {Formation} in the {Milky} {Way} and {Nearby} {Galaxies}},
	volume = {50},
	doi = {10.1146/annurev-astro-081811-125610},
	journal = {{\textbackslash}araa},
	author = {Kennicutt, R. C. and Evans, N. J.},
	month = sep,
	year = {2012},
	note = {\_eprint: 1204.3552},
	pages = {531--608},
}

@misc{marquis_mapping_2026,
	title = {Mapping {Gas} {Accretion} and {Stellar} {Kinematics} to {Sub}-kiloparsec {Scales} in {NGC} 4696 with {JWST}/{NIRSpec}},
	url = {http://arxiv.org/abs/2608.07732},
	doi = {10.48550/arXiv.2608.07732},
	urldate = {2026-10-14},
	publisher = {arXiv},
	author = {Marquis, Mathieu and Hlavacek-Larrondo, Julie and Pereira, Olivia and Reefe, Michael and Choi, Hyunseop and Barrera-Ballesteros, Jorge and Vigneron, Benjamin and Sun, Ming and Canning, Rebecca E. A. and Taylor, Gregory and Albert, Loïc and D'Eugenio, Francesco and Donahue, Megan and Fabian, Andrew C. and Ferland, Gary J. and Gallagher, John S. and Gendron-Marsolais, Marie-Lou and Guillard, Pierre and Guo, Minghao and Hatch, Nina and Kotulla, Ralf and Li, Yuan and Maiolino, Roberto and Man, Allison and McDonald, Michael A. and McNamara, Brian R. and Olivares, Valeria and Prunier, Marine and Reynolds, Christopher S. and Rhea, Carter and Richard-Laferrière, Annabelle and Russell, Helen R. and Salomé, Philippe and Tamhane, Prathamesh and Thilloy, Auriane and Tremblay, Grant R. and Voit, G. Mark and Walker, Stephen A.},
	month = oct,
	year = {2026},
	note = {arXiv:2608.07732 [astro-ph.GA]},
}

@article{mcdonald_optical_2012,
	title = {{OPTICAL} {SPECTROSCOPY} {OF} {H}\${\textbackslash}upalpha\$ {FILAMENTS} {IN} {COOL} {CORE} {CLUSTERS}: {KINEMATICS}, {REDDENING}, {AND} {SOURCES} {OF} {IONIZATION}},
	volume = {746},
	issn = {0004-637X},
	shorttitle = {{OPTICAL} {SPECTROSCOPY} {OF} {H}\${\textbackslash}upalpha\$ {FILAMENTS} {IN} {COOL} {CORE} {CLUSTERS}},
	url = {https://doi.org/10.1088/0004-637x/746/2/153},
	doi = {10.1088/0004-637X/746/2/153},
	language = {en},
	number = {2},
	urldate = {2022-06-16},
	journal = {The Astrophysical Journal},
	publisher = {American Astronomical Society},
	author = {McDonald, Michael and Veilleux, Sylvain and Rupke, David S. N.},
	month = feb,
	year = {2012},
	pages = {153},
}

@article{polles_excitation_2021,
	title = {Excitation mechanisms in the intracluster filaments surrounding brightest cluster galaxies},
	volume = {651},
	issn = {0004-6361},
	url = {https://ui.adsabs.harvard.edu/abs/2021A&A...651A..13P},
	doi = {10.1051/0004-6361/202039730},
	urldate = {2026-10-27},
	journal = {Astronomy and Astrophysics},
	publisher = {EDP},
	author = {Polles, F. L. and Salomé, P. and Guillard, P. and Godard, B. and Pineau des Forêts, G. and Olivares, V. and Beckmann, R. S. and Canning, R. E. A. and Combes, F. and Dubois, Y. and Edge, A. C. and Fabian, A. C. and Ferland, G. J. and Hamer, S. L. and Lehnert, M. D.},
	month = jul,
	year = {2021},
	note = {ADS Bibcode: 2021A\&A...651A..13P},
	pages = {A13},
}

@article{riffel_molecular_2013,
	title = {Molecular hydrogen and [{Fe} ii] in active galactic nuclei – {III}. {Low}-ionization nuclear emission-line region and star-forming galaxies},
	volume = {430},
	issn = {0035-8711},
	url = {https://doi.org/10.1093/mnras/stt026},
	doi = {10.1093/mnras/stt026},
	number = {3},
	urldate = {2026-04-04},
	journal = {Monthly Notices of the Royal Astronomical Society},
	author = {Riffel, R. and Rodríguez-Ardila, A. and Aleman, I. and Brotherton, M. S. and Pastoriza, M. G. and Bonatto, C. and Dors, Jr, O. L.},
	month = apr,
	year = {2013},
	pages = {2002--2017},
}

@misc{sebastian_jwst_2026,
	title = {{JWST} resolves jet-driven {H2} and ionized outflows in radio galaxy {3C305}},
	url = {http://arxiv.org/abs/2606.25856},
	doi = {10.48550/arXiv.2606.25856},
	urldate = {2026-07-28},
	publisher = {arXiv},
	author = {Sebastian, B. and Ogle, P. M. and Guillard, P. and Lanz, L. and Morganti, R. and Reynaldi, V. and Lopez, I. E. and Emonts, B. and Garcia-Burillo, S. and Tadhunter, C. and O'Dea, C. P. and Baum, S. and Faifer, F. R. and Labiano, A. and Lehnert, M. and Togi, A. and Alatalo, K. and Appleton, P. and Bhutkar, R. and Egami, E.},
	month = jun,
	year = {2026},
	note = {arXiv:2606.25856 [astro-ph.GA]},
}

@article{shipley_new_2016,
	title = {A {NEW} {STAR} {FORMATION} {RATE} {CALIBRATION} {FROM} {POLYCYCLIC} {AROMATIC} {HYDROCARBON} {EMISSION} {FEATURES} {AND} {APPLICATION} {TO} {HIGH}-{REDSHIFT} {GALAXIES}},
	volume = {818},
	issn = {0004-637X},
	url = {https://doi.org/10.3847/0004-637X/818/1/60},
	doi = {10.3847/0004-637X/818/1/60},
	language = {en},
	number = {1},
	urldate = {2026-11-06},
	journal = {The Astrophysical Journal},
	publisher = {The American Astronomical Society},
	author = {Shipley, Heath V. and Papovich, Casey and Rieke, George H. and Brown, Michael J. I. and Moustakas, John},
	month = feb,
	year = {2016},
	pages = {60},
}

@article{sutherland_effects_2017,
	title = {Effects of {Preionization} in {Radiative} {Shocks}. {I}. {Self}-consistent {Models}},
	volume = {229},
	issn = {0067-0049},
	url = {https://doi.org/10.3847/1538-4365/aa6541},
	doi = {10.3847/1538-4365/aa6541},
	language = {en},
	number = {2},
	urldate = {2026-06-23},
	journal = {The Astrophysical Journal Supplement Series},
	publisher = {The American Astronomical Society},
	author = {Sutherland, Ralph S. and Dopita, Michael A.},
	month = apr,
	year = {2017},
	pages = {34},
}

@article{draine_infrared_2007,
 author = {Draine, B. T. and Li, Aigen},
 title = {Infrared Emission from Interstellar Dust. IV. The Silicate-Graphite-{PAH} Model in the Post-{Spitzer} Era},
 journal = {ApJ},
 year = {2007},
 volume = {657},
 pages = {810--837},
 doi = {10.1086/511055}
}

@misc{pereira_revealing_2026,
 author = {Pereira, Olivia R. and Hlavacek-Larrondo, Julie and Reefe, Michael and others},
 title = {Revealing Hidden Excitation in the Core of {NGC} 4696: New Infrared Diagnostic Diagrams with {JWST}},
 year = {2026},
 month = nov,
 eprint = {2611.13116},
 archivePrefix = {arXiv},
 primaryClass = {astro-ph.GA},
 doi = {10.48550/arXiv.2611.13116},
 url = {https://arxiv.org/abs/2611.13116v1},
 note = {arXiv:2611.13116}
}

@article{tielens_interstellar_2008,
 author={Tielens, A. G. G. M.},
 title={Interstellar Polycyclic Aromatic Hydrocarbon Molecules},
 journal={ARA\&A}, year={2008}, volume={46}, pages={289--337},
 doi={10.1146/annurev.astro.46.060407.145211}
}

@article{hollenbach_molecule_1989,
 author = {Hollenbach, David and McKee, Christopher F.},
 title = {Molecule Formation and Infrared Emission in Fast Interstellar Shocks. III. Results for J Shocks in Molecular Clouds},
 journal = {ApJ},
 volume = {342},
 pages = {306--336},
 year = {1989}
}

@article{riffel_jet-driven_2026,
  author = {Riffel, Rogemar A. and Souza-Oliveira, Gabriel L. and Colina, Luis and Alonso-Herrero, Almudena and Bianchin, Marina and Dasyra, Kalliopi M. and Evangelista, Lorenzo and Goold, Kameron and Guillard, Pierre and Riffel, Rogério and Seth, Anil and Storchi-Bergmann, Thaisa and Zakamska, Nadia and Araujo-Santos, Samile and Audibert, Anelise and Bellocchi, Enrica and Campbell, Steph and Combes, Françoise and Costa-Souza, José Henrique and Couto, Guilherme S. and Davies, Richard I. and Mellos, Maitê S. Z. de and Díaz-Santos, Tanio and Donnan, Fergus R. and García-Bernete, Ismael and García-Burillo, Santiago and Muñoz, Laura Hermosa and Hicks, Erin K. S. and Labiano, Alvaro and Lopez-Rodriguez, Enrique and Mainieri, Vincenzo and Packham, Christopher and Santaella, Miguel Pereira and Almeida, Cristina Ramos and Vieira, Lucas Ramos and Ricci, Claudio and U, Vivian},
  title = {{Jet-driven shocks and turbulence in radio-loud active galactic nuclei observed with JWST MIRI/MRS}},
  journal = {A\&A},
  year = {2026},
  volume = {710},
  pages = {A231},
  doi = {10.1051/0004-6361/202659627},
  url = {https://doi.org/10.1051/0004-6361/202659627},
}

@article{sebastian_filamentary_2019,
  author = {Sebastian, Biny and Kharb, P. and O'Dea, C. P. and Colbert, E. J. M. and Baum, S. A.},
  title = {{The Filamentary Radio Lobes of the Seyfert-Starburst Composite Galaxy NGC 3079}},
  journal = {ApJ},
  year = {2019},
  volume = {883},
  pages = {189},
  doi = {10.3847/1538-4357/ab371a},
  url = {https://doi.org/10.3847/1538-4357/ab371a},
}

@article{ghosh_structures_2025,
  author = {Ghosh, Salmoli and Kharb, Preeti and Sebastian, Biny and Gallimore, Jack and Pasetto, Alice and O'Dea, Christopher P. and Heckman, Timothy and Baum, Stefi A.},
  title = {{Magnetic Field Structures In and Around Seyfert Galaxy Outflows}},
  journal = {ApJ},
  year = {2025},
  volume = {982},
  pages = {141},
  doi = {10.3847/1538-4357/adae05},
  url = {https://doi.org/10.3847/1538-4357/adae05},
  number = {2},
}

@article{ghosh_lobes_2025,
  author = {Ghosh, Salmoli and Kharb, Preeti and Sajjanhar, Esha and Pasetto, Alice and Sebastian, Biny},
  title = {{Magnetic Field in the Lobes of the Seyfert Galaxy NGC 3516: Suggestions of a Helical Field}},
  journal = {ApJ},
  year = {2025},
  volume = {989},
  pages = {40},
  doi = {10.3847/1538-4357/ade98d},
  url = {https://doi.org/10.3847/1538-4357/ade98d},
  number = {1},
}

@article{venturi_magnum_2021,
  author = {Venturi, G. and Cresci, G. and Marconi, A. and Mingozzi, M. and Nardini, E. and Carniani, S. and Mannucci, F. and Marasco, A. and Maiolino, R. and Perna, M. and Treister, E. and Bland-Hawthorn, J. and Gallimore, J.},
  title = {{MAGNUM survey: Compact jets causing large turmoil in galaxies. Enhanced line widths perpendicular to radio jets as tracers of jet-ISM interaction}},
  journal = {A\&A},
  year = {2021},
  volume = {648},
  pages = {A17},
  doi = {10.1051/0004-6361/202039869},
  url = {https://doi.org/10.1051/0004-6361/202039869},
}

@article{girdhar_quasar_2022,
  author = {Girdhar, A. and Harrison, C. M. and Mainieri, V. and Bittner, A. and Costa, T. and Kharb, P. and Mukherjee, D. and Arrigoni Battaia, F. and Alexander, D. M. and Calistro Rivera, G. and Circosta, C. and De Breuck, C. and Edge, A. C. and Farina, E. P. and Kakkad, D. and Lansbury, G. B. and Molyneux, S. J. and Mullaney, J. R. and Silpa, S. and Thomson, A. P. and Ward, S. R.},
  title = {{Quasar feedback survey: multiphase outflows, turbulence, and evidence for feedback caused by low power radio jets inclined into the galaxy disc}},
  journal = {MNRAS},
  year = {2022},
  volume = {512},
  pages = {1608--1628},
  doi = {10.1093/mnras/stac073},
  url = {https://doi.org/10.1093/mnras/stac073},
}

@article{audibert_jet-induced_2023,
  author = {Audibert, A. and Ramos Almeida, C. and García-Burillo, S. and Combes, F. and Bischetti, M. and Meenakshi, M. and Mukherjee, D. and Bicknell, G. and Wagner, A. Y.},
  title = {{Jet-induced molecular gas excitation and turbulence in the Teacup}},
  journal = {A\&A},
  year = {2023},
  volume = {671},
  pages = {L12},
  doi = {10.1051/0004-6361/202345964},
  url = {https://doi.org/10.1051/0004-6361/202345964},
}

@article{peeters_pdrs4all_2024,
  author = {Peeters, Els and Habart, Emilie and Berné, Olivier and Sidhu, Ameek and Chown, Ryan and Putte, Dries Van De and Trahin, Boris and Schroetter, Ilane and Canin, Amélie and Alarcón, Felipe and Schefter, Bethany and Khan, Baria and Pasquini, Sofia and Tielens, Alexander G. G. M. and Wolfire, Mark G. and Dartois, Emmanuel and Goicoechea, Javier R. and Maragkoudakis, Alexandros and Onaka, Takashi and Pound, Marc W. and Vicente, Sílvia and Abergel, Alain and Bergin, Edwin A. and Bernard-Salas, Jeronimo and Boersma, Christiaan and Bron, Emeric and Cami, Jan and Cuadrado, Sara and Dicken, Daniel and Elyajouri, Meriem and Fuente, Asunción and Gordon, Karl D. and Issa, Lina and Joblin, Christine and Kannavou, Olga and Lacinbala, Ozan and Languignon, David and Gal, Romane Le and Meshaka, Raphael and Okada, Yoko and Robberto, Massimo and Röllig, Markus and Schirmer, Thiébaut and Tabone, Benoit and Zannese, Marion and Aleman, Isabel and Allamandola, Louis and Auchettl, Rebecca and Baratta, Giuseppe Antonio and Bejaoui, Salma and Bera, Partha P. and Black, John H. and Boulanger, Francois and Bouwman, Jordy and Brandl, Bernhard and Brechignac, Philippe and Brünken, Sandra and Buragohain, Mridusmita and Burkhardt, Andrew and Candian, Alessandra and Cazaux, Stéphanie and Cernicharo, Jose and Chabot, Marin and Chakraborty, Shubhadip and Champion, Jason and Colgan, Sean W. J. and Cooke, Ilsa R. and Coutens, Audrey and Cox, Nick L. J. and Demyk, Karine and Meyer, Jennifer Donovan and Foschino, Sacha and García-Lario, Pedro and Gerin, Maryvonne and Gottlieb, Carl A. and Guillard, Pierre and Gusdorf, Antoine and Hartigan, Patrick and He, Jinhua and Herbst, Eric and Hornekaer, Liv and Jäger, Cornelia and Janot-Pacheco, Eduardo and Kaufman, Michael and Kendrew, Sarah and Kirsanova, Maria S. and Klaassen, Pamela and Kwok, Sun and Labiano, Álvaro and Lai, Thomas S.-Y. and Lee, Timothy J. and Lefloch, Bertrand and Petit, Franck Le and Li, Aigen and Linz, Hendrik and Mackie, Cameron J. and Madden, Suzanne C. and Mascetti, Joëlle and McGuire, Brett A. and Merino, Pablo and Micelotta, Elisabetta R. and Misselt, Karl and Morse, Jon A. and Mulas, Giacomo and Neelamkodan, Naslim and Ohsawa, Ryou and Paladini, Roberta and Palumbo, Maria Elisabetta and Pathak, Amit and Pendleton, Yvonne J. and Petrignani, Annemieke and Pino, Thomas and Puga, Elena and Rangwala, Naseem and Rapacioli, Mathias and Ricca, Alessandra and Roman-Duval, Julia and Roser, Joseph and Roueff, Evelyne and Rouillé, Gaël and Salama, Farid and Sales, Dinalva A. and Sandstrom, Karin and Sarre, Peter and Sciamma-O’Brien, Ella and Sellgren, Kris and Shenoy, Sachindev S. and Teyssier, David and Thomas, Richard D. and Togi, Aditya and Verstraete, Laurent and Witt, Adolf N. and Wootten, Alwyn and Ysard, Nathalie and Zettergren, Henning and Zhang, Yong and Zhang, Ziwei E. and Zhen, Junfeng},
  title = {{PDRs4All} -- {III}. {JWST}'s {NIR} spectroscopic view of the {Orion Bar}},
  journal = {Astronomy \& Astrophysics},
  volume = {685},
  pages = {A74},
  year = {2024},
  doi = {10.1051/0004-6361/202348244},
  url = {https://www.aanda.org/articles/aa/abs/2024/05/aa48244-23/aa48244-23.html}
}

@article{fabian_hst_2016,
    author = {Fabian, A. C. and Walker, S. A. and Russell, H. R. and Pinto, C. and Canning, R. E. A. and Salom{\'e}, P. and Sanders, J. S. and Taylor, G. B. and Zweibel, E. G. and Conselice, C. J. and Combes, F. and Crawford, C. S. and Ferland, G. J. and Gallagher, III, J. S. and Hatch, N. A. and Johnstone, R. M. and Reynolds, C. S.},
    title = {{HST} imaging of the dusty filaments and nucleus swirl in {NGC} 4696 at the centre of the Centaurus Cluster},
    journal = {Monthly Notices of the Royal Astronomical Society},
    year = {2016},
    volume = {461},
    pages = {922--928},
    doi = {10.1093/mnras/stw1350},
}

@article{li_direct_2020,
	title = {Direct {Detection} of {Black} {Hole}-driven {Turbulence} in the {Centers} of {Galaxy} {Clusters}},
	volume = {889},
	url = {https://doi.org/10.3847/2041-8213/ab65c7},
	doi = {10.3847/2041-8213/ab65c7},
	number = {1},
	journal = {The Astrophysical Journal Letters},
	author = {Li, Yuan and Gendron-Marsolais, Marie-Lou and Zhuravleva, Irina and Xu, Siyao and Simionescu, Aurora and Tremblay, Grant R. and Lochhaas, Cassandra and Bryan, Greg L. and Quataert, Eliot and Murray, Norman W. and Boselli, Alessandro and Hlavacek-Larrondo, Julie and Zheng, Yong and Fossati, Matteo and Li, Miao and Emsellem, Eric and Sarzi, Marc and Arzamasskiy, Lev and Vishniac, Ethan T.},
	month = jan,
	year = {2020},
	pages = {L1},
}

@article{beck_nebular_2026,
    author = {Beck, Sara C. and Turner, Jean L. and Zweig, Elm and Black, John H. and Ho, Paul T. P. and Meier, David S. and Silich, Sergiy and Cohen, Daniel P. and Consiglio, S. Michelle and Ferraro, Nicholas G.},
    title = {{JWST} View of the Supernebula in {NGC 5253}. {II}. Nebular Lines},
    journal = {ApJ},
    year = {2026},
    volume = {1011},
    pages = {204},
    doi = {10.3847/1538-4357/ae8519},
}

@article{hunt_ionized_2025,
    author = {Hunt, L. K. and Aloisi, A. and Navarro, M. G. and Rickards Vaught, R. J. and Draine, B. T. and Adamo, A. and Annibali, F. and Calzetti, D. and Brandl, B. and others},
    title = {The Interstellar Medium in {I Zw 18} Seen with {JWST/MIRI}. {I}. Highly Ionized Gas},
    journal = {ApJ},
    year = {2025},
    volume = {992},
    pages = {48},
    doi = {10.3847/1538-4357/adfb69},
}

@article{hunt_molecular_2025,
    author = {Hunt, L. K. and Draine, B. T. and Navarro, M. G. and Aloisi, A. and Rickards Vaught, R. J. and Adamo, A. and Annibali, F. and Calzetti, D. and Hernandez, S. and others},
    title = {The Interstellar Medium in {I Zw 18} Seen with {JWST/MIRI}. {II}. Warm Molecular Hydrogen and Warm Dust},
    journal = {ApJ},
    year = {2025},
    volume = {993},
    pages = {84},
    doi = {10.3847/1538-4357/ae0191},
}

@article{hernandez_m83_2023,
    author = {Hernandez, Svea and Jones, Logan and Smith, Linda J. and Togi, Aditya and Aloisi, Alessandra and Blair, William P. and Hirschauer, Alec S. and Hunt, Leslie K. and James, Bethan L. and Kumari, Nimisha and Mingozzi, Matilde and Ramambason, Lise},
    title = {Dissecting the Mid-infrared Heart of {M83} with {JWST}},
    journal = {ApJ},
    year = {2023},
    doi = {10.3847/1538-4357/acc837},
}

@article{padovani_cosmic_2009,
    author = {Padovani, Marco and Galli, Daniele and Glassgold, Alfred E.},
    title = {Cosmic-ray ionization of molecular clouds},
    journal = {Astronomy and Astrophysics},
    year = {2009},
    volume = {501},
    number = {2},
    pages = {619--631},
    doi = {10.1051/0004-6361/200911794},
}

@article{harrison_kiloparsec-scale_2014,
  author = {Harrison, C. M. and Alexander, D. M. and Mullaney, J. R. and Swinbank, A. M.},
  title = {Kiloparsec-scale outflows are prevalent among luminous {AGN}: outflows and feedback in the context of the overall {AGN} population},
  journal = {Monthly Notices of the Royal Astronomical Society},
  year = {2014},
  volume = {441},
  number = {4},
  pages = {3306--3347},
  doi = {10.1093/mnras/stu515}
}

@article{storey_recombination_1995,
  author = {Storey, P. J. and Hummer, D. G.},
  title = {Recombination line intensities for hydrogenic ions -- IV. Total recombination coefficients and machine-readable tables for Z=1 to 8},
  journal = {MNRAS},
  year = {1995},
  volume = {272},
  pages = {41--48},
  doi = {10.1093/mnras/272.1.41}
}

@article{calzetti_dust_2000,
  author = {Calzetti, Daniela and Armus, Lee and Bohlin, Ralph C. and Kinney, Anne L. and Koornneef, Jan and Storchi-Bergmann, Thaisa},
  title = {The Dust Content and Opacity of Actively Star-forming Galaxies},
  journal = {ApJ},
  year = {2000},
  volume = {533},
  pages = {682--695},
  doi = {10.1086/308692}
}

@article{ingalls_spitzer_2011,
  author = {Ingalls, James G. and Bania, T. M. and Boulanger, Fran{\c{c}}ois and Draine, B. T. and Falgarone, Edith and Hily-Blant, Pierre},
  title = {Spitzer {IRS} Detection of Molecular Hydrogen Rotational Emission toward Translucent Clouds},
  journal = {ApJ},
  year = {2011},
  volume = {743},
  pages = {174},
  doi = {10.1088/0004-637X/743/2/174}
}

@article{bonato_exploring_2014,
  author = {Bonato, M. and Negrello, M. and Cai, Z.-Y. and others},
  title = {Exploring the relationship between black hole accretion and star formation with blind mid-/far-infrared spectroscopic surveys},
  journal = {MNRAS},
  year = {2014},
  volume = {444},
  pages = {3446--3458},
  doi = {10.1093/mnras/stu1657}
}

@article{hardcastle_nature_2012,
  author = {Hardcastle, M. J. and Massaro, F. and Harris, D. E. and O'Dea, C. P. and Siemiginowska, A. and Baum, S. A. and Bianchi, S. and Chiaberge, M. and Morganti, R.},
  title = {The nature of the jet-driven outflow in the radio galaxy {3C 305}},
  journal = {MNRAS},
  year = {2012},
  volume = {424},
  pages = {1774--1789},
  doi = {10.1111/j.1365-2966.2012.21247.x}
}

@article{li_simulating_2012,
  author = {Li, Yuan and Bryan, Greg L.},
  title = {Simulating the Cooling Flow of Cool-core Clusters},
  journal = {ApJ},
  year = {2012},
  volume = {747},
  pages = {26},
  doi = {10.1088/0004-637X/747/1/26}
}

@article{beckmann_dense_2019,
  author = {Beckmann, R. S. and Dubois, Y. and Guillard, P. and Salom{\'e}, P. and Olivares, V. and Polles, F. and Cadiou, C. and Combes, F. and Hamer, S. and Lehnert, M. D. and Pineau des For{\^e}ts, G.},
  title = {Dense gas formation and destruction in a simulated {Perseus}-like galaxy cluster with spin-driven black hole feedback},
  journal = {A\&A},
  year = {2019},
  volume = {631},
  pages = {A60},
  doi = {10.1051/0004-6361/201936188}
}

@article{guo_magnetized_2024,
  author = {Guo, Minghao and Stone, James M. and Quataert, Eliot and Kim, Chang-Goo},
  title = {Magnetized Accretion onto and Feedback from Supermassive Black Holes in Elliptical Galaxies},
  journal = {ApJ},
  year = {2024},
  volume = {973},
  pages = {141},
  doi = {10.3847/1538-4357/ad5fe7}
}

@article{oosterloo_closing_2024,
  author = {Oosterloo, Tom and Morganti, Raffaella and Murthy, Suma},
  title = {Closing the feedback-feeding loop of the radio galaxy {3C 84}},
  journal = {Nature Astronomy},
  year = {2024},
  volume = {8},
  pages = {256--262},
  doi = {10.1038/s41550-023-02138-y}
}

@article{osorno_revisiting_2023,
  author = {Osorno, J. and Nagar, N. and Richtler, T. and Humire, P. and Gebhardt, K. and G{\"u}ltekin, K.},
  title = {Revisiting the black hole mass of {M 87} using {VLT/MUSE} adaptive optics integral field unit data. {I.} Ionized gas kinematics},
  journal = {A\&A},
  year = {2023},
  volume = {679},
  pages = {A37},
  doi = {10.1051/0004-6361/202346549}
}

@article{mccourt_characteristic_2018,
    author = {McCourt, Michael and Oh, S. Peng and O'Leary, Ryan and Madigan, Ann-Marie},
    title = {A characteristic scale for cold gas},
    journal = {Monthly Notices of the Royal Astronomical Society},
    year = {2018},
    volume = {473},
    number = {4},
    pages = {5407--5431},
    doi = {10.1093/mnras/stx2687}
}

@article{farber_multiphase_2023,
    author = {Farber, Ryan J. and Gronke, Max},
    title = {Multiphase fragmentation: molecular shattering},
    journal = {Monthly Notices of the Royal Astronomical Society},
    year = {2023},
    volume = {525},
    number = {2},
    pages = {1839--1847},
    doi = {10.1093/mnras/stad2373}
}

@article{protassov_statistics_2002,
    author = {Protassov, Rostislav and van Dyk, David A. and Connors, Alanna and Kashyap, Vinay L. and Siemiginowska, Aneta},
    title = {Statistics, Handle with Care: Detecting Multiple Model Components with the Likelihood Ratio Test},
    journal = {ApJ},
    year = {2002},
    volume = {571},
    pages = {545--559},
    doi = {10.1086/339856}
}

@article{le_bourlot_cooling_1999,
    author = {Le Bourlot, J. and Pineau des Forêts, G. and Flower, D. R.},
    title = {The cooling of astrophysical media by {H$_2$}},
    journal = {MNRAS},
    year = {1999},
    volume = {305},
    pages = {802--810},
    doi = {10.1046/j.1365-8711.1999.02497.x}
}

@article{lyutikov_draping_2006,
	author = {Lyutikov, M.},
	title = {Magnetic draping of merging cores and radio bubbles in clusters of galaxies},
	journal = {Monthly Notices of the Royal Astronomical Society},
	year = {2006},
	volume = {373},
	pages = {73--78},
	doi = {10.1111/j.1365-2966.2006.10835.x},
	number = {1},
}

@article{dursi_draping_2008,
	author = {Dursi, L. J. and Pfrommer, C.},
	title = {Draping of Cluster Magnetic Fields over Bullets and Bubbles-Morphology and Dynamic Effects},
	journal = {\apj},
	year = {2008},
	volume = {677},
	pages = {993--1018},
	doi = {10.1086/529371},
}

@article{fruscione_ciao_2026,
	author = {Fruscione, Antonella and McDowell, Jonathan C. and Burke, Douglas J. and Cresitello-Dittmar, Mark and Evans, Ian N. and Evans, Janet D. and Glotfelty, Kenny and G{\"u}nther, Hans Moritz and Huenemoerder, David and Joye, William and Lee, Nicholas P. and McLaughlin, Warren and Miller, Joseph B. and Nynka, Melania and Principe, David A. and Siemiginowska, Aneta},
	title = {{CIAO}: {Chandra}'s Data Analysis System for {X-Ray} Astronomy and Beyond},
	journal = {ApJ},
	year = {2026},
	volume = {1005},
	pages = {116},
	doi = {10.3847/1538-4357/ae6db4},
	number = {1},
}

@article{fisher_molecular_2013,
	title = {The Molecular Gas Density in Galaxy Centers and How It Connects to Bulges},
	author = {Fisher, David B. and Bolatto, Alberto and Drory, Niv and Combes, Fran{\c{c}}oise and Blitz, Leo and Wong, Tony},
	journal = {The Astrophysical Journal},
	volume = {764},
	number = {2},
	pages = {174},
	year = {2013},
	doi = {10.1088/0004-637X/764/2/174},
}

@article{lanz_star_2016,
	title = {Star Formation Suppression Due to Jet Feedback in Radio Galaxies with Shocked Warm Molecular Gas},
	author = {Lanz, Lauranne and Ogle, Patrick M. and Alatalo, Katherine and Appleton, Philip N.},
	journal = {The Astrophysical Journal},
	volume = {826},
	number = {1},
	pages = {29},
	year = {2016},
	doi = {10.3847/0004-637X/826/1/29},
}

@article{querejeta_stellar_2021,
	title = {Stellar structures, molecular gas, and star formation across the {PHANGS} sample of nearby galaxies},
	author = {Querejeta, M. and Schinnerer, E. and Meidt, S. and Sun, J. and Leroy, A. K. and Emsellem, E. and Klessen, R. S. and Mu{\~n}oz-Mateos, J. C. and Salo, H. and Laurikainen, E. and Be{\v{s}}li{\'c}, I. and Blanc, G. A. and Chevance, M. and Dale, D. A. and Eibensteiner, C. and Faesi, C. and Garc{\'i}a-Rodr{\'i}guez, A. and Glover, S. C. O. and Grasha, K. and Henshaw, J. and Herrera, C. and Hughes, A. and Kreckel, K. and Kruijssen, J. M. D. and Liu, D. and Murphy, E. J. and Pan, H.-A. and Pety, J. and Razza, A. and Rosolowsky, E. and Saito, T. and Schruba, A. and Usero, A. and Watkins, E. J. and Williams, T. G.},
	journal = {Astronomy \& Astrophysics},
	volume = {656},
	pages = {A133},
	year = {2021},
	doi = {10.1051/0004-6361/202140695},
}

@article{chown_polycyclic_2025,
  author = {Chown, Ryan and Leroy, Adam K. and Sandstrom, Karin and Chastenet, J{\'e}r{\'e}my
    and Sutter, Jessica and Koch, Eric W. and Koziol, Hannah B. and Neumann, Lukas
    and Sun, Jiayi and Williams, Thomas G. and Baron, Dalya and Anand, Gagandeep S.
    and Barnes, Ashley T. and Bazzi, Zein and Belfiore, Francesco and Bigiel, Frank
    and Bolatto, Alberto and Boquien, M{\'e}d{\'e}ric and Cao, Yixian and Chevance, M{\'e}lanie
    and Colombo, Dario and Dale, Daniel A. and den Brok, Jakob and Egorov, Oleg V.
    and Eibensteiner, Cosima and Emsellem, Eric and Hassani, Hamid and Henshaw, Jonathan D.
    and He, Hao and Kim, Jaeyeon and Klessen, Ralf S. and Kreckel, Kathryn and Larson, Kirsten L.
    and Lee, Janice C. and Meidt, Sharon E. and Murphy, Eric J. and Oakes, Elias K.
    and Ostriker, Eve C. and Pan, Hsi An and Pathak, Debosmita and Rosolowsky, Erik
    and Sarbadhicary, Sumit K. and Schinnerer, Eva and Teng, Yu-Hsuan and Thilker, David A.
    and Weinbeck, Tony D. and Watkins, Elizabeth J.},
  title = {Polycyclic Aromatic Hydrocarbon and {CO}(2--1) Emission at 50--150 pc Scales in 70 Nearby Galaxies},
  journal = {ApJ},
  year = {2025},
  volume = {983},
  number = {1},
  pages = {64},
  doi = {10.3847/1538-4357/adbd40}
}

@article{donahue_baryon_2022,
    author = {Donahue, Megan and Voit, G. Mark},
    title = {Baryon cycles in the biggest galaxies},
    journal = {Physics Reports},
    year = {2022},
    volume = {973},
    pages = {1--109},
    doi = {10.1016/j.physrep.2022.04.005},
    eprint = {2204.08099},
    archiveprefix = {arXiv},
    primaryclass = {astro-ph.GA},
}

@article{voit_self-irradiated_1990,
    author = {Voit, G. M. and Donahue, Megan},
    title = {Self-irradiated cooling condensations: The source of the optical line emission from cooling flows},
    journal = {The Astrophysical Journal Letters},
    year = {1990},
    volume = {360},
    pages = {L15},
    doi = {10.1086/185801},
}

@article{donahue_photoionization_1991,
    author = {Donahue, Megan and Voit, G. M.},
    title = {A photoionization model for the optical line emission from cooling flows},
    journal = {The Astrophysical Journal},
    year = {1991},
    volume = {381},
    pages = {361},
    doi = {10.1086/170659},
}

\onecolumn
\appendix

\makeatletter
\newenvironment{appendixfigure}{%
  \par\medskip\noindent\begin{minipage}{\linewidth}%
  \def\@captype{figure}\let\@makecaption\SFB@makefigurecaption
}{\end{minipage}\par\medskip}
\newenvironment{appendixtable}{%
  \par\medskip\noindent\begin{minipage}{\linewidth}%
  \def\@captype{table}\let\@makecaption\SFB@maketablecaption
  \small
}{\end{minipage}\par\medskip}
\makeatother

\section{MIRI Data Quality}

\subsection{The 2023 MIRI background artifact} \label{app:miri_artifact}

The 2023 LONG-grating difference image shows a broad excess on the Channel 3 side, in the upper-right corner of the MIRIFULONG detector (Figure \ref{fig:miri_artifact}). The excess weakened in the $\sim$12 minutes between the first and last background exposures in that sequence. The same comparison in 2024 shows no comparable feature.

\begin{appendixfigure}
    \centering
    \includegraphics[width=\textwidth]{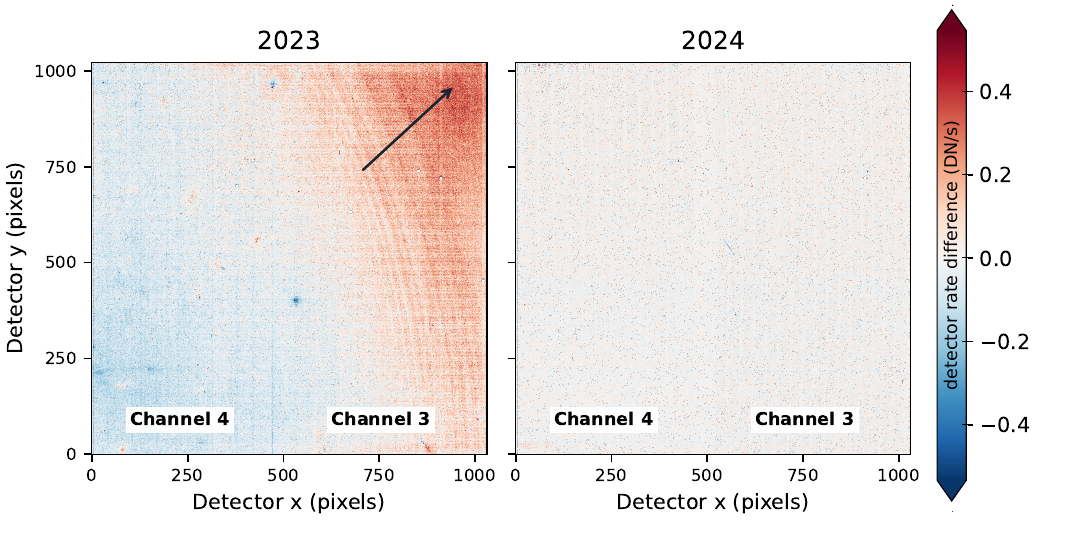}
\caption{Difference images of MIRI LONG-grating background exposures. For each visit, we subtract the exposure at dither position 4 from the exposure at position 1. The arrow marks the upper-right excess in 2023.}
    \label{fig:miri_artifact}
\end{appendixfigure}

\subsection{Excluding the Channel 4 LONG sub-band} \label{app:ch4long}

After continuum subtraction, the rms scatter in line-free channels rises from 2.0 mJy in Channel 4 MEDIUM to 23.9 mJy in LONG, about 23 times the median pipeline uncertainty in LONG (Figure \ref{appfig:ch4long}). The residual oscillations grow toward longer wavelengths and are strongest near 26 \micron\ in the rest frame.

\begin{appendixfigure}
    \centering
    \includegraphics[width=\textwidth]{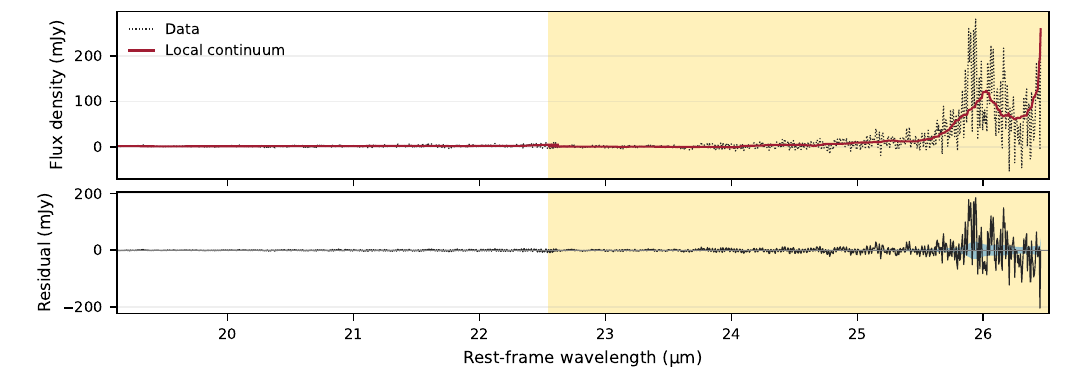}
    \caption{Channel 4 MEDIUM and LONG spectra extracted from the Stage 3 cubes in the total aperture. The red curve estimates the local continuum at each wavelength as the median flux in a window of 61 spectral channels centered on that wavelength. The lower panel shows the residuals after subtracting this continuum, with the propagated $\pm1\sigma$ pipeline uncertainty in blue. Pale yellow marks the excluded LONG sub-band.}
    \label{appfig:ch4long}
\end{appendixfigure}

\clearpage

\section{Line Measurements}
\label{app:line_fluxes}

\subsection{Matched-aperture line measurements}

Tables \ref{tab:h2_total} and \ref{tab:ionized_lines} report the molecular and ionized-line measurements from the same six apertures, allowing us to compare regional line ratios and excitation. The notes specify the extinction corrections, component choices, and blends that require an inferred contribution.
\begingroup
\small
\setlength{\tabcolsep}{2.1pt}
\renewcommand{\arraystretch}{1.05}

\begin{longtable}{@{}lllrrrcrrrrrr@{}}
\caption{\htwo\ line fluxes in the total and regional apertures defined in Figure \ref{fig:extraction_apertures}.}\label{tab:h2_total} \\
\hline
$v_u$--$v_l$ & Transition & Line & $\lambda_{\rm rest}$ & $E_u/k_B$ & $A$ & $N_{\rm comp}$ & Total & Nucleus & Northern lobe & Eastern knot & Western knot & Faint \\
 &  &  & ($\micron$) & (K) & (s$^{-1}$) &  & \multicolumn{6}{c}{Flux ($10^{-17}$ erg s$^{-1}$ cm$^{-2}$)} \\
\hline
\endfirsthead
\multicolumn{13}{c}{Table \thetable\ -- continued} \\
\hline
$v_u$--$v_l$ & Transition & Line & $\lambda_{\rm rest}$ & $E_u/k_B$ & $A$ & $N_{\rm comp}$ & Total & Nucleus & Northern lobe & Eastern knot & Western knot & Faint \\
 &  &  & ($\micron$) & (K) & (s$^{-1}$) &  & \multicolumn{6}{c}{Flux ($10^{-17}$ erg s$^{-1}$ cm$^{-2}$)} \\
\hline
\endhead
$0-0$ & $J=3-1$ & S(1) & 17.0348 & 1015.1 & $4.76\times10^{-10}$ & 1 & 1916.2 (10.8) & 633.9 (2.6) & 499.8 (6.5) & 465.5 (1.9) & 190.6 (2.3) & 33.9 (0.5) \\*
 &  &  &  &  &  & 2 & 1950.1 (28.1) & 640.1 (4.4) & 527.8 (11.8) & 467.6 (19.0) & 193.1 (7.1) & 34.0 (3.4) \\
\addlinespace[1.4pt]
 & $J=4-2$ & S(2) & 12.2786 & 1681.6 & $2.76\times10^{-9}$ & 1 & 1274.5 (7.3) & 481.8 (1.6) & 306.6 (4.2) & 339.7 (2.0) & 115.9 (0.3) & 17.9 (0.4) \\*
 &  &  &  &  &  & 2 & 1300.9 (15.9) & 484.7 (2.2) & 332.1 (6.5) & 343.1 (14.2) & 121.4 (1.6) & 17.8 (1.7) \\*
 &  & S(2)\textsuperscript{\ensuremath{\dagger}} &  &  &  & 1 & 1371.9 (22.0) & 506.5 (3.7) & 304.5 (10.2) & 367.9 (8.0) & 116.5 (1.1) & 18.0 (0.8) \\*
 &  &  &  &  &  & 2 &  & 500.3 (27.5) & 333.1 (16.4) & 372.1 (77.6) & 121.8 (8.4) &  \\
\addlinespace[1.4pt]
 & $J=5-3$ & S(3) & 9.6649 & 2503.7 & $9.84\times10^{-9}$ & 1 & 3995.6 (36.6) & 1754.9 (8.6) & 944.7 (24.8) & 1102.4 (15.7) & 398.8 (0.7) & 51.2 (2.0) \\*
 &  &  &  &  &  & 2 & 4052.4 (70.9) & 1757.2 (12.8) & 1015.0 (39.9) & 1119.1 (51.9) & 417.9 (4.5) & 56.9 (4.9) \\
\addlinespace[1.4pt]
 & $J=6-4$ & S(4) & 8.0251 & 3474.5 & $2.64\times10^{-8}$ & 1 & 1111.9 (12.6) & 479.5 (2.6) & 236.1 (4.0) & 326.2 (7.5) & 118.1 (4.5) & 12.0 (0.9) \\*
 &  &  &  &  &  & 2 & 1125.5 (20.8) & 486.1 (9.7) & 253.0 (7.2) & 332.2 (25.7) & 121.9 (9.6) &  \\
\addlinespace[1.4pt]
 & $J=7-5$ & S(5) & 6.9095 & 4586.1 & $5.88\times10^{-8}$ & 1 & 2380.4 (17.0) & 1065.7 (4.5) & 512.6 (6.5) & 692.4 (6.2) & 229.6 (10.4) & 19.1 (2.0) \\*
 &  &  &  &  &  & 2 & 2404.8 (32.2) & 1089.4 (10.5) & 548.6 (11.8) & 709.1 (23.5) &  & 19.9 (2.5) \\
\addlinespace[1.4pt]
 & $J=8-6$ & S(6) & 6.1086 & 5829.8 & $1.14\times10^{-7}$ & 1 & 544.2 (8.0) & 249.6 (3.0) & 114.6 (3.4) & 157.6 (6.8) & 60.7 (1.5) & \nodata \\*
 &  &  &  &  &  & 2 & 552.2 (15.6) & 250.7 (9.8) & 119.5 (9.5) &  &  &  \\
\addlinespace[1.4pt]
 & $J=9-7$ & S(7) & 5.5112 & 7196.7 & $2.00\times10^{-7}$ & 1 & 1184.0 (17.9) & 538.7 (3.4) & 248.9 (9.3) & 320.6 (9.6) & 114.8 (8.1) &  \\*
 &  &  &  &  &  & 2 & 1201.0 (34.2) & 548.6 (22.8) & 262.2 (22.6) &  &  & 39.8 (4.9)\textsuperscript{*} \\
\addlinespace[1.4pt]
 & $J=10-8$ & S(8) & 5.0531 & 8677.1 & $3.24\times10^{-7}$ & 1 & 244.4 (8.4) & 115.2 (1.8) & 50.6 (3.6) & 70.9 (5.1) & \nodata & \nodata \\*
 &  &  &  &  &  & 2 & 245.4 (13.7) & 119.4 (7.7) & 52.4 (6.8) &  &  &  \\
\addlinespace[1.4pt]
 & $J=11-9$ & S(9) & 4.6947 & 10261.4 & $4.90\times10^{-7}$ & 1 & 494.6 (6.0) & 236.1 (2.1) & 104.1 (2.5) & 144.3 (2.6) & 45.3 (1.9) & \nodata \\*
 &  &  &  &  &  & 2 & 497.9 (12.4) & 237.7 (11.8) & 108.5 (8.8) &  &  &  \\
\specialrule{0.12pt}{0.6pt}{4.5pt}
$1-0$ & $J=3-1$ & S(1) & 2.1218 & 6951.3 & $3.5\times10^{-7}$ & 1 & 888.1 (1.1) & 308.9 (0.4) & 193.1 (0.5) & 219.1 (0.4) & 80.7 (0.3) & 12.1 (0.2) \\*
 &  &  &  &  &  & 2 & 907.1 (3.7) & 322.9 (1.6) & 210.1 (1.6) & 225.4 (2.0) &  & 12.5 (0.5) \\
\addlinespace[1.4pt]
 & $J=4-2$ & S(2) & 2.0338 & 7584.3 & $4.0\times10^{-7}$ & 1 & 347.0 (0.9) & 119.6 (0.4) & 76.5 (0.3) & 83.8 (0.3) & 33.8 (0.3) & 3.6 (0.2) \\*
 &  &  &  &  &  & 2 & 355.1 (2.2) & 130.4 (1.3) & 84.6 (0.9) & 86.9 (1.0) & 36.4 (0.6) &  \\
\addlinespace[1.4pt]
 & $J=5-3$ & S(3) & 1.9576 & 8364.9 & $4.2\times10^{-7}$ & 1 & 950.7 (1.3) & 324.1 (0.6) & 208.6 (0.6) & 229.3 (0.5) & 89.8 (0.3) & 12.5 (0.3) \\*
 &  &  &  &  &  & 2 & 969.2 (4.1) & 342.0 (1.7) & 229.5 (1.8) & 237.7 (2.1) & 99.5 (0.5) & 13.5 (0.7) \\
\addlinespace[1.4pt]
 & $J=6-4$ & S(4) & 1.8919 & 9286.4 & $4.2\times10^{-7}$ & 1 & 300.2 (1.3) & 101.0 (0.5) & 66.0 (0.5) & 69.5 (0.3) & 24.5 (0.3) & 4.0 (0.2)\textsuperscript{*} \\*
 &  &  &  &  &  & 2 & 310.9 (3.1) & 105.9 (2.2) & 76.1 (1.5) & 72.4 (1.0) &  &  \\
\addlinespace[1.4pt]
 & $J=7-5$ & S(5) & 1.8358 & 10341.2 & $3.9\times10^{-7}$ & 1 & 614.5 (1.9) & 201.7 (0.6) & 132.6 (0.5) & 148.1 (0.4) & 56.9 (0.3) & 10.2 (0.3)\textsuperscript{*} \\*
 &  &  &  &  &  & 2 & 623.4 (4.5) & 195.6 (1.5) & 143.3 (1.4) & 153.5 (1.6) &  & 16.7 (0.8)\textsuperscript{*} \\
\addlinespace[1.4pt]
 & $J=8-6$ & S(6) & 1.7880 & 11521.1 & $3.5\times10^{-7}$ & 1 & 138.3 (1.2) & 45.9 (0.6) & 31.1 (0.5) & 35.7 (0.3) & 12.1 (0.2) & 2.5 (0.2) \\*
 &  &  &  &  &  & 2 & 141.0 (2.6) &  & 32.6 (1.2) & 36.4 (0.9) &  &  \\
\addlinespace[1.4pt]
 & $J=9-7$ & S(7) & 1.7480 & 12817.3 & $3.0\times10^{-7}$ & 1 & 291.3 (1.5) & 99.4 (0.5) & 61.0 (0.5) & 70.9 (0.4) & 28.4 (0.3) & 3.3 (0.3) \\*
 &  &  &  &  &  & 2 & 297.9 (3.3) & 112.2 (1.5) & 68.2 (1.2) & 74.7 (1.2) & 42.1 (0.8) &  \\
\addlinespace[1.4pt]
 & $J=10-8$ & S(8) & 1.7147 & 14220.5 & $2.3\times10^{-7}$ & 1 & 82.8 (1.3) & 28.0 (0.4) & 14.6 (0.4) & 18.9 (0.3) & 7.8 (0.3) & \nodata \\*
 &  &  &  &  &  & 2 & 86.6 (2.7) & 33.9 (1.2) & 16.1 (1.0) & 21.0 (0.9) & 9.2 (0.7) &  \\
\addlinespace[1.4pt]
 & $J=11-9$ & S(9) & 1.6877 & 15721.5 & $1.7\times10^{-7}$ & 1 & 89.3 (1.5) & 25.2 (0.5) & 22.1 (0.5) & 18.6 (0.4) & 6.7 (0.2) & \nodata \\*
 &  &  &  &  &  & 2 & 90.8 (3.2) & 26.5 (1.5) & 26.1 (1.3) & 19.2 (1.0) & 10.5 (0.8) &  \\
\addlinespace[1.4pt]
 & $J=1-1$ & Q(1) & 2.4066 & 6149.0 & $4.3\times10^{-7}$ & 1 & 599.9 (1.5) & 220.9 (0.6) & 131.4 (0.5) & 154.0 (0.5) & 59.4 (0.3) & 7.5 (0.2) \\*
 &  &  &  &  &  & 2 & 608.8 (3.6) & 226.1 (1.9) & 139.4 (1.3) & 156.1 (1.6) & 58.9 (1.0) &  \\
\addlinespace[1.4pt]
 & $J=2-2$ & Q(2) & 2.4134 & 6471.4 & $3.1\times10^{-7}$ & 1 & 223.5 (1.1) & 82.3 (0.5) & 47.4 (0.4) & 49.8 (0.3) & 20.1 (0.2) & 2.9 (0.2) \\*
 &  &  &  &  &  & 2 & 221.3 (2.5) & 76.1 (2.5) & 48.0 (0.9) & 49.8 (1.0) & 18.6 (1.5) &  \\
\addlinespace[1.4pt]
 & $J=3-3$ & Q(3) & 2.4237 & 6951.3 & $2.8\times10^{-7}$ & 1 & 592.0 (1.4) & 215.5 (0.6) & 126.2 (0.5) & 149.6 (0.5) & 58.0 (0.3) & 9.5 (0.2) \\*
 &  &  &  &  &  & 2 & 604.9 (3.5) & 227.9 (2.0) & 135.4 (1.3) & 152.9 (1.6) & 61.7 (0.9) & 10.6 (0.8) \\
\addlinespace[1.4pt]
 & $J=4-4$ & Q(4) & 2.4375 & 7584.3 & $2.7\times10^{-7}$ & 1 & 167.7 (1.1) & 55.5 (0.5) & 34.4 (0.4) & 43.0 (0.3) & 15.8 (0.2) & 3.8 (0.2)\textsuperscript{*} \\*
 &  &  &  &  &  & 2 & 168.9 (2.4) &  & 34.2 (0.9) & 44.0 (0.9) &  & 9.0 (0.8)\textsuperscript{*} \\
\addlinespace[1.4pt]
 & $J=5-5$ & Q(5) & 2.4548 & 8364.9 & $2.7\times10^{-7}$ & 1 & 435.2 (1.3) & 155.9 (0.6) & 90.7 (0.5) & 107.8 (0.4) & 43.5 (0.3) & 7.8 (0.2)\textsuperscript{*} \\*
 &  &  &  &  &  & 2 & 446.9 (3.0) & 165.3 (1.5) & 98.4 (1.1) & 110.0 (1.3) & 44.2 (0.6) & 11.5 (0.7)\textsuperscript{*} \\
\addlinespace[1.4pt]
 & $J=6-6$ & Q(6) & 2.4756 & 9286.4 & $2.6\times10^{-7}$ & 1 & 121.7 (1.1) & 40.5 (0.4) & 23.7 (0.4) & 27.5 (0.3) & 14.0 (0.2)\textsuperscript{*} & \nodata \\*
 &  &  &  &  &  & 2 & 127.1 (2.4) & 43.6 (1.3) & 25.5 (1.0) & 27.6 (0.7) & 22.9 (0.6)\textsuperscript{*} &  \\
\addlinespace[1.4pt]
 & $J=7-7$ & Q(7) & 2.5000 & 10341.2 & $2.5\times10^{-7}$ & 1 & 283.5 (1.1) & 98.5 (0.5) & 61.4 (0.4) & 71.4 (0.3) & 26.5 (0.3) & 6.0 (0.2)\textsuperscript{*} \\*
 &  &  &  &  &  & 2 & 294.4 (2.5) & 115.7 (1.4) & 71.0 (1.1) & 75.0 (0.9) & 29.5 (0.7) & 20.1 (0.7)\textsuperscript{*} \\
\addlinespace[1.4pt]
 & $J=8-8$ & Q(8) & 2.5280 & 11521.1 & $2.5\times10^{-7}$ & 1 & 76.2 (1.3) & 26.4 (0.4) & 16.8 (0.5) & 19.3 (0.3) & 8.8 (0.2)\textsuperscript{*} & \nodata \\*
 &  &  &  &  &  & 2 & 81.7 (2.7) & 41.2 (1.3) & 21.7 (1.2) & 20.8 (0.8) & 17.8 (0.6)\textsuperscript{*} &  \\
\addlinespace[1.4pt]
 & $J=9-9$ & Q(9) & 2.5599 & 12817.3 & $2.4\times10^{-7}$ & 1 & 135.7 (2.6) & 51.0 (1.0) & 29.3 (0.7) & 36.1 (0.7) & 15.0 (0.3) & \nodata \\*
 &  &  &  &  &  & 2 & 132.2 (3.7) & 53.6 (2.1) & 28.4 (1.9) & 39.5 (2.3) & 14.3 (1.4) &  \\
\addlinespace[1.4pt]
 & $J=10-10$ & Q(10) & 2.5955 & 14220.5 & $2.4\times10^{-7}$ & 1 & 17.6 (1.2) & 7.2 (0.4)\textsuperscript{*} & \nodata & 4.5 (0.3) & 5.7 (0.2)\textsuperscript{*} & \nodata \\*
 &  &  &  &  &  & 2 & 16.0 (2.5) &  &  & 4.3 (0.8) & 12.2 (1.2)\textsuperscript{*} &  \\
\addlinespace[1.4pt]
 & $J=11-11$ & Q(11) & 2.6351 & 15721.5 & $2.3\times10^{-7}$ & 1 & 67.5 (1.2) & 27.8 (0.4) & 12.8 (0.4) & 15.7 (0.4) & 5.5 (0.2) & \nodata \\*
 &  &  &  &  &  & 2 & 68.5 (2.7) & 27.2 (1.6) & 13.0 (1.2) & 16.3 (1.1) &  &  \\
\addlinespace[1.4pt]
 & $J=13-13$ & Q(13) & 2.7268 & 18979.1 & $2.2\times10^{-7}$ & 1 & 19.5 (1.0) & 8.3 (0.5) & 5.9 (0.3) & 7.0 (0.4) & \nodata & \nodata \\*
 &  &  &  &  &  & 2 & 19.4 (2.4) &  & 5.3 (1.1) & 6.9 (1.2) &  &  \\
\addlinespace[1.4pt]
 & $J=0-2$ & O(2)\textsuperscript{b} & 2.6269 & 5987.0 & $8.5\times10^{-7}$ & 1 & 168.3 (3.5) & 56.4 (1.3) & 37.2 (1.0) & 43.2 (1.2) & 15.4 (0.4) & 1.8 (0.4) \\*
 &  &  &  &  &  & 2 & 172.9 (4.1) &  & 44.2 (2.4) & 41.3 (3.3) & 30.7 (0.7) &  \\
\addlinespace[1.4pt]
 & $J=1-3$ & O(3) & 2.8025 & 6149.0 & $4.2\times10^{-7}$ & 1 & 492.2 (1.4) & 189.0 (0.6) & 107.1 (0.6) & 127.8 (0.6) & 52.0 (0.4) & 3.7 (0.2) \\*
 &  &  &  &  &  & 2 & 502.4 (3.2) & 197.2 (1.4) & 114.4 (1.3) & 130.3 (1.7) & 56.0 (0.8) &  \\
\specialrule{0.12pt}{0.6pt}{4.5pt}
$2-1$ & $J=5-3$ & S(3) & 2.0735 & 13890.2 & $5.8\times10^{-7}$ & 1 & 102.7 (0.8) & 34.5 (0.4) & 23.9 (0.3) & 23.5 (0.3) & 9.7 (0.2) & \nodata \\*
 &  &  &  &  &  & 2 & 107.7 (1.8) & 41.5 (1.4) & 30.4 (0.9) & 24.6 (0.8) & 14.6 (0.9) &  \\
\addlinespace[1.4pt]
 & $J=6-4$ & S(4) & 2.0041 & 14763.5 & $5.6\times10^{-7}$ & 1 & 19.0 (0.9) & 7.7 (0.4) & 4.7 (0.3) & 7.0 (0.3) & 1.9 (0.3) & \nodata \\*
 &  &  &  &  &  & 2 & 16.8 (1.9) &  &  & 6.3 (0.7) &  &  \\
\addlinespace[1.4pt]
 & $J=7-5$ & S(5)\textsuperscript{a} & 1.9449 & 15762.7 & $5.1\times10^{-7}$ & \nodata & 83.6 (2.5) & 33.8 (9.0) & 20.3 (2.9) & 20.8 (3.5) & 6.1 (0.5) & \nodata \\
\addlinespace[1.4pt]
 & $J=8-6$ & S(6) & 1.8948 & 16879.9 & $4.3\times10^{-7}$ & 1 & 33.3 (1.2) & \nodata & 11.8 (0.4) &  & 3.7 (0.2)\textsuperscript{*} & 2.0 (0.2)\textsuperscript{*} \\*
 &  &  &  &  &  & 2 &  &  &  & 4.1 (1.1)\textsuperscript{*} & 10.9 (0.7)\textsuperscript{*} & 12.9 (0.7)\textsuperscript{*} \\
\addlinespace[1.4pt]
 & $J=1-1$ & Q(1) & 2.5510 & 11789.0 & $6.4\times10^{-7}$ & 1 & 90.3 (1.2) & 31.7 (0.4) & 18.6 (0.4) & 21.2 (0.3) & 10.1 (0.2)\textsuperscript{*} & \nodata \\*
 &  &  &  &  &  & 2 & 95.0 (2.7) & 47.1 (1.6) & 23.3 (1.1) & 22.8 (0.9) & 25.6 (0.9)\textsuperscript{*} &  \\
\addlinespace[1.4pt]
 & $J=2-2$ & Q(2) & 2.5585 & 12094.9 & $4.5\times10^{-7}$ & 1 & 53.0 (3.3) & 5.4 (1.0)\textsuperscript{*} & 8.3 (0.7) & 7.1 (1.4) & 3.2 (0.3)\textsuperscript{*} & \nodata \\*
 &  &  &  &  &  & 2 &  &  & 13.2 (2.3) &  &  &  \\
\addlinespace[1.4pt]
 & $J=3-3$ & Q(3) & 2.5698 & 12550.0 & $4.2\times10^{-7}$ & 1 & 83.5 (1.2) & 30.6 (0.4) & 15.3 (0.4) & 19.1 (0.3) & 9.8 (0.2) & \nodata \\*
 &  &  &  &  &  & 2 & 89.2 (2.7) & 34.9 (1.7) & 18.7 (1.1) & 20.2 (0.9) & 16.8 (1.0) &  \\
\addlinespace[1.4pt]
 & $J=4-4$ & Q(4) & 2.5850 & 13150.3 & $4.0\times10^{-7}$ & 1 & 39.0 (1.2) & 14.8 (0.4) & \nodata & 7.3 (0.3) & 7.4 (0.2)\textsuperscript{*} & \nodata \\*
 &  &  &  &  &  & 2 &  & 24.6 (1.3) &  & 8.4 (0.8) & 16.4 (0.8)\textsuperscript{*} &  \\
\addlinespace[1.4pt]
 & $J=5-5$ & Q(5) & 2.6040 & 13890.2 & $3.9\times10^{-7}$ & 1 & 36.4 (1.2) & 16.5 (0.4) & 5.0 (0.3) & 9.2 (0.3) & 6.4 (0.2) & \nodata \\*
 &  &  &  &  &  & 2 & 36.7 (2.6) & 20.7 (1.4) &  & 8.3 (0.9) & 9.3 (1.0) &  \\
\addlinespace[1.4pt]
 & $J=7-7$ & Q(7) & 2.6539 & 15762.7 & $3.8\times10^{-7}$ & 1 & 32.7 (1.2) & 14.1 (0.4) & 5.3 (0.3) & 7.9 (0.4) & 4.5 (0.2) & \nodata \\*
 &  &  &  &  &  & 2 & 32.6 (2.6) & 18.2 (1.2) &  & 7.3 (1.0) & 6.0 (0.6) &  \\
\addlinespace[1.4pt]
 & $J=9-9$ & Q(9) & 2.7201 & 18106.6 & $3.7\times10^{-7}$ & 1 & 22.4 (0.9) & 9.3 (0.8) & 4.6 (0.5) & 6.4 (0.7) & 2.1 (0.3) & \nodata \\*
 &  &  &  &  &  & 2 & 21.8 (2.1) & 11.5 (1.7) &  & 8.3 (1.6) &  &  \\
\addlinespace[1.4pt]
 & $J=0-2$ & O(2) & 2.7862 & 11635.4 & $1.3\times10^{-6}$ & 1 & \nodata & 4.9 (0.3) & 1.7 (0.3) & \nodata & 2.4 (0.2) & \nodata \\*
 &  &  &  &  &  & 2 &  & 6.1 (1.2) &  &  &  &  \\
\specialrule{0.12pt}{0.6pt}{4.5pt}
$3-2$ & $J=7-5$ & S(5) & 2.0656 & 20855.7 & $4.5\times10^{-7}$ & 1 & 41.6 (0.9) & 11.5 (0.3) & 12.6 (0.4) & 7.0 (0.3) & 2.4 (0.2) & \nodata \\*
 &  &  &  &  &  & 2 &  & 10.9 (1.8) &  &  &  &  \\
\addlinespace[1.4pt]
 & $J=1-1$ & Q(1) & 2.7103 & 17097.7 & $6.9\times10^{-7}$ & 1 & \nodata & \nodata & 2.8 (0.3)\textsuperscript{*} & \nodata & \nodata & \nodata \\
\addlinespace[1.4pt]
 & $J=3-3$ & Q(3) & 2.7312 & 17817.9 & $4.5\times10^{-7}$ & 1 & 12.7 (1.0) & 5.5 (0.4) & 3.9 (0.3) & 4.0 (0.4) & 2.3 (0.2) & \nodata \\*
 &  &  &  &  &  & 2 & 12.7 (2.1) &  & 4.7 (1.0) & 4.1 (1.3) &  &  \\
\addlinespace[1.4pt]
 & $J=5-5$ & Q(5) & 2.7693 & 19085.8 & $4.3\times10^{-7}$ & 1 &  & 7.1 (0.3) & 1.8 (0.3) & \nodata & 2.9 (0.2)\textsuperscript{*} & \nodata \\*
 &  &  &  &  &  & 2 & 6.7 (1.9)\textsuperscript{*} & 8.8 (1.4) &  &  & 8.6 (1.2)\textsuperscript{*} &  \\
\hline
\end{longtable}

\par\vspace{2pt}\noindent\parbox{\textwidth}{\footnotesize\textit{Notes.}
Reported fluxes include the LOKI attenuation correction and an additional
$A_V=2.14$ mag screen described in Section \ref{sec:jwstobs}. Observed fluxes and uncertainties will be provided in the machine-readable table.
$N_{\rm comp}$ is the number of Gaussian components in the fit. Where the F-test retains two components, we report the single-Gaussian flux and the summed two-Gaussian flux. Parentheses give $1\sigma$ statistical uncertainties unless
noted. Ellipses indicate S/N $<3$ or no measurement, and asterisks flag fit-sensitive measurements. Level energies and Einstein $A$ coefficients are taken from \citet{roueff_full_2019}.

$^{a}$We subtract the Case B Br$\delta$ flux (Table \ref{tab:ionized_lines}) from the observed blend flux in the adopted F-test fit, then correct the inferred \htwo\ 2--1 S(5) flux for extinction. The uncertainties are added
linearly.

$^{b}$\htwo\ 2--1 Q(6) may contribute to the flux assigned to 1--0 O(2).

\textsuperscript{\ensuremath{\dagger}} Fit using MRS sub-band 3A alone.}
\endgroup

\clearpage
\begingroup
\small
\setlength{\tabcolsep}{3pt}
\renewcommand{\arraystretch}{1.05}

\begin{longtable}{@{}llrrcrrrrrrr@{}}
\caption{Ionized and recombination lines in the total and regional apertures}\label{tab:ionized_lines} \\
\hline
 & Line & $\lambda_{\rm rest}$ & IP & $N_{\rm comp}$ & Total & Nucleus & Northern lobe & Eastern knot & Western knot & Faint & Total $W_{80}$ \\
 &  & ($\micron$) & (eV) &  & \multicolumn{6}{c}{Flux ($10^{-16}$ erg s$^{-1}$ cm$^{-2}$)} & (\kms) \\
\hline
\endfirsthead
\multicolumn{12}{c}{Table \thetable\ -- continued} \\
\hline
 & Line & $\lambda_{\rm rest}$ & IP & $N_{\rm comp}$ & Total & Nucleus & Northern lobe & Eastern knot & Western knot & Faint & Total $W_{80}$ \\
 &  & ($\micron$) & (eV) &  & \multicolumn{6}{c}{Flux ($10^{-16}$ erg s$^{-1}$ cm$^{-2}$)} & (\kms) \\
\hline
\endhead
1 & [Fe II] & 1.6440 & 7.9 & 1 & 66.73 (0.26) & 21.04 (0.09) & 16.43 (0.10) & 13.69 (0.07) & 7.32 (0.07) & 0.34 (0.04) & $737$ \\*
 &  &  &  & 2 & 70.88 (1.71) & 22.65 (0.56) & 17.88 (0.35) & 14.32 (0.41) & 7.75 (0.45) &  & $855$ \\
\addlinespace[1.4pt]
2 & [Fe II] & 1.8099 & \nodata & 1 & 12.61 (0.13) & 4.13 (0.05) & 3.30 (0.05) & 2.56 (0.03) & 1.60 (0.03) & \nodata & $737$ \\*
 &  &  &  & 2 & 11.75 (0.43) & 3.90 (0.16) & 3.38 (0.13) & 2.54 (0.11) & 1.60 (0.11) &  & $623$ \\
\addlinespace[1.4pt]
3 & Pa$\alpha$ & 1.8756 & 13.6 & 1 & 65.74 (0.23) & 19.00 (0.08) & 17.20 (0.08) & 13.26 (0.06) & 6.68 (0.04) & 0.91 (0.03) & $653$ \\*
 &  &  &  & 2 &  & 22.72 (0.31) & 19.75 (0.26) & 14.74 (0.25) &  & 0.97 (0.11) &  \\
\addlinespace[1.4pt]
4 & Br$\delta$\textsuperscript{b} & 1.9451 & \nodata & \nodata & 3.56 (0.01) & 1.23 (0.02) & 1.07 (0.01) & 0.80 (0.01) & 0.362 (0.002) & 0.05 (0.01) & \nodata \\
\addlinespace[1.4pt]
5 & He I\textsuperscript{a} & 2.0587 & \nodata & 1 & 3.27 (0.07) & 0.80 (0.04) & 1.02 (0.03) & 0.59 (0.02) & 0.34 (0.02) & \nodata & $652$ \\
\addlinespace[1.4pt]
6 & Br$\gamma$ & 2.1661 & \nodata & 1 & 5.62 (0.27) & 1.58 (0.08) & 1.40 (0.06) & 1.04 (0.04) & 0.64 (0.03) & \nodata & $653$ \\*
 &  &  &  & 2 &  & 2.02 (0.21) & 1.73 (0.15) & 0.98 (0.10) &  &  &  \\
\addlinespace[1.4pt]
7 & Br$\beta$ & 2.6259 & \nodata & 1 & 8.07 (0.32) & 2.85 (0.12) & 1.91 (0.09) & 1.50 (0.11) & 0.66 (0.04) & \nodata & $653$ \\*
 &  &  &  & 2 &  & 4.28 (0.18) & 1.58 (0.22) & 1.76 (0.22) &  &  &  \\
\specialrule{0.12pt}{0.6pt}{4.5pt}
8 & [Fe II] & 5.3402 & 7.9 & 1 & 78.61 (1.80) & 33.06 (0.39) & 20.81 (1.28) & 19.04 (1.09) & 9.39 (0.23) &  & $617$ \\*
 &  &  &  & 2 & 79.40 (7.07) & 34.27 (2.37) & 20.90 (1.28) &  & 9.55 (1.15) & 1.65 (0.20) & $620$ \\
\addlinespace[1.4pt]
9 & [Ar II] & 6.9853 & 15.8 & 1 & 61.81 (1.09) & 24.00 (0.23) & 14.55 (0.37) & 15.81 (0.30) & 6.73 (0.33) & \nodata & $688$ \\*
 &  &  &  & 2 &  &  & 16.17 (0.83) &  & 7.00 (0.36) &  &  \\
\addlinespace[1.4pt]
10 & Pf$\alpha$ & 7.4599 & \nodata & 1 & 5.41 (0.26) & \nodata & \nodata & 1.82 (0.12) & \nodata & \nodata & $726$ \\*
 &  &  &  & 2 & 5.13 (0.67) &  &  & 2.28 (0.28) &  &  & $705$ \\
\addlinespace[1.4pt]
11 & [Ar III] & 8.9914 & 27.6 & 1 & 8.27 (0.42) & 1.85 (0.12) & 2.80 (0.21) & 1.05 (0.17) & 0.61 (0.10) & \nodata & $519$ \\*
 &  &  &  & 2 & 8.41 (0.49) & 1.96 (0.13) &  &  &  &  & $548$ \\
\addlinespace[1.4pt]
12 & [Ne II] & 12.8135 & 21.6 & 1 & 171.47 (0.93) & 61.97 (0.10) & 43.62 (0.27) & 40.27 (0.25) & 17.31 (0.03) & 2.96 (0.02) & $726$ \\*
 &  &  &  & 2 & 185.83 (1.75) & 70.96 (0.20) & 47.66 (0.58) & 43.51 (0.30) & 17.93 (0.23) & 3.02 (0.06) & $828$ \\
\addlinespace[1.4pt]
13 & [Ne V]\textsuperscript{c} & 14.3217 & \nodata & \nodata & \nodata & $<0.16$ & \nodata & \nodata & \nodata & \nodata & \nodata \\
\addlinespace[1.4pt]
14 & [Cl II] & 14.3678 & 13.0 & 1 & 1.53 (0.12) & 0.57 (0.03) & \nodata & \nodata & \nodata & \nodata & $379$ \\
\addlinespace[1.4pt]
15 & [Ne III] & 15.5551 & 41.0 & 1 & 58.17 (0.95) & 20.49 (0.13) & 14.81 (0.47) & 12.50 (0.20) & 5.86 (0.05) & 0.78 (0.05) & $700$ \\*
 &  &  &  & 2 & 59.93 (3.78) & 22.06 (0.52) & 16.01 (2.04) & 12.73 (1.59) & 6.02 (0.37) &  & $725$ \\
\addlinespace[1.4pt]
16 & [Fe II] & 17.9359 & 7.9 & 1 & 10.05 (0.27) & 3.62 (0.06) & 2.25 (0.13) & 2.60 (0.10) & 1.26 (0.06) &  & $617$ \\*
 &  &  &  & 2 & 11.45 (1.58) & 3.75 (0.31) & 2.39 (0.13) & 3.23 (0.36) & 1.69 (0.38) & 0.66 (0.05) & $834$ \\
\addlinespace[1.4pt]
17 & [S III] & 18.7130 & 23.3 & 1 & 14.35 (0.78) & 4.33 (0.12) & 4.02 (0.31) & 3.15 (0.15) & 2.52 (0.17) & \nodata & $541$ \\
\hline
\end{longtable}
\par\vspace{2pt}\noindent\parbox{\textwidth}{\footnotesize\textit{Notes.} Reported fluxes and upper limits include the LOKI attenuation correction. Observed values will be provided in the machine-readable table. $W_{80}$ is measured from the full fitted profile in the total aperture. Component counts and uncertainties follow Table \ref{tab:h2_total}. Ellipses indicate S/N $<3$ or no measurement. IP is the ionization potential for producing the emitting or recombining ion, taken from the \href{https://physics.nist.gov/PhysRefData/ASD/ionEnergy.html}{NIST Atomic Spectra Database}.

$^{a}$The total-aperture He I fit reaches the imposed width and velocity limits, so its reported flux and width may depend on those limits.

$^{b}$Br$\delta$ is blended with \htwo\ 2--1 S(5). Its flux is predicted from the attenuation-corrected Pa$\alpha$ flux in each aperture using Case B at $T_e=10^4$ K and $n_e=10^3$ cm$^{-3}$ \citep{storey_recombination_1995}. The uncertainty comes solely from the Pa$\alpha$ flux.

$^{c}$We used sub-band 3C to fit the nearby [Cl II] line separately and place a $3\sigma$ upper limit on nuclear [Ne V] within $\pm400$ \kms\ of its expected center.}
\endgroup

\par\bigskip\noindent
\begin{minipage}[t]{0.48\textwidth}
\subsection{Fluxes summed over detected spaxels} \label{app:stack_only}

Summing the detected spaxels recovers additional weak lines, but each transition can sample a different part of the nebula. Table \ref{tab:stack_only} sums the single-component fluxes over spaxels with S/N $\geq3$ and reports lines with at least ten such detections. We also report the [Ne VI] upper limit from the stacked total-aperture spectrum because it constrains the cooling rate (Section \ref{subsec:fountain}). Different lines can select different parts of the nebula, so ratios of these sums would not necessarily compare emission from the same region. We therefore use the matched-aperture measurements in Tables \ref{tab:h2_total} and \ref{tab:ionized_lines} for the line-ratio and excitation analyses.

\begin{appendixtable}
\centering
\caption{Extinction-corrected line fluxes and upper limits summed over detected spaxels.}
\label{tab:stack_only}
\setlength{\tabcolsep}{4pt}
\renewcommand{\arraystretch}{1.05}
\begin{tabular}{@{}lrrr@{}}
\hline
Line & $\lambda_{\rm rest}$ (\micron) & $N_{\rm spax}$ & Flux \\
\hline
H$_2$ 1--0 S(0)\textsuperscript{a} & 2.2233 & 670 & 214.7 \\
\addlinespace[1.4pt]
H$_2$ 3--2 S(3)\textsuperscript{a} & 2.2014 & 236 & 147.7 \\
\addlinespace[1.4pt]
H$_2$ 2--1 S(2)\textsuperscript{a} & 2.1542 & 150 & 18.9 \\
\specialrule{0.12pt}{0.6pt}{4.5pt}
Br$\gamma$\textsuperscript{a} & 2.1661 & 250 & 27.7 \\
\specialrule{0.12pt}{0.6pt}{4.5pt}
Pf$\beta$ & 4.6538 & 31 & 42.4 \\
\addlinespace[1.4pt]
[Ne VI]\textsuperscript{b} & 7.6524 & 992 & $<36$ \\
\hline
\end{tabular}
\par\smallskip\parbox{\columnwidth}{\footnotesize\textit{Notes.}  Reported fluxes are in units of $10^{-17}$ erg s$^{-1}$ cm$^{-2}$. For detections, $N_{\rm spax}$ counts the spaxels with S/N $\geq3$ that contribute to each sum. 

$^{a}$Wavelength coverage is affected by the NIRSpec detector gap.

$^{b}$The $3\sigma$ limit within $\pm400$ \kms\ comes from stacking all usable spaxels in the total aperture.}
\end{appendixtable}

\end{minipage}\hfill
\begin{minipage}[t]{0.48\textwidth}
\subsection{Integrated MRS fluxes by channel}
\label{app:channel_fluxes}

Figure \ref{fig:spitzer_jwst_footprints} shows where the \textit{Spitzer} slit falls on the JWST S(3) map. Table \ref{tab:channel_fluxes} reports the \htwo\ 0--0 S(2) and S(3) fluxes across their MRS channel footprints for comparison with \textit{Spitzer} (Section \ref{subsubsec:distribution}).

\begin{appendixfigure}
\centering
\includegraphics[width=0.93\linewidth]{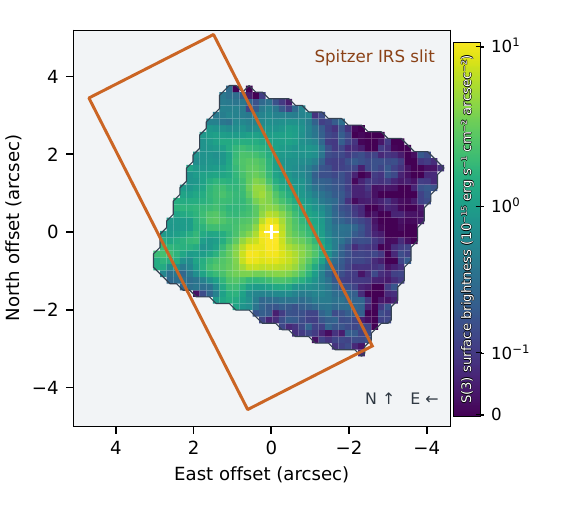}
\caption{The \textit{Spitzer}/IRS extraction aperture (orange, $9\arcsec\times3\farcs6$; \citealt{donahue_pahs_2011}) overlaid on the JWST/MIRI \htwo\ 0--0 S(3) surface brightness map. The white cross marks the radio core.}
\label{fig:spitzer_jwst_footprints}
\end{appendixfigure}

\begin{appendixtable}
\centering
\caption{Observed \htwo\ 0--0 S(2) and S(3) fluxes from the full-channel and native-band MRS spectra.}
\label{tab:channel_fluxes}
\setlength{\tabcolsep}{4pt}
\begin{tabular}{@{}lccr@{}}
\hline
Line & MRS channel or band & $N_{\rm comp}$ & Flux \\
\hline
$\mathrm{H_2}$ 0--0 S(2) & 3 & 1 & $17.15\pm0.30$ \\
 &  & 2 & $20.76\pm0.32$\textsuperscript{a} \\
\addlinespace[1.4pt]
$\mathrm{H_2}$ 0--0 S(2)\textsuperscript{\ensuremath{\dagger}} & 3A & 1 & $14.64^{+0.34}_{-0.33}$ \\
 &  & 2 & $14.95^{+1.40}_{-1.28}$ \\
\addlinespace[1.4pt]
$\mathrm{H_2}$ 0--0 S(3) & 2 & 1 & $40.60^{+1.03}_{-1.00}$ \\
 &  & 2 & $41.25^{+2.39}_{-2.26}$ \\
\hline
\end{tabular}
\par\smallskip
\parbox{\columnwidth}{\footnotesize\textit{Notes.} Reported fluxes and statistical uncertainties are in units of $10^{-15}$ erg s$^{-1}$ cm$^{-2}$. The absolute calibration uncertainty is separately $\sim$6\% \citep{argyriou_jwst_2023}.

\textsuperscript{a} The second Gaussian in the merged Channel 3 S(2) fit reaches the imposed FWHM (2000 \kms) and velocity offset ($-1200$ \kms) limits. The reported flux depends on these limits. In the 3A-only fit, the second Gaussian is confined to the line core, suggesting a continuum mismatch near the 3A/3B boundary.

\textsuperscript{\ensuremath{\dagger}} Fit using MRS sub-band 3A alone.}
\end{appendixtable}

\end{minipage}

\clearpage

\section{Emission-Line Maps and Stellar Kinematics}

\subsection{Maps of Warm Molecular H$_2$ emission} \label{app:h2_atlas}

We present intensity, velocity, and line-width maps for rotational and ro-vibrational \htwo\ transitions with at least one group of 40 edge-connected spaxels at S/N $\geq 3$. For display, we mask groups of fewer than five connected spaxels in each map.

\begin{appendixfigure}
    \centering
    \includegraphics[width=\textwidth,height=.88\textheight,keepaspectratio]{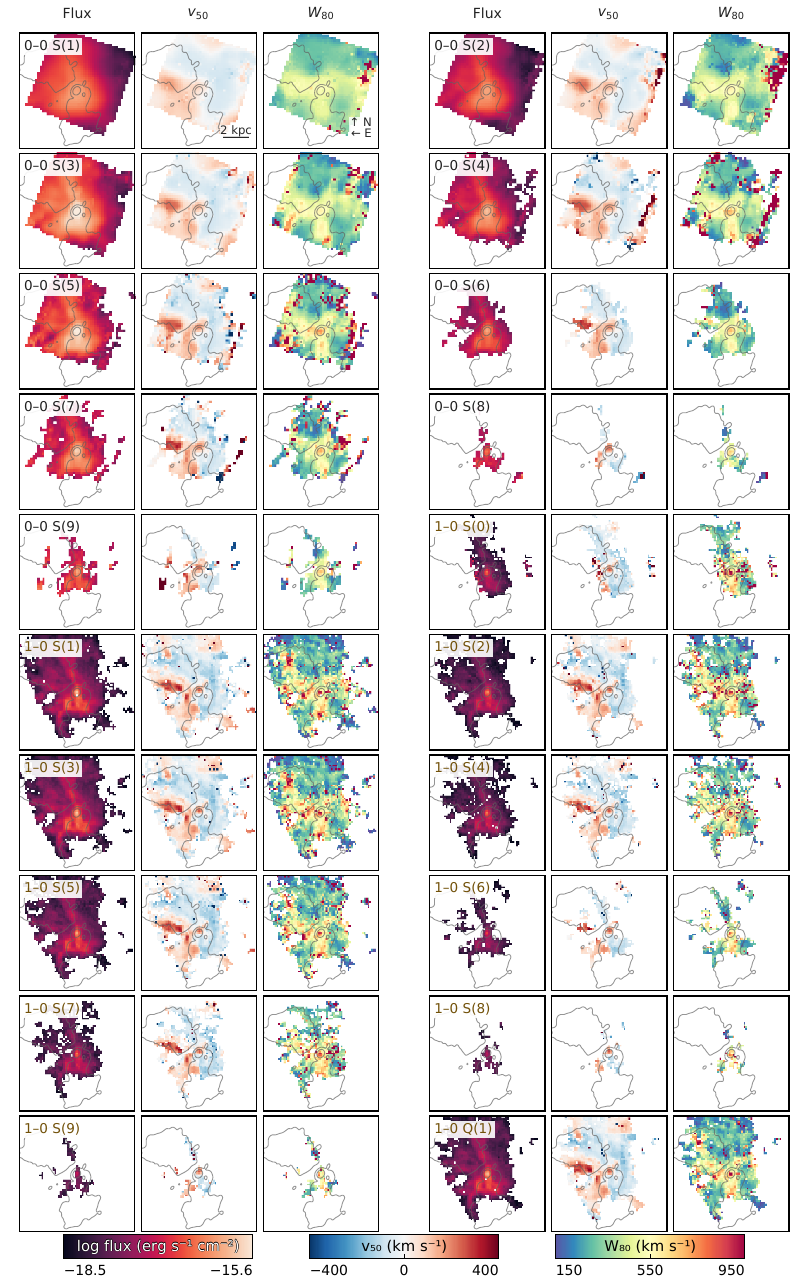}
    \caption{Integrated flux (left), median velocity $v_{50}$ (center), and line width $W_{80}$ (right) for each \htwo\ transition. Label colors identify the vibrational band.}
    \label{appfig:h2_atlas}
\end{appendixfigure}

\clearpage

\begin{appendixfigure}
    \centering
    \includegraphics[width=\textwidth,height=.962\textheight,keepaspectratio]{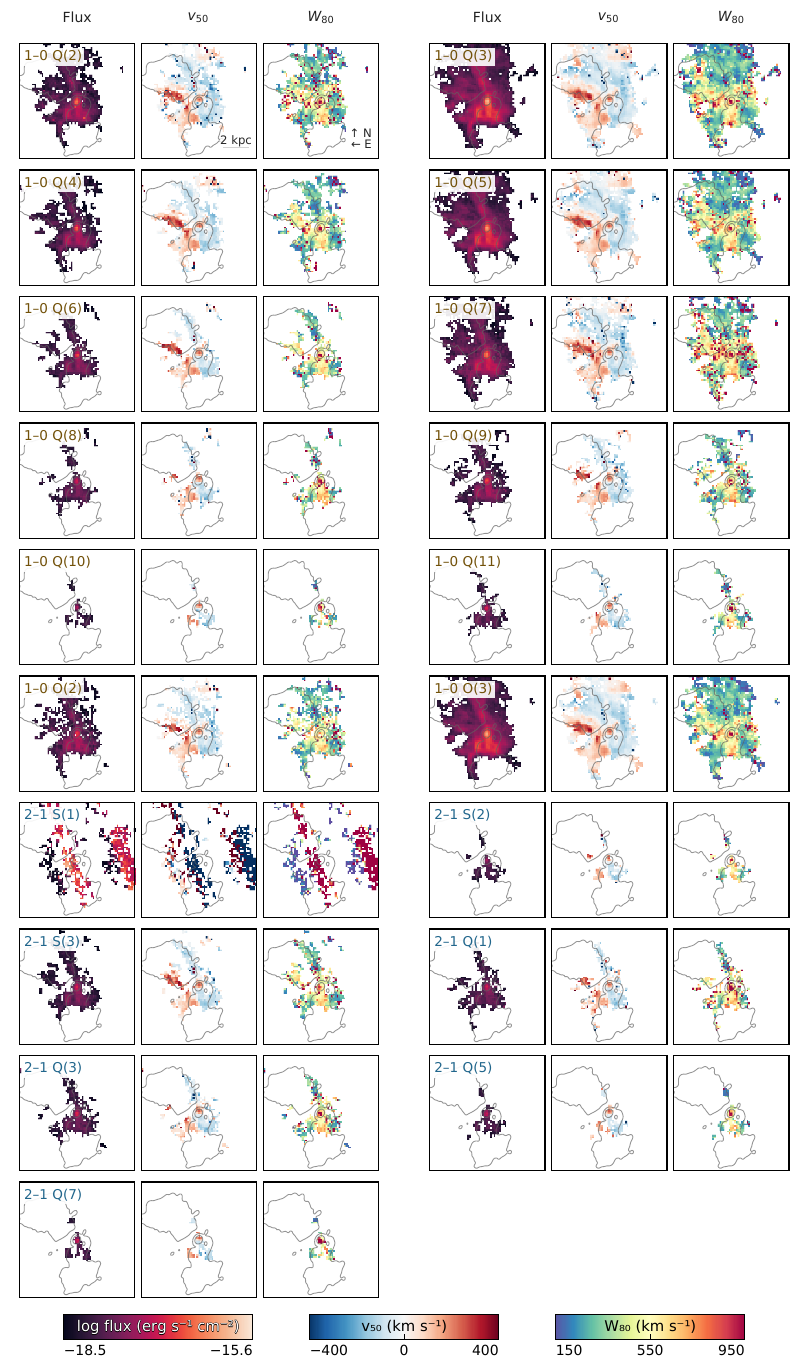}
    \caption{\htwo\ atlas continued.}
    \label{appfig:h2_atlas2}
\end{appendixfigure}

\clearpage

\subsection{Stellar kinematics from the NIRSpec CO bandheads}
\label{app:stellar_kin}

The CO bandheads provide an independent stellar velocity map, showing that the warm molecular gas moves differently from the stars. The stellar velocities and dispersions are constrained primarily by the $K$-band CO bandheads and metal absorption lines. Before applying the continuum fits described in Section \ref{subsubsec:loki_line_fitting}, we combine neighboring spaxels using adaptive Voronoi binning over 2.30--2.40 \micron. The target S/N per spectral channel is 20 within $1\arcsec$ and rises to 45 at $2\arcsec$. We exclude bins with uncertainties above 50 \kms\ in velocity or 100 \kms\ in dispersion, fits that reach the velocity or dispersion bounds, or reduced $\chi^2>3$.

\begin{appendixfigure}
    \centering
    \includegraphics[width=\textwidth]{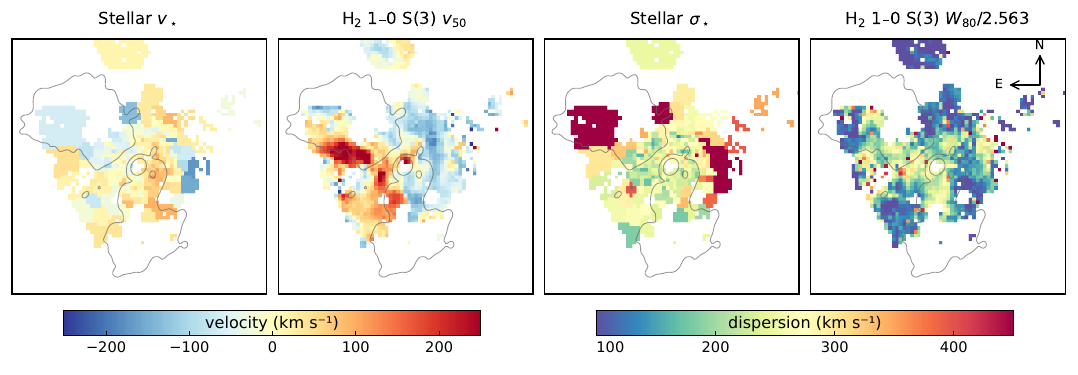}
    \caption{Stellar and \htwo\ 1--0 S(3) velocities (left) and dispersions (right). For \htwo\unskip, we use $v_{50}$ as the velocity and $W_{80}/2.563$ as the Gaussian-equivalent dispersion. All panels are restricted to positions with reliable stellar fits.}
    \label{fig:stellar_kin}
\end{appendixfigure}

\subsection{Maps of the Warm Ionized Gas} \label{app:ionized_atlas}

We present intensity, velocity, and line-width maps of the ionized gas, along with [Ne III]/[Ne II] ratio maps showing enhanced excitation along the projected axis of the parsec-scale jet (Section \ref{subsec:ionized}).

\begin{appendixfigure}
    \centering
    \includegraphics[width=\textwidth]{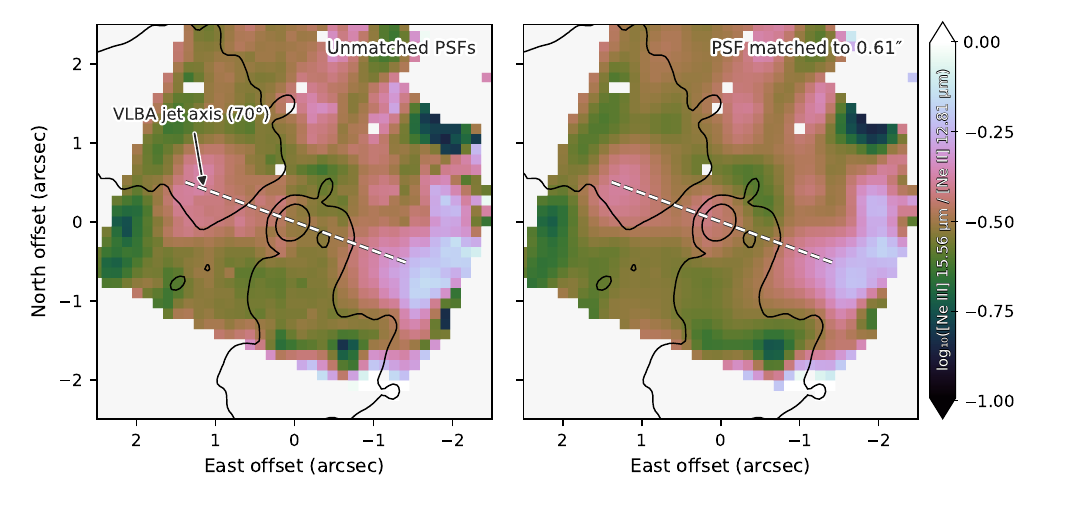}
\caption{[Ne III] 15.56 \micron/[Ne II] 12.81 \micron\ flux-ratio maps on the same $0\farcs13$ grid. The left panel shows the ratio at each line's original resolution. For the right panel, we smooth both fitted flux maps to a common PSF of $0\farcs61$ FWHM before taking the ratio. The dashed lines mark the projected parsec-scale VLBA jet axis (PA $\sim70^\circ$).}
    \label{appfig:neon_ratio}
\end{appendixfigure}

\clearpage

\begin{appendixfigure}
    \centering
    \includegraphics[width=\textwidth,height=.89\textheight,keepaspectratio]{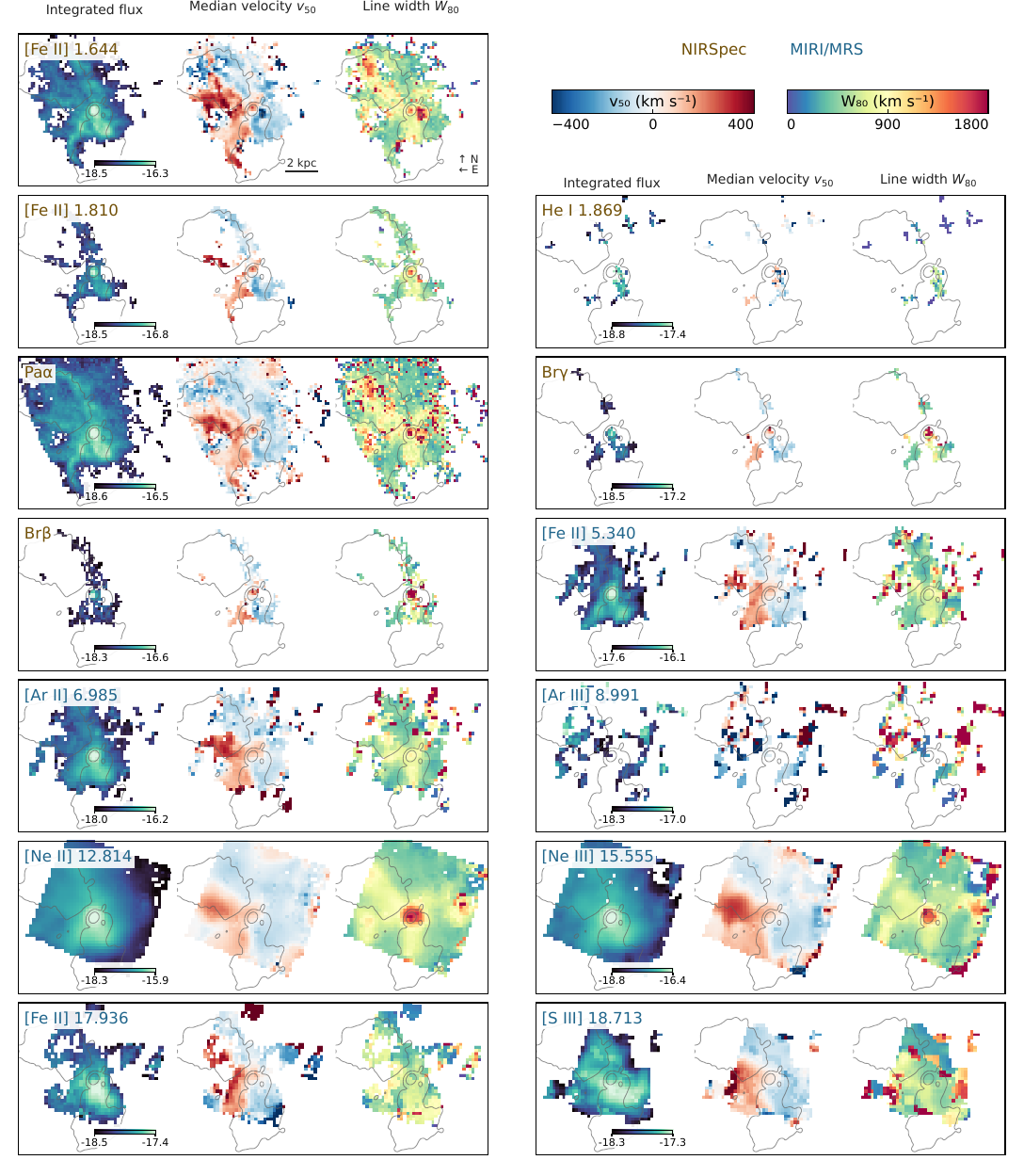}
    \caption{Integrated flux (left), median velocity $v_{50}$ (center), and line width $W_{80}$ (right) for each ionized or recombination line. The inset colorbars show the logarithm of the flux in erg s$^{-1}$ cm$^{-2}$. The velocity and line-width scales are shared across all lines.}
    \label{appfig:ionized_atlas}
\end{appendixfigure}

\clearpage

\section{Shock Models}
\label{app:heating_models}

\subsection{C-type shocks and molecular emission}

We compare the total-aperture ortho-\htwo\ level populations with the stationary, plane-parallel C-type shock models of \citet{kristensen_shock_2023}, considering all available preshock densities, shock speeds $v_s\geq10$ \kms, and incident FUV fields $G_0\leq100$ in Habing units. The models assume a transverse magnetic field. We correct the measured \htwo\ line fluxes for dust extinction (Section  \ref{subsubsec:extinction}), then divide each line luminosity by the projected aperture area and the power radiated per molecule in that line to obtain the upper-level column density. We use the formal flux uncertainties to estimate the errors in $\ln(N_u/g_u)$ and fit individual transitions with S/N $\geq5$.

We retain models that reproduce the geometric mean vibrational deficit of the $(v,J)=(1,1)$ and $(1,3)$ levels within a factor of two of the observed value, interpolating the rotational populations linearly in $\ln(N_u/g_u)$ versus $E_u/k_{\rm B}$ between the $v=0$, $J=7$ and $J=9$ levels. We rank the models by the sum of the mean $\chi^2$ contributions in $\ln(N_u/g_u)$ from five rotational and thirteen ro-vibrational transitions, giving equal weight to the two ladders. For each shock model, we fit one emitting area to the rotational and vibrational populations together. We multiply the model column densities by $A_{\rm sh}/A_{\rm ap}$, where $A_{\rm sh}$ is the fitted shock surface area and $A_{\rm ap}=4.02\times10^7$ pc$^2$ is the projected area of the extraction aperture. We choose the area that minimizes $\chi^2_{\rm rot}/5 + \chi^2_{\rm vib}/13$.

We then use the fitted shock area to calculate the line luminosities and mechanical power. We multiply the sum of the five published rotational line intensities by $4\pi$ to obtain the emitted power per unit shock area, then multiply by $A_{\rm sh}$ to obtain the luminosity. The incoming mechanical power is $L_{\rm shock}=\tfrac{1}{2}\rho v_s^3 A_{\rm sh}$, where $\rho=1.4m_{\rm H}n_{\rm H}$ is the preshock mass density. For the separate comparison with X-ray and cosmic-ray models in Figure \ref{fig:cloudy_examples}, we scale both ladders of each model by the same factor to match the observed S(3) population.

\begin{appendixtable}
\centering
\caption{C-type shock model parameters. Models A--D are the best fits at the four shock speeds shown in the left panel of Figure \ref{fig:h2_recombination_comparison}. The fit statistics use the fitted shock area $A_{\rm sh}$, and the RMS columns give the residuals in $\log_{10}(N_u/g_u)$. The preshock and peak hydrogen-nucleus densities are $n_{\rm H}$ and $n_{\rm H,max}$, respectively, and the transverse preshock magnetic field is $B=b(n_{\rm H}/{\rm cm}^{-3})^{1/2}\,\mu{\rm G}$. Here, $\zeta$ is the cosmic-ray ionization rate and $X_{\rm PAH}$ is the PAH abundance.}
\label{tab:heating_models}

{
\setlength{\tabcolsep}{3.5pt}
\begin{tabular}{@{}lrrrrrccrrrr@{}}
\hline
Model & $v_s$ & $n_{\rm H}$ & $n_{\rm H,max}$ & $b$ & $G_0$ & $\log_{10}\zeta$ & $\log_{10}X_{\rm PAH}$ & $A_{\rm sh}$ & \shortstack{Summed mean\\$\chi^2$} & \shortstack{Rotational\\RMS} & \shortstack{Vibrational\\RMS} \\
 & (km s$^{-1}$) & (cm$^{-3}$) & (cm$^{-3}$) & & & (s$^{-1}$) & & (pc$^2$) & & (dex) & (dex) \\
\hline
A & 10 & $10^4$ & $2.08\times10^4$ & 3 & 10.0 & $-17$ & $-7$ & $8.41\times10^{8}$ & 1881.01 & 0.25 & 0.41 \\
B & 50 & 100 & 1220 & 3 & 1.0 & $-16$ & $-6$ & $5.18\times10^{7}$ & 789.83 & 0.25 & 0.12 \\
C & 60 & 100 & 1480 & 3 & 0.1 & $-15$ & $-8$ & $2.66\times10^{7}$ & 518.52 & 0.22 & 0.08 \\
D & 90 & 100 & 639 & 10 & 0.1 & $-16$ & $-6$ & $1.23\times10^{7}$ & 648.39 & 0.20 & 0.05 \\
\hline
\end{tabular}
}
\end{appendixtable}

\subsection{Radiative J-shocks and ionized emission}
\label{app:mappings_shocks}

We compare the ionized emission with 53 converged radiative J-shock models with positive Pa$\alpha$ flux, calculated using MAPPINGS V 5.2.1 \citep{sutherland_effects_2017}. The grid spans shock speeds of 15--150 \kms, preshock hydrogen densities of $10^{2.5}$--$10^4$ cm$^{-3}$, and transverse magnetic fields of 53--300 $\mu$G. We adopt a depleted gas-phase abundance pattern with metal abundances scaled by 0.5 and a postshock cooling cutoff of 1000 K.

We normalize the combined shock and precursor fluxes to Pa$\alpha$ and compare them with the attenuation-corrected total-aperture measurements in Table \ref{tab:ionized_lines}, summing both Gaussian components where retained. The best-fitting model had $v_{\rm s}=120$ \kms, $n_{\rm H}=10^{2.5}$ cm$^{-3}$, and $B=53\,\mu$G.

\begin{appendixtable}
\centering
\caption{Observed and predicted line fluxes relative to Pa$\alpha$ for an exploratory MAPPINGS V model, with their observed-to-predicted ratios in the final column.}
\label{tab:mappings_ratios}
{
\begin{tabular}{@{}lrrr@{}}
\hline
Line & Observed & Model & Observed / model \\
\hline
{[Fe II]} 1.644 $\mu$m & 1.078 & 0.237 & 4.5 \\
{[Ne II]} 12.81 $\mu$m & 2.827 & 0.942 & 3.0 \\
{[Ne III]} 15.56 $\mu$m & 0.912 & 0.268 & 3.4 \\
{[Ar II]} 6.99 $\mu$m & 0.940 & 0.177 & 5.3 \\
{[Ar III]} 8.99 $\mu$m & 0.128 & 0.071 & 1.8 \\
\hline
\end{tabular}
}
\end{appendixtable}

\clearpage

\section{X-ray and Cosmic-Ray Heating Models}
\label{app:cloudy_examples}

We use two exploratory \textsc{Cloudy} 17.01 models to examine X-ray and cosmic-ray excitation of \htwo. Following \citet{polles_excitation_2021}, the X-ray model irradiates a slab with a cooling-plasma spectrum (\texttt{cool.sed}) at an incident 0.2--2 keV flux of 0.079 erg s$^{-1}$ cm$^{-2}$. We adopt half-solar metal and grain abundances, a microturbulent speed of 10 \kms, and $P/k_{\rm B}=10^{6.5}$ K cm$^{-3}$, stopping the calculation at $A_V=5$ mag without a separate temperature cutoff. 

Following \citet{ferland_collisional_2009}, we model the cosmic-ray emission as coming from clouds of different densities at approximately the same pressure, with $n_{\rm H}T\simeq6.0\times10^6$ K cm$^{-3}$. We model each cloud as a single zone of uniform density, using the Orion abundance and grain pattern scaled to half-solar metals and grains. At each density in the range $\log_{10}(n_{\rm H}/{\rm cm}^{-3})=1.5$--6.31, we adjust the cosmic-ray ionization rate until the equilibrium temperature is within 3\% of the value set by the common pressure. We retain 26 thermally stable cloud models. Following Equation 17 of \citet{ferland_collisional_2009}, we obtain the combined spectrum by summing the volume-weighted line emissivities of these clouds. We assign a volume proportional to $n_{\rm H}^{-0.95}$ to each logarithmic density bin, choosing the exponent that best reproduced the observed rotational \htwo\ line ratios.

 We normalize both models to the observed 0--0 S(3) flux and calculate the unweighted RMS logarithmic flux residuals across the remaining eight rotational lines. Although Figure \ref{fig:cloudy_examples} shows only the ortho-\htwo\ levels, the RMS includes both spin species without an additional ortho-to-para correction.
\begin{appendixfigure}
    \centering
    \includegraphics[width=.80\textwidth]{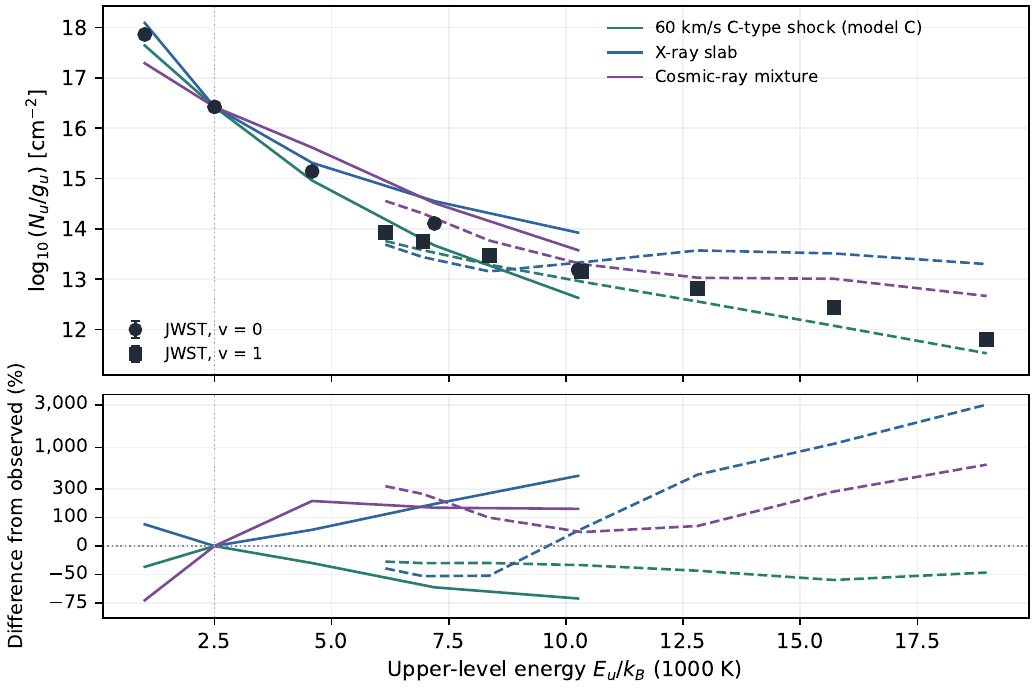}
\caption{\textit{Top:} Ortho-\htwo\ excitation diagram of A2597 compared with three heating models: a slab irradiated by emission from cooling X-ray plasma, a mixture of cosmic-ray-heated clouds in approximate pressure equilibrium, and a 60 \kms\ C-type shock (model C in Table \ref{tab:heating_models}). The first two models are calculated using \textsc{Cloudy}, and all three are normalized to the observed 0--0 S(3) population. Solid and dashed lines connect the $v=0$ and $v=1$ populations, respectively. \textit{Bottom:} Percentage deviations of the predicted level populations from the observations.}
    \label{fig:cloudy_examples}
\end{appendixfigure}

\section*{Author affiliations}
{\footnotesize\raggedright
$^{1}$Department of Astrophysical Sciences, Peyton Hall, Princeton University, Princeton, NJ 08544, USA\par
$^{2}$Center for Computational Astrophysics, Flatiron Institute, 162 Fifth Avenue, New York, NY 10010, USA\par
$^{3}$Center for Astrophysics $|$ Harvard \& Smithsonian, 60 Garden St., Cambridge, MA 02138, USA\par
$^{4}$Kavli Institute for Astrophysics \& Space Research, Massachusetts Institute of Technology, Cambridge, MA 02139, USA\par
$^{5}$Institute for Astrophysical Research and Department of Astronomy, Boston University, Boston, MA 02215, USA\par
$^{6}$U.S. Naval Research Laboratory, Washington, DC 20375\par
$^{7}$Observatoire de Paris, LUX, Collège de France, CNRS, PSL University, Sorbonne University, 75014, Paris, France\par
$^{8}$Cardiff Hub for Astrophysics Research \& Technology, Department of Physics \& Astronomy, Cardiff University, Queens Buildings, Cardiff, CF24 3AA, UK\par
$^{9}$Department of Physics and Astronomy, Michigan State University, East Lansing, MI, USA\par
$^{10}$California Polytechnic State University, San Luis Obispo\par
$^{11}$Department of Physics, Informatics and Mathematics, University of Modena and Reggio Emilia, 41125 Modena, Italy\par
$^{12}$School of Physics \& Astronomy, University of Nottingham, University Park, Nottingham NG7 2RD, UK\par
$^{13}$Sorbonne Université, CNRS, UMR 7095, Institut d’Astrophysique de Paris, 98bis bd Arago, 75014 Paris, France\par
$^{14}$Département de Physique, Université de Montréal, Succ. Centre-Ville, Montréal, Québec, H3C 3J7, Canada\par
$^{15}$Mila - Quebec Artificial Intelligence Institute, Montréal, Canada\par
$^{16}$Department of Astronomy, University of Massachusetts, Amherst, 710 N Pleasant St, Amherst, MA 01003, USA\par
$^{17}$Dept of Physics and Astronomy, University of Manitoba\par
$^{18}$Center for Space Plasma \& Aeronomic Research, University of Alabama in Huntsville\par
$^{19}$Space Telescope Science Institute, 3700 San Martin Drive, Baltimore, MD 21218, USA\par
$^{20}$Department of Physics and Astronomy, University of Kentucky, 505 Rose Street, Lexington, KY 40506, USA\par
$^{21}$Department of Physics and Astronomy, The University of Alabama in Huntsville, Huntsville, AL 35899, USA\par
$^{22}$Max Planck Institute for Extraterrestrial Physics, Giessenbachstrasse 1, 85748 Garching, Germany\par
$^{23}$Centre for Extragalactic Astronomy, Department of Physics, Durham University, South Road, Durham DH1 3LE, UK\par
$^{24}$Institute of Astronomy, University of Cambridge, Madingley Road, Cambridge CB3 0HA, UK\par
$^{25}$National Centre for Radio Astrophysics, Tata Institute of Fundamental Research, Pune 411007, India\par
$^{26}$Department of Physics and Astronomy, University of Waterloo, 200 University Avenue West, Waterloo, ON N2L 3G1, Canada\par
$^{27}$SURF, Amsterdam, The Netherlands\par
$^{28}$SRON Netherlands Institute for Space Research, Niels Bohrweg 4, 2333 CA Leiden, The Netherlands\par
$^{29}$William H. Miller III Department of Physics \& Astronomy, Johns Hopkins University, 3400 N. Charles St., Baltimore, MD 21218, USA\par
}

\bsp
\label{lastpage}
\end{document}